\documentclass{article}

\usepackage{amssymb,amsfonts,amsmath}
\usepackage{enumerate,float}
\usepackage{color}
\usepackage{tikz}
\usetikzlibrary{arrows,snakes,backgrounds}
\usepackage{dsfont}

\usepackage{authblk}

\usepackage{ytableau}
\ytableausetup{boxsize=0.75em}

\usepackage[pdftex]{pict2e}

\def\be{\begin{eqnarray}}
\def\ee{\end{eqnarray}}
\def\nn{\nonumber}

\def\tr{{\rm tr}\,}

\def\Al{{\rm Al}}
\def\KL{{\rm KL}}
\def\Pol{{\rm Pol}}
\def\adj{{\rm adj}}
\def\bo{\boldsymbol{\omega}}
\def\bl{\boldsymbol{\lambda}}
\def\bn{\boldsymbol{\nu}}

\def\ba{\boldsymbol{\alpha}}

\def\ft{\mathfrak{t}}
\def\bt{\mathfrak{t}}

\def\CK{{\cal K}}
\def\CKO{ {{\cal K}^{(0)}} }
\def\CR{{\cal R}}  
\def\CP{{\cal P}} 
\def\CH{{\cal H}} 

\def\sl{\mathfrak{sl}}

\def\so{\mathfrak{so}}
\def\sp{\mathfrak{sp}}

\usepackage[hidelinks,colorlinks=true,unicode]{hyperref}
\hypersetup{
	linkcolor=blue,
	citecolor=blue,
	filecolor=magenta,
	urlcolor=blue,
}

\usepackage[natbib=true, backend = bibtex, style=numeric-comp, sorting=none,maxbibnames=99]{biblatex}
\definecolor{red}{rgb}{1,0,0}
\definecolor{orange}{rgb}{1,0.5,0}
\definecolor{violet}{rgb}{0.7,0,1}

\hoffset= - 1.0in         

\date{}

\begin{document}

\title{\bf On $\ft$-continuation of quantum knot invariants}

\author[1,2,3]{{\bf E. Lanina}\thanks{\href{mailto:lanina.en@phystech.edu}{lanina.en@phystech.edu}}}
\author[1,2,3]{{\bf A. Morozov}\thanks{\href{mailto:morozov@itep.ru}{morozov@itep.ru}}}

\vspace{5cm}

\affil[1]{Moscow Institute of Physics and Technology, 141700, Dolgoprudny, Russia}

\affil[2]{Institute for Information Transmission Problems, 127051, Moscow, Russia}
\affil[3]{NRC "Kurchatov Institute", 123182, Moscow, Russia\footnote{former Institute for Theoretical and Experimental Physics, 117218, Moscow, Russia}}

\renewcommand\Affilfont{\itshape\small}

\maketitle

\vspace{-7cm}

\begin{center}
	\hfill MIPT/TH-28/26\\
	\hfill ITEP/TH-36/26\\
	\hfill IITP/TH-30/26
\end{center}

\vspace{4.5cm}

\begin{abstract}
	{
We introduce and investigate the peculiar double scaling limit of colored knot polynomials,
when the highest weight of a representation $r\bl$ is large, $r\longrightarrow\infty$,
while $q=e^\hbar\longrightarrow 1$, so that $\mathfrak{t}:=q^r$ remains finite.
This generalizes the celebrated Kashaev limit of symmetric representations for Jones polynomials,
and we sometimes call it Kashaev limit KL.
In fact, there are many different limits, associated with different highest weights $\bl$.
Still, in all of them
the KL of the HOMFLY, Kauffman and exceptional-group polynomials of an arbitrary knot
are expressed through inverse powers of the single Alexander polynomial -- see equation (\ref{main0}),
what generalizes another celebrated observation --- the one of P. Melvin and H. Morton that
${\rm KL}({\rm Jones)}={\rm Al}^{-1}$.
In the adjoint sector, these formulas are partially consistent with Vogel universality. We provide a lot of empirical evidence in support of these conjectures,
but the proofs are not yet available.
    }
\end{abstract}

\tableofcontents

\section{Introduction}

The $3d$ Chern-Simons theory (CST) \cite{CS,Witten} is the simplest example of exactly solvable non-trivial non-perturbative
quantum field theory (QFT).
This makes it an analogue of oscillator problem in quantum mechanics ---
crucially important for understanding and interpretation of more complicated systems.\footnote{
An even simpler system is a $2d$ conformal field theory (CFT) \cite{BPZ},
but the field formalism \cite{GMMOS} makes a {\it literal} copy of multiple quantum oscillators,
with no manifestation of truly non-perturbative effects.
CST uses the knowldege from CFT, but introduces a lot of new structures.
Alternatively, one can say that CST asks more complicated questions about CFT,
not restricted to calculation of CFT correlators.
}

The quantities of interest in CST, as in any Yang--Mills theory, are Wilson averages,
which in CST turn to be just {\it polynomials} of in appropriate non-perturbative variables $q$ and $A$.
For $\sl_N$, they are $q=\exp\left(\frac{2\pi i}{g+N}\right)$ and $A=q^N$, but being polynomial,
Wilson averages are easily continued to arbitrary complex $q$ and $A$.
They are also called {\it knot polynomials}, because they depend only on the topology of
the underlying contour (world line, possibly knotted) in $3d$, and are studied by knot theory.
Wilson averages $P_{\mathfrak{g},R}^{\cal K}(q)$ depend on a knot $\CK$, a group $G$ (or, better, a Lie algebra $\mathfrak{g}$),
its irreducible representation $R$ and a parameter $q$.
Often, polynomials with non-trivial $R$, different from fundamental representations,
are named {\it colored}.
The group is traditionally associated with the main letter denoting the polynomial: $H$ for $\sl_N$ (HOMFLY--PT polynomials~\cite{freyd1985new,przytycki1988invariants}),
$K$ for $\so_N$ (Kauffman polynomials~\cite{kauffman1990invariant}). There is the duality between $\so_N$ and $\sp_N$ polynomials~\eqref{so-sp-duality}, however, we denote $\sp_N$ polynomials as $P_{\sp,R}$. No standard notation is yet introduced for exceptional algebras, thus, for them, we use the generic letter $P$. In this paper, we sometimes substitute $R$ by the highest weight\footnote{We write vectors in bold.} ${\boldsymbol \lambda}$,
which is a notation, suitable for all simple algebras, including exceptional. In other words, the algebra enters through its root and weight systems.

For a given knot, colored polynomials form a vast variety of seemingly
unrelated quantities.
A closer look reveals some structures, like differential expansion \cite{dunfield2006superpolynomial,itoyama2012homfly,zhu2013colored,morozov2012special,Morozov_2013,mironov2013evolution,gorsky2013quadruply,arthamonov2014differential,arthamonov2014link,anokhina2014knot,mironov2014colored,mironov2013genus,mironov2013genus-2,mironov2014genus},
which provide some relations, but they do not look too strong.
Things change drastically when one puts  $q=1$.
The corresponding {\it special} polynomials \cite{DMMSS} are all expressed
through a single independent one:
\be
\left.H_R^\CK(A) = \Big(H_{_\Box}^\CK(A)\Big)^{|R|}\right|_{q=1}.
\ee
When $q$ is a primary root of unity, $q=e^{\frac{\pi i}{m}}$,
there are $m$ independent polynomials $\left.H^\CK_{[k]}\right|_{q=e^{\frac{\pi i}{m}}}$ with $k=1,\ldots,m$ ---
all the rest are expressed through them \cite{1505.06170}.
In particular, for symmetric representations
$\left.H_{[am+b]}^\CK = (H_{[m]}^\CK)^a H_{[b]}^\CK\right|_{q=e^{\frac{\pi i}{m}}}$.

In this paper, we are going to discuss a very similar phenomenon, which emerges in
a very different circumstances.
Namely, in Kashaev limit the variety of colored polynomials shrink again ---
to the single Alexander polynomial.
We are going to claim that
\be
\boxed{
{ \lim\limits_{\stackrel{r\rightarrow \infty}{q\rightarrow 1}}}{P}_{\mathfrak{g},r\boldsymbol{\lambda}}^\CK(q)
= \frac{1}{\prod\limits_{\boldsymbol{\alpha}>0}
	\Al^{\CK}\!\!\left(\ft^{^{(\bl,\boldsymbol{\alpha})}}\right)}
= \frac{1}{\prod\limits_{\boldsymbol{\alpha}>0}
	\Al^{\CK}_{(\bl,\boldsymbol{\alpha})}\!  \left(\ft \right)}
}
\label{main0}
\ee
for any highest weight ${r\boldsymbol{\lambda}}$
and actually for any simple Lie group (i.e. for HOMFLY and Kauffman polynomials
and their exceptional-group analogues). 
The product is taken over all positive roots $\ba$ of a Lie algebra $\mathfrak{g}$. The bracket $( \bullet, \bullet )$ is the standard scalar product, for which $(\bo_i,\ba_j) = \frac{1}{2}(\ba_j,\ba_j)\delta_{ij}$, where $\bo_i$ are fundamental weights and $\ba_j$ are positive simple roots. It coincides with the invariant $\langle \bo_i,\ba_j \rangle = \delta_{ij}$ only for simply-laced Lie algebras, i.e. ADE-type Lie algebras. Here, the parameter $\ft$ arises when substituting $\ft = q^{r}$ in a quantum knot invariant.
This is a far-going generalization of the famous Melvin--Morton conjecture \cite{MeMo} for the colored Jones polynomial (examined, proved and extended in numerous papers, see for example~\cite{rozansky1996contribution,bar1996melvin,rozansky1997higher,garoufalidis2026lift}).
The question is: If the limit is relaxed to primitive roots of unity, $q\longrightarrow  e^{\frac{\pi i}{m}}$, does
the set of independent polynomials again increase to $m$? This problem will be addressed in a separate paper.

\bigskip

\noindent This paper is organized as follows. In Section~\ref{sec:summary}, we outline steps to come up with our main result~\eqref{main0}. We introduce the differential expansion of colored HOMFLY polynomials in Section~\ref{sec:DE}. It allows to substitute $\ft = q^r$ in the HOMFLY polynomial to obtain the desired Kashaev limit. We describe in detail the main formula~\eqref{main0} in Section~\ref{sec:MMR}. We start with Kashaev limit of the colored Jones polynomial (see Section~\ref{sec:Jones}) and then generalize it first to the symmetrically colored HOMFLY polynomials (Section~\ref{sec:symm-HOMFLY}), then --- to the HOMFLY polynomials colored by rectangular representations (Section~\ref{sec:rec-HOMFLY}) and finally --- to an arbitrary Lie algebra and an arbitrary 1-parametric representation in Section~\ref{sec:generic}. There are isomorphism relations between different simple Lie algebras. We show that they are respected by knot invariants in Kashaev limit\footnote{We call these invariants Kashaev limit (KL) knot invariants.} in Section~\ref{sec:isomorphism}. KL knot invariants turn out to possess universal description in the adjoint sector, and we describe this phenomenon in Section~\ref{sec:Vogel}. In Section~\ref{sec:concl}, we discuss the results. 

\setcounter{equation}{0}
\section{Summary}\label{sec:summary}

In this section, we claim the main statements some of that we explain in detail in Sections~\ref{sec:MMR},~\ref{sec:Vogel}. Two last statements deserve separate papers.

\medskip

\noindent $\bullet$ Differential expansion \cite{itoyama2012homfly,Morozov_2016,Kononov_2016,Morozov_2018,Kameyama_2020,Morozov_2019,morozov2020kntz,BM1,arxiv.2205.12238} of symmetrically colored HOMPLY--PT polynomials in Kashaev limit
	reduces to a relatively simple/explicit knot-dependent series of the
	new variable $\ft:=q^r$:
	\be
	H^{\cal K}_{[r]}(A=q^N,q) \stackrel{\rm KL}{\longrightarrow} {\cal H}^{\cal K}(N,\ft)\,.
	\ee
    
\noindent $\bullet$ In the case of the Jones polynomials $(N=2)$, this series turns out to coincide with the inverse of
	the fundamental Alexander polynomial $\Al^{\cal K}(\ft):=H_{\Box}^{\cal K}(A=1,q=\ft)$:
	\be
	{\cal H}^{\cal K}(2,\ft) = \frac{1}{\Al^{\cal K}(\ft)}\,.
	\ee
	This is the celebrated observation of P. Melvin and H. Morton,
	presented and proved in different ways  in \cite{MeMo,rozansky1996contribution,bar1996melvin,rozansky1997higher,garoufalidis2026lift}.

\medskip 

\noindent $\bullet$ The dependence on $A=q^N$ persists in Kashaev limit,
	and for arbitrary $N$ we get a power of the same inverse Alexander:
	\be
	{\cal H}^{\cal K}(N,\ft) = \frac{1}{\Al^{\CK}(\ft)^{N-1}}\,.
	\label{KLHN}
	\ee

\noindent $\bullet$
For negative $N$, the Alexander polynomial at the r.h.s. appears in positive powers \cite{2610.28531},
i.e. Kashaev limit of the symmetric HOMFLY polynomials at such ``unphysical'' points $A=q^{-|N|}$
remains polynomial. However, its generalization to arbitrary representations in~\eqref{KLHk1kN} is still obscure.
 
\medskip

\noindent $\bullet$ For $N>2$, there is no need for restriction to symmetric representation,
and there is a whole family of different Kashaev limits (KL).
They are labeled by rays in the space of highest weights, see Fig.\,\ref{fig:A2} as an example.
The ray can be characterized by the first highest weight $\boldsymbol{\lambda}$ it passes through,
which is a linear combination of fundamental weights $\boldsymbol{\omega}_i$: 
$\boldsymbol{\lambda} = \sum_{i=1}^{N-1} p_i \boldsymbol{\omega}_i$,
and the corresponding limits of the HOMFLY polynomials are
\be
	{\cal H}_{\boldsymbol{\lambda}}^\CK(\ft)
	:= { \lim\limits_{\stackrel{r\rightarrow \infty}{q\rightarrow 1}}} \
{H}_{r \bl}^\CK(q,q^N) = \frac{1}{\prod\limits_{\boldsymbol{\alpha}>0}
		\Al^{\CK}\!\!\left(\ft^{^{\boldsymbol{\lambda}\boldsymbol{\alpha}}}\right)}
	= \frac{1}{\prod\limits_{\boldsymbol{\alpha}>0}
		\Al^{\CK}_{\boldsymbol{\lambda}\boldsymbol{\alpha}}\!  \left(\ft \right)}\,,
\label{KLHk1kN}
\ee
where we use the possibility to convert the degree of the argument into the symmetric representation
of the Alexander polynomial \cite{DMMSS}, $\Al_{n}(\ft):=\Al_{[n]}(\ft) = \Al(\ft^n)$.
To simplify the formulas, we also omit the square brackets in the subscript.

\begin{figure}[h!]
	\begin{picture}(300,110)(-170,-15)
		\put(50,20){\vector(1,0){50}}
		\put(50,20){\vector(0.5,0.866){25}}
		\put(50,20){\vector(-0.5,0.866){25}}
		\put(105,25){\mbox{$\boldsymbol{\alpha}_1$}}
		\put(83,65){\mbox{$\boldsymbol{\alpha}_1+\boldsymbol{\alpha}_2 = \bo_1 + \bo_2$}}
		\put(5,60){\mbox{$\boldsymbol{\alpha}_2$}}
		
		
		\put(80,30){\mbox{$\bo_1$}}
		\put(53,48){\mbox{$\bo_2$}}
        \put(75,85){\mbox{$\bo_1 + 2\bo_2$}}
		
		\multiput(50,20)(0,9){7}{\line(0,1){4}}
		\multiput(50,20)(8.66,5){7}{\line(0.866,0.5){3.5}}
        \multiput(50,20)(5,8.66){7}{\line(0.5,0.866){2}}
        \multiput(50,20)(4,13.5){8}{\line(0.4,1.35){1.5}}

        \put(50,20){\vector(0.4,1.35){23}}
		\put(50,20){\vector(0.866,0.5){23}}
		\put(50,20){\vector(0,1){32.5}}
		
		\put(75,34){\circle*{5}}
		\put(25,34){\circle*{5}}
		\put(50,-8){\circle*{5}}
	\end{picture}
	\caption{\footnotesize $A_2=\sl_3$ positive roots $\ba_1$, $\ba_2$, $\ba_1+\ba_2$. The rays on which the representations $r \bl$ lie are denoted by dashed axes which are explicitly drawn for $\bl = \bo_1$, $\bl = \bo_2$, $\bl = \bo_1 + \bo_2$, $\bl = \bo_1 + 2 \bo_2$. Each ray corresponds to a separate limit. They are enumerated by highest weights $\bl$. Parameter $r$ label different points on this dashed lines, and taking limit is going far along these lines. Thick points denote vectors of the 3-dimensional defining representation. Its highest weight vector $\bl = \bo_1$ is the right upper dot. For a generic representation, $\bl = p_1 \bo_1 + p_2\bo_2$ with $p_{1,2}\in \mathbb{Z}_{\geq 0}$.}\label{fig:A2}
\end{figure}

Thus, the Melvin--Morton conjecture  generalizes to (\ref{KLHk1kN}), where the
product at the r.h.s. goes over all $\frac{N(N-1)}{2}$ positive roots $\boldsymbol{\alpha}$.
Sometimes, however, the number of  non-vanishing scalar products $\bl\boldsymbol{\alpha}$ is smaller:
for example, for symmetric representations $\boldsymbol{\lambda} = \boldsymbol{\omega}_1$,
there are only $N-1$ non-vanishing products with positive roots.

The correspondence between highest weights and representations for $\sl_N$ implies  that
$\boldsymbol{\lambda} = \sum\limits_{i=1}^{N-1} \overbrace{(k_i - k_{i+1})}^{p_i}\boldsymbol{\omega}_i$
generates the chain	of representations with Young diagrams $r\boldsymbol{\lambda}=[k_1 r,\dots,k_N r]$,
so that (\ref{KLHk1kN}) can be rewritten as
\be
{\cal H}_{\boldsymbol{\lambda}}^\CK(\ft)
= {\cal H}_{[k_1,\dots, k_{N}]}^\CK(\ft)
:={ \lim\limits_{\stackrel{r\rightarrow \infty}{q\rightarrow 1}}} \
{H}_{[k_1r,\dots, k_{N}r ]}^\CK(q,A=q^N)
= \frac{1}{\prod\limits_{\boldsymbol{\alpha}>0}
	\Al^{\CK}\!\!\left(\ft^{^{\boldsymbol{\lambda}\boldsymbol{\alpha}}}\right)}
= \frac{1}{\prod\limits_{\boldsymbol{\alpha}>0}
	\Al^{\CK}_{\boldsymbol{\lambda}\boldsymbol{\alpha}}\!  \left(\ft \right)}\,.
\ee
The set of symmetric representations is generated by $\bl = \bo_1$,
		and then, only $N-1$ non-vanishing products with positive roots $\ba_{1j}:=\sum\limits_{i=1}^j\ba_i$ contribute,
		all with $(\bl,\ba_{1j})=1$,
		so that (\ref{KLHk1kN}) reduces to (\ref{KLHN}).
		A similar reduction of the product takes place for $\bl=\bo_2$,
		generating the chain $[r^2]=[r,r]$, for $\bl=\bo_3$, generating $[r^3]=[r,r,r]$, $\ldots$,
		and, generically, whenever some $p_i=0$.

\medskip

\noindent $\bullet$ Formula (\ref{KLHk1kN}) is immediately extendable to knot polynomials
for other simple groups.
Remarkably, it is indeed true\footnote{We denote Kashaev limits of quantum knot invariants by curly letters --- $\CP$ in general and $\CH$ in the $\sl_N$ case, and the subscript $\bl$ denotes the highest weight generating the ray of representations $r \bl$. We omit $\bl$ in the $\sl_N$ case for $\bl=\bo_1$.},
\be
\boxed{
	{\cal P}_{\mathfrak{g},\boldsymbol{\lambda}}^\CK(\ft)
	= \frac{1}{\prod\limits_{\boldsymbol{\alpha}>0}
		\Al^{\CK}\!\!\left(\ft^{^{(\bl,\boldsymbol{\alpha})}}\right)}
	= \frac{1}{\prod\limits_{\boldsymbol{\alpha}>0}
		\Al^{\CK}_{(\bl,\boldsymbol{\alpha})}\!  \left(\ft \right)}\,,
}
\label{KLHk1kN_G} 
\ee
and we provide considerable amount of  evidence in Appendix~\ref{sec:checks} ---
for various groups and representations. 
The bracket $( \bullet, \bullet )$ is the usual scalar product such that $( \bo_i, \ba_j ) = \frac{1}{2}\delta_{ij}(\ba_j,\ba_j)$, where $\bo_i$ are fundamental weights and $\ba_j$ are positive simple roots. The specific formula depends on a simple Lie algebra. 

\medskip 

\noindent $\bullet$ 
For the adjoint representation, (\ref{KLHk1kN_G}) is consistent with the Vogel universality \cite{Vogel,vogel1999universal,2506.15280}:
\be
	{\cal P}_{\mathfrak{g},{\rm adj}}(\ft) = \frac{1}{\Al_{[1]}(\ft)^{2(\beta + \gamma + 2\alpha)}\Al_{[2]}(\ft)}\,,
\ee
where $\alpha,\beta,\gamma$ are parameters of the algebra on the Vogel plane.\footnote{
We keep the traditional notation for Vogel parameters with the hope that there will be no confusion
between this $\alpha$ and the boldfaced $\boldsymbol{\alpha}$,
which is also a traditional notation for positive roots.}
The permutation symmetry between these three Vogel parameters is broken
by the choice of the sequence $r\boldsymbol{\lambda}_{\rm adj}$.
Already $2\boldsymbol{\lambda}_{\rm adj}= Y_2(\alpha)$, which is just one of the three representations $Y \in {\rm adj}^{\otimes 2}$,
interrelated by these permutations.

In fact, (\ref{KLHk1kN_G}) poses an interesting new question for Vogel universality.
Namely, if $\boldsymbol{\lambda}$ belongs to the adjoint sector, is the set of scalar products
$\bl\boldsymbol{\alpha}$ for all positive roots $\boldsymbol{\alpha}$ Vogel-universal?
Note that representation theory {\it per se} is not --- there are many examples of
non-universal dimensions of irreducible representations in the adjoint sector.
Still, the belief was that knot theory cures this problem ---
knot polynomials depend on some weaker-defined
{\it uirreps} (universal irreducible representations) \cite{BMM}, which can be {\it combinations} of ordinary irreducible representations.
The formula (\ref{KLHk1kN_G}) is clearly knotty, thus, it could be expected to be universal.
As we will see in Section~\ref{sec:Vogel}, it is --- but not fully, there are interesting exceptions,
probably related to the fact that sometimes the limit of the adjoint sequence $r\boldsymbol{\lambda}$
can coincide with another $r\boldsymbol{\lambda}'$, where $\boldsymbol{\lambda}'$ is not from the adjoint sector.
The simplest example is provided by the fundamental representation of $\sp_N$: $\boldsymbol{\lambda}_{\adj} = 2 \boldsymbol{\omega}_1$, while $\boldsymbol{\lambda}' = \boldsymbol{\lambda}_{\rm fund} = \boldsymbol{\omega}_1$ is not from the adjoint sector, but still they belong to the same ray $r \bo_1$.
However, it is unclear if this explanation of certain non-universality of (\ref{KLHk1kN_G})
is truly exhaustive --- the question exists.

\medskip

\noindent $\bullet$ There is an interesting modification of these formulas for $q$ which are roots of unity.
	To be precise,
	we first change $r$ for $\ft=q^r$ and then and afterwards, put $q$ a root of unity instead of $1$.
	In this case denominator in (\ref{KLHk1kN}) modifies, but still remains a product of Alexander polynomials.
	However, a somewhat non-trivial (though simple) numerator occurs. This will be discussed in detail elsewhere.
The relevant modification of (\ref{KLHN})
is quite interesting:
\be
\lim\limits_{\stackrel{r\rightarrow \infty}{q\rightarrow e^{\pi i/k}}} H_{[r]}^\CK(q,q^N)
 = \frac{\Pol_{N,k}^\CK(\ft)}{\Al^{\CK}(\ft^k)^{\lfloor \frac{N+k-2}{k} \rfloor}}\,.
\ee
The limiting polynomial depends on one extra parameter --- a primitive root of unity ---
and the r.h.s. now acquires an additional polynomial numerator (actually, rather simple),
while only powers are changed in the denominator. 

\medskip

\noindent $\bullet$ The limiting polynomials ${\cal H}(N,\ft)$ are described by the Reshetikhin--Turaev formalism~\cite{reshetikhin1990ribbon,turaev1990yang,reshetikhin1991invariants,mironov2012character,mironov2013character} with some peculiar
limiting $\CR$-matrix.
This subject deviates from our main line in this paper and will be presented in a separate note~\cite{AM}.

\setcounter{equation}{0}
\section{Differential expansion}\label{sec:DE}

According to \cite{Morozov_2018}, the differential expansion (DE) of the {\it reduced} HOMFLY polynomial splits the knot and representation dependencies according to
\be
H_R^{\cal K}(A,q) =1+\sum_{Q\neq\varnothing} C^Q_R(q) Z^Q_R(A,q) G_Q^{\cal K}(A,q)\,,
\label{DEnr}
\ee
where $Z$-factors depends on the topological quantity called defect~\cite{Kononov_2015}, $C_R^Q$ are combinatorial coefficients and $G_Q^\CK$ can be as trivial
as just $G_Q^{4_1} =1$ for the figure-eight knot $4_1$, and is strongly factorized for all double-braid knots.
The sum goes over sub-diagrams $Q$ of a representation $R$ if $R$ is rectangular.

\subsection{Symmetric representations}

Differential  expansion (also known as cyclotomic expansion)
of the reduced HOMFLY polynomial in symmetric representation is
\be
H^{\cal K}_{[r]}(q,A) = 1 + \{A/q\} \sum_{s=1}^r  G_s^{\cal K}(A,q)\cdot \frac{[r]!}{[s]![r-s]!}\prod_{j=0}^{s-1} \{Aq^{r+j}\}\,.
\ee
In this formula, we use the notation $\{x\}:=x-x^{-1}$ and quantum numbers are defined as $[k]:=\frac{\{q^k\}}{\{q\}}$.
Coefficients $G_s$ are independent of representation $[r]$.
They are further factorized, depending on the value of defect $\delta_{\cal K}$ \cite{Kononov_2015}.

Differential expansion seems straightforwardly generalizable to rectangular representations,
but it gets much trickier in other cases, when multiplicities occur.
Because of this restriction, the most natural is application of differential expansions to Jones polynomials,
i.e. at $N=2$ where only symmetric representations are relevant.

For {\it reduced} Jones polynomial, $A=q^2$, and we get
\be
J^{\cal K}_{[r]}(q) = 1+\{q\} \sum_{s=1}^r \frac{G_s^{\cal K}(q^2,q)}{[s]!\{q\}^s} \prod_{i=r-s+1}^r \{q^i\} \prod_{j=0}^{s-1}\{q^{r+j+2}\}
=  1+\{q\} \sum_{s=1}^r \frac{G_s^{\cal K}(q^2,q)}{[s]!\{q\}^s} \prod_{i=0}^{s-1} \{q^{r-i}\} \prod_{j=0}^{s-1}\{q^{r+j+2}\} =
\nn
\ee
\be
=  1+  \sum_{s=1}^r  \underbrace{\frac{G_s^{\cal K}(q^2,q)}{[s]!\{q\}^{s-1}}}_{a_s(q)}
\cdot\frac{1}{\{q^{r+1}\}} \prod_{j=-s}^{s}\{q^{r+j+1}\}
=   1+  \sum_{s=1}^r  a_s^\CK(q)
  \prod_{\stackrel{j\neq 0}{j=-s}}^{s}\{q^{r+j+1}\}\,.
\label{redJ}
\ee
Note that the sum is automatically cut of at $s=r$
(because for larger $s$ there will be a power $r+j+1=0$  with vanishing $\{q^{r+j+1}\}$),
therefore, the upper limit can be
changed for $r$-independent $\infty$.
To get rid of the factor $\frac{1}{\{q^{r+1}\}}$ one can simply omit the $j=0$ contribution to the product.


Actually, the coefficients
\be
a_s^{\cal K}(q)= \frac{G_s^{\cal K}(q^2,q)}{[s]!\{q\}^{s-1}}
\label{avsG}
\ee
are polynomials.
For defect $\delta_{\cal K}=0$ the functions $G_s^{\cal K}$ are further factorized,
\be
G_s^{\cal K}(A,q) \ \stackrel{\delta_{\cal K}=0}{=} \ F_s^\CK(A,q)\prod_{j=0}^{s-2} \{Aq^j\}
\ \Longrightarrow \ G_s^{\cal K}(q^2,q) \ \stackrel{\delta_{\cal K}=0}{=} F_s^\CK(q^2,q)\prod_{j=2}^{s} \{q^j\}
= F_s^\CK(q^2,q)\{q\}^{s-1}[s]!
\ee
with polynomial $F_s^\CK$, what explains why the ratios (\ref{avsG}) are polynomial.
For example, for the trefoil knot (defect $\delta_{3_1} = 0$):
\be
	a_1^{3_1} = - q^{-4}\,,\quad a_2^{3_1} = q^{-10}\,,\quad a_3^{3_1} = -q^{-18}\,,\quad
	a_s^{3_1} = \frac{(-)^s}{q^{s(s+3)}}\,.
\label{as31}
\ee
For the knot $4_1$ of the defect $\delta_{4_1} = 0$:
\begin{equation}
	a^{4_1}_s=1\,.
\end{equation}
For larger defects, factorization is weaker \cite{Kononov_2015}. Remarkably, for larger defects, when $G_s^{\cal K}(A,q) \sim
\prod_{j=0}^{{\rm entier}\left(\frac{s-1}{\delta_{\cal K}+1}\right)-1} \{Aq^j\} $,
polynomiality of $a_s$ persists. For example, for the knot $6_2$ of the defect $\delta_{6_2} = 1$:
\begin{equation}
		\begin{aligned}
			a_1^{6_2} &= \frac{q^4-q^2+1}{q^6}\,, \\
			a_2^{6_2} &= \frac{\left(q^2+1\right) \left(q^4-q^2+1\right) \left(q^6-q^2+1\right)}{q^{16}}\,, \\
			a_3^{6_2} &= \frac{q^{24}-q^{18}+q^{16}+2 q^{14}-q^{12}-q^{10}+q^8+q^6-q^2+1}{q^{30}}\,, \\
			a_4^{6_2} &= \frac{q^{40}-q^{32}+q^{30}+q^{28}+2 q^{26}-3 q^{22}+q^{20}+q^{18}+2 q^{16}-2 q^{12}+q^{10}+q^6-q^2+1}{q^{48}}\,.
		\end{aligned}
\end{equation}
For the knot $5_2$ of the defect $\delta_{5_2} = 0$:
\begin{equation}
\begin{aligned}
	a_1^{5_2} &= -q^4 \left(q^4+1\right)\,, \\
	a_2^{5_2} &= q^{10} \left(q^{12}+q^6+q^4+1\right)\,, \\
	a_3^{5_2} &= -q^{18} \left(q^8+1\right) \left(q^{16}+q^6+q^4+1\right)\,, \\
	a_4^{5_2} &= q^{28} \left(q^{40}+q^{30}+q^{28}+q^{26}+q^{24}+q^{20}+q^{18}+2 q^{16}+q^{14}+q^{12}+q^{10}+q^8+q^6+q^4+1\right)\,.
\end{aligned}
\end{equation}
For the knot $6_1$ of the defect $\delta_{6_1} = 0$:
\begin{equation}
	\begin{aligned}
		a_1^{6_1} &= \frac{q^4+1}{q^4}\,, \\
		a_2^{6_1} &= \frac{q^{12}+q^8+q^6+1}{q^{12}}\,, \\
		a_3^{6_1} &=  \frac{\left(q^8+1\right) \left(q^{16}+q^{12}+q^{10}+1\right)}{q^{24}}\,, \\
		a_4^{6_1} &= \frac{q^{40}+q^{36}+q^{34}+q^{32}+q^{30}+q^{28}+q^{26}+2 q^{24}+q^{22}+q^{20}+q^{16}+q^{14}+q^{12}+q^{10}+1}{q^{40}}\,.
	\end{aligned}
\end{equation}
For the $5_1$ knot with the defect $\delta_{5_1}=1$:
{\small \begin{equation}
		\begin{aligned}
			a_1^{5_1} &= -\frac{q^6+q^4+1}{q^{10}}\,, \\
			a_2^{5_1} &= \frac{q^{16}+q^{14}+q^{12}+q^{10}+q^8+q^6+q^4+1}{q^{26}}\,, \\
			a_3^{5_1} &= -\frac{\left(q^6-q^3+1\right) \left(q^6+q^3+1\right) \left(q^{18}+q^{16}+q^{14}+q^{12}+q^8+q^4+1\right)}{q^{48}}\,, \\
			a_4^{5_1} &= q^{-76}\left(q^4-q^3+q^2-q+1\right) \left(q^4+q^3+q^2+q+1\right) \left(q^8-q^6+q^4-q^2+1\right) \left(q^{10}-q^9+q^8-q^7+q^6-q^5+q^4-q^3+q^2-q+1\right)\times \\
			&\times \left(q^{10}+q^9+q^8+q^7+q^6+q^5+q^4+q^3+q^2+q+1\right) \left(q^{12}-q^8+q^6-q^2+1\right)\,.
		\end{aligned}
\end{equation}}
For the knot $6_3$ of the defect $\delta_{6_3} = 1$:
\begin{equation}
\begin{aligned}
	a_1^{6_3} &= -\frac{q^4-q^2+1}{q^2}\,, \\
	a_2^{6_3} &= \frac{(q-1)^2 (q+1)^2 \left(q^2+1\right)^2 \left(q^4-q^2+1\right)}{q^6}\,, \\
	a_3^{6_3} &= -\frac{q^{24}-q^{22}-q^{20}+2 q^{16}-3 q^{12}+2 q^8-q^4-q^2+1}{q^{12}}\,, \\
	a_4^{6_3} &= \frac{q^{40}-q^{38}-q^{36}+3 q^{30}-q^{28}-2 q^{26}-2 q^{24}+5 q^{20}-2 q^{16}-2 q^{14}-q^{12}+3 q^{10}-q^4-q^2+1}{q^{20}}\,.
\end{aligned}
\end{equation}
For the knot $7_1$ of the defect $\delta_{7_1} = 2$:
\begin{equation}
\begin{aligned}
	a_1^{7_1} &= -\frac{\left(q^4+1\right) \left(q^8+q^6+1\right)}{q^{16}}\,, \\
	a_2^{7_1} &= \frac{q^{32}+q^{30}+2 q^{28}+2 q^{26}+3 q^{24}+2 q^{22}+3 q^{20}+3 q^{18}+3 q^{16}+2 q^{14}+2 q^{12}+2 q^{10}+2 q^8+q^6+q^4+1}{q^{42}}\,, \\
	a_3^{7_1} &= -q^{-78}(q^{60}+q^{58}+2 q^{56}+3 q^{54}+4 q^{52}+4 q^{50}+6 q^{48}+6 q^{46}+8 q^{44}+8 q^{42}+9 q^{40}+9 q^{38}+10 q^{36}+ \\
	&+ 9 q^{34}+10 q^{32}+9 q^{30}+9 q^{28}+7 q^{26}+8 q^{24}+6 q^{22}+6 q^{20}+5 q^{18}+4 q^{16}+3 q^{14}+3 q^{12}+2 q^{10}+2 q^8+q^6+q^4+1)\,, \\
	a_4^{7_1} &= q^{-124}\left(q^8-q^6+q^4-q^2+1\right) \left(q^{12}-q^{11}+q^{10}-q^9+q^8-q^7+q^6-q^5+q^4-q^3+q^2-q+1\right) \times \\
	&\times\left(q^{12}+q^{11}+q^{10}+q^9+q^8+q^7+q^6+q^5+q^4+q^3+q^2+q+1\right) \times \\
	&\times (q^{64}+q^{62}+q^{60}+2 q^{58}+3 q^{56}+q^{54}+2 q^{52}+3 q^{50}+2 q^{48}+2 q^{46}+4 q^{44}+3 q^{42}+3 q^{40}+4 q^{38}+ \\
	&+3 q^{36}+2 q^{34}+4 q^{32}+2 q^{30}+q^{28}+3 q^{26}+3 q^{24}+q^{22}+2 q^{20}+2 q^{18}+q^{16}+q^{14}+q^{12}+q^8+q^6+1)\,.
\end{aligned}
\end{equation}

\subsection{Rectangular representations}

For $CZ$-factors from~\eqref{DEnr} in rectangular representation $[r^s]=r\cdot [1^s]$, see (6) in \cite{1902.04140}. With a small correction,
\be\label{rec-DE}
C^Q_{[r^s]}(q)Z_{[r^s]}^Q(A=q^N,q)
= \frac{q^{-2N|Q|}\{q\}^{2|Q|}}{(s_Q^\circ)^2} \cdot
s_{Q^\vee}^*(r)s_Q^*(s) \cdot
 s_Q^*(N+r)s_Q^*(N-s)
\ee
with $s_Q^*(r)=s_Q\{p^*(r)\}$,
$s_{Q^\vee}^*(r)=(-)^{|Q|}s_Q\{-p^*(r)\}$,
$s_Q^\circ =s_Q\{p^\circ\}$
and $p_k^*(r):=\frac{\{q^{rk}\}}{\{q^k\}}$, $p^\circ_k:=\frac{\{q\}^k}{\{q^k\}}$. Here $s_Q$ are Schur polynomials, see Appendix~\ref{sec:characters}.

Then, in particular, the differential expansions for the representation $[r^2]$ for the knots $3_1$ and $4_1$ are:
\begin{equation}\label{su(N)-[r^2]-tref}
	H_{[r r]}^{3_1}=\sum_{p=0}^{2 r}(-)^p q^{p(p-1)} A^{2 p}\left(\prod_{i=0}^{p-1} Z_{[r r]}^{(i)}\right) \cdot \sum_{k=0}^{p / 2} q^{-2 k(p+1-k)} \frac{[p+1-2 k]^2}{[k]![p+1-k]!} \frac{[r]![r+1]!}{[r-k+1]![r-p+k]!} \prod_{i=1}^k \frac{Z^{(i-2)}_{[rr]}}{Z^{(p-i)}_{[rr]}}\,,
\end{equation}
\begin{equation}\label{su(N)-[r^2]-fig-eight}
	H_{[r r]}^{4_1} {=} \sum_{p=0}^{2 r}\left(\prod_{i=0}^{p-1} Z_{[r r]}^{(i)}\right) \cdot \sum_{k=0}^{p / 2} \frac{[p+1-2 k]^2}{[k]![p+1-k]!} \frac{[r]![r+1]!}{[r-k+1]![r-p+k]!} \prod_{i=1}^k \frac{Z^{(i-2)}_{[rr]}}{Z^{(p-i)}_{[rr]}}\,,
\end{equation}
where $Z^{(i)}_{[r^s]}=\{A q^{r+i}\}\{A q^{i-s}\}$. In the $\sl_3$ case, they take especially simple form as $Z_{[rr]}^{(-1)}\big|_{A=q^3}\equiv 0$:
\begin{equation}\label{su(3)-[r^2]-tref}
	H_{[r r]}^{3_1}=\sum_{p=0}^{2 r}(-)^p q^{p(p+5)}[p+1]\left( \prod_{i=0}^{p-1} \{q^{r+i+3}\}\{q^{r-i}\} \right)\,,
\end{equation}
\begin{equation}\label{su(3)-[r^2]-fig-eight}
	H_{[r r]}^{4_1}=\sum_{p=0}^{2 r} [p+1]\left( \prod_{i=0}^{p-1} \{q^{r+i+3}\}\{q^{r-i}\} \right)\,.
\end{equation} 
We will use expressions~\eqref{su(N)-[r^2]-tref}--\eqref{su(3)-[r^2]-fig-eight} to verify formula~\eqref{KLHk1kN} in the case of $[r^2]$ representations, see Appendix~\ref{sec:checks-sl(N)}.

\setcounter{equation}{0}
\section{Melvin--Morton--Rozansky identity: infinitely-colored quantum knot invariant is inverse Alexander polynomial}\label{sec:MMR}

In this section, we show that the Kashaev limit (KL) of quantum knot invariants gives a product of the inverse Alexander polynomials. The KL can be taken either in the differential expansion (DE), see Section~\ref{sec:DE}, of quantum knot invariants by fixing $\ft=q^r$ and then extending it to an arbitrary value and taking the $q\rightarrow 1$ limit, or it can be considered in terms of perturbative expansion. The perturbative expansion of a quantum knot invariant is the series decomposition in $\hbar$ when taking $q = e^{\hbar/2}$:
\begin{equation}\label{P-pert-exp}
    P_{\mathfrak{g},r\bl}^\CK = \sum_{n=0}^\infty \sum_{m=0}^n \hbar^n \alpha_{n,m}^\CK r^m\,.
\end{equation}
In the Kashaev limit, $\hbar\rightarrow 0$\,, $r\rightarrow \infty$ and $\hbar r$ is fixed. Thus, only the largest power of $r$ survives, and
\begin{equation}
    {\rm KL}(P_{\mathfrak{g},r\bl}^\CK) = \sum_{n=0}^\infty \alpha_{n,n}^\CK (\hbar r)^n = \sum_{n=0}^\infty \alpha_{n,n}^\CK \mathfrak{h}^n \,.
\end{equation}
This series expansion can then be checked to coincide with the r.h.s. of~\eqref{main0} by taking $\ft = q^{\mathfrak{h}/2}$ and making the series expansion in $\mathfrak{h}\rightarrow 0$.

We check that the KL of quantum knot invariants equals to product of inverse Alexander polynomials step by step, starting from the statement about KL for the colored Jones polynomials in Section~\ref{sec:Jones}. Then, we discuss the KL for the symmetrically colored HOMFLY polynomials in Section~\ref{sec:symm-HOMFLY}. In Section~\ref{sec:rec-HOMFLY}, we proceed with the HOMFLY polynomials in rectangular representations. Finally, we state the generic formula in Section~\ref{sec:generic}. In Section~\ref{sec:isomorphism}, we explain how the isomorphism relations of representations of different algebras are inherited by the KL quantum knot invariants. 

\subsection{KL of colored Jones polynomials}\label{sec:Jones} 

We can now define the analytical continuation of (\ref{redJ})  from $r$ to $\ft =q^{r+1}$:
\be\label{Jones-lift}
J^{\cal K}(q|\ft) :=   1+  \sum_{s=1}^\infty  a_s^\CK(q)
  \prod_{\stackrel{j\neq 0}{j=-s}}^{s}\{\ft\cdot  q^{j}\}\,.
\ee
Then, one can take the quasiclassical limit $q=e^{\hbar/2}$ with $\hbar \longrightarrow 0$ and wonder what is this new series.
The answer is --- inverse Alexander \cite{MeMo}:
\be
\boxed{J^{\cal K}(1|\ft) = 1+  \sum_{s=1}^\infty  a_s^\CK(1)
  \{\ft\}^{2s} = \frac{1}{\Al^{\cal K}(\ft)}\,.}
\label{JDelta}
\ee
The switch $r\longrightarrow \infty$ in the upper limit of the sum~\eqref{Jones-lift} is different from~\eqref{redJ},
now $J^{\cal K}(q|\ft)$ is a series, not polynomial ---  but it is important for
the equality (\ref{JDelta}) to hold. The same non-polynomiality of the ``physical'' $\sl_{N>0}$ case holds for an arbitrary positive $N$, see~\eqref{AlinvN}. However, the polynomiality restores for $N<0$, though it is currently unclear how to extend this observation to the generic formula~\eqref{generic-main}. 

Formula~\eqref{JDelta} can be easily proved for defect-zero knots provided~\eqref{FsK0}, see Section~\ref{sec:KL-defect-zero}. Still, it remains non-obvious (but valid) for other defects.

For example, from (\ref{as31})
\be
\sum_{s=0}^\infty (-)^s \{\ft\}^{2s} = \frac{1}{1+\{\ft\}^2} = \frac{1}{\ft^2-1+\ft^{-2}}
= \frac{1}{{\rm Al}^{3_1}(\ft)}\,.
\ee
Likewise, for a few more sample knots with different defects ($\delta_{3_1}=\delta_{5_2}=\delta_{6_1}=0$, $\delta_{5_1}=\delta_{6_2}=\delta_{6_3}=1$, $\delta_{7_1}=2$):
\be
\sum_{s=0}^\infty a_s^{5_1}(1) \{\ft\}^{2s} = 1-3\{\ft\}^2 + 8\{\ft\}^4-21\{\ft\}^6 +55\{\ft\}^8 + \ldots
=\frac{1}{1+3\{\ft\}^2+\{\ft\}^4 } = \frac{1}{{\rm Al}^{5_1}(\ft)}, \nn \\
\sum_{s=0}^\infty a_s^{5_2}(1) \{\ft\}^{2s} = 1-2\{\ft\}^2 + 4\{\ft\}^4-8\{\ft\}^6 +16\{\ft\}^8 + \ldots
=\frac{1}{1+2\{\ft\}^2} = \frac{1}{{\rm Al}^{5_2}(\ft)}, \nn \\
\sum_{s=0}^\infty a_s^{6_1}(1) \{\ft\}^{2s} = 1+2\{\ft\}^2 + 4\{\ft\}^4+8\{\ft\}^6 +16\{\ft\}^8 + \ldots
=\frac{1}{1-2\{\ft\}^2} = \frac{1}{{\rm Al}^{6_1}(\ft)}, \nn \\
\sum_{s=0}^\infty a_s^{6_2}(1) \{\ft\}^{2s} = 1+\{\ft\}^2 + 2\{\ft\}^4+3\{\ft\}^6 +5\{\ft\}^8 + \ldots
=\frac{1}{1-\{\ft\}^2-\{\ft\}^4 } = \frac{1}{{\rm Al}^{6_2}(\ft)}, \nn \\
\sum_{s=0}^\infty a_s^{6_3}(1) \{\ft\}^{2s} = 1-\{\ft\}^2 + \{\ft\}^6 - \{\ft\}^8 + \ldots
=\frac{1}{1+\{\ft\}^2+\{\ft\}^4 } = \frac{1}{{\rm Al}^{6_3}(\ft)}, \nn \\
\sum_{s=0}^\infty a_s^{7_1}(1) \{\ft\}^{2s} = 1-6\{\ft\}^2 + 31\{\ft\}^4-157\{\ft\}^6 +793\{\ft\}^8 - \ldots
=\frac{1}{1+6\{\ft\}^2+5\{\ft\}^4+ \{\ft\}^6} = \frac{1}{{\rm Al}^{7_1}(\ft)}, \nn \\
\ldots
\ee
We keep notation ${\rm Al}(q)$ for the polynomial in the fundamental representation:
${\rm Al}(q)={\rm Al}_{[1]}(q)={\rm Al}_{\Box}(q)$.

\subsection{KL of symmetrically colored HOMFLY polynomials}\label{sec:symm-HOMFLY}

It is instructive to see what happens if we lift a restriction to Jones polynomials, i.e. to $N=2$.
As already mentioned, symmetric representations $[r]$ are  no longer distinguished for $N>2$,
while differential expansion  for generic representations becomes more involved \cite{BM1}.
Still, if we restrict to symmetric representations, then
\be\label{ext-H-su(N)}
H_{[r]}^{\cal K}(A=q^N,q) = 1 + \sum_{s=1}^\infty \tilde a^{\cal K}_{N,s}(q)\cdot
\frac{\prod_{j=-s}^{N-2+s} \{q^{r+1+j}\}}{\prod_{j=0}^{N-2} \{q^{r+1+j}\}}
\ee
with
\be
\tilde a^{\cal K}_{N,s}(q) := [N-1]
\cdot \frac{G_s^\CK(A=q^N,q)}{[s]!{\{q\}^{s-1}}}
\ee
for an arbitrary $N$.

The double-scaling (Kashaev) limit of the sum
\be
\boxed{
{\rm KL}\Big(H^{\cal K}_{[r]}\Big) =
1+\sum_{s=1}^\infty  \tilde a^{\cal K}_{N,s}(1)\{\ft\}^{2s} = \frac{1}{\Al^{\CK}(\ft)^{N-1}}
}
\label{AlinvN}
\ee
with $\ft = q^r$
is a direct generalization of (\ref{JDelta}) to an arbitrary $N\geq 2$. It is true for an arbitrary knot with any defect, see checks in Appendix~\ref{sec:checks-sl(N)}. Still, it is especially simple to see for ${\cal K}=4_1$, when $G_s^{4_1} = \prod_{i=0}^{s-2} \{Aq^i\}$,
and $\tilde a^{4_1}_{N,s}(q) =   \frac{[N+s-2]!}{[s]![N-2]!}$.
Then,
\be
\sum_{s=0}^\infty  \tilde a^{4_1}_{N,s}(1)\{\ft\}^{2s} = \sum_{s=0} \frac{(N+s-2)!}{s!(N-2)!}\{\ft\}^{2s}
= (1-\{\ft\}^2)^{-(N-1)} = \frac{1}{\Al^{4_1}(\ft)^{N-1}}\,.
\label{KL41}
\ee
For other defect-zero knots, equation~\eqref{AlinvN} is also rather obvious if~\eqref{FsK0} holds, see Section~\ref{sec:KL-defect-zero}. However, a non-trivial fact that~\eqref{AlinvN} is valid for any defect.

One more reformulation of (\ref{AlinvN}) is provided by the transition from the double series~\eqref{P-pert-exp}
\be
	H_{[r]}^\CK(q,A=q^N) = \sum_{n=0}^\infty \sum_{m=0}^n \alpha^{(N)}_{n,m} \hbar^n r^{m}
\ee
(note that always $n\geq m$ \cite{bar1996melvin}) to a diagonal one, with a conclusion
\be
	\sum_{n=0}^\infty \alpha^{(N)}_{n,n} (\hbar r)^n = \sum_{n=0}^\infty \alpha^{(N)}_{n,n} \mathfrak{h}^n =  \frac{1}{(\Al^\CK_{[1]}(\ft = e^{\mathfrak{h}/2}))^{N-1}}\,.
\ee

\subsection{KL of HOMFLY polynomials in rectangular representations}\label{sec:rec-HOMFLY} 

In the Kashaev limit $r\longrightarrow \infty,\, q\longrightarrow 1$, dominant in~\eqref{rec-DE} become the contributions
of $p_1^*(r)$ with $k=1$, so that  $\frac{\{q\}^{2|Q|}}{(s_Q^\circ)^2} \cdot
s_{Q^\vee}^*(r)  \cdot
 s_Q^*(N+r)  \longrightarrow q^{2r|Q|}= \{\ft\}^{2|Q|}$
Thus, for ${\cal K}=4_1$, we get
\be
{\rm KL}\Big(H^{4_1}_{[r^s]}\Big)
= \left.\sum_Q \{\ft\}^{2|Q|} s_Q^*(s) s_Q^*(N-s)\right|_{q=1}
\ \stackrel{\rm Cauchy\ id}{=}\ \left.\exp\left(\sum_{k=0}^\infty \frac{\{\ft\}^{2k} p^*_k(s)p_k^*(N-s)}{k}\right)\right|_{q=1}
=\nn \\
= \exp\left(\sum_{k=0}^\infty s (N-s)\frac{\{\ft\}^{2k}  }{k}\right)
= (1-\{\ft\}^2)^{-s(N-s)}
  = \frac{1}{\Al^{4_1}(\ft)^{s(N-s)}}\,,
\label{KLrect41}
\ee
which is the direct generalization of (\ref{KL41}).

One can assume that this remains true for any ${\cal K}$:
\be
\boxed{
{\rm KL}\Big(H^{\cal K}_{[r^s]}\Big) {=} \frac{1}{\Al^{\cal K}(\ft)^{s(N-s)}}\,.
}
\label{KLrect}
\ee
For other knots, it is unclear why this relation holds. We provide many checks of this formula, see Section~\ref{sec:checks0} and Appendix~\ref{sec:checks-sl(N)}. Namely, we have verified it for 2-strand torus knots, the knots $5_2$, $6_1$, $7_2$.

\subsection{Generic case}\label{sec:generic} 

In this subsection, we provide the generic claim on the connection between Kashaev limit quantum knot invariants for an arbitrary simple Lie algebra and its representation of highest weight:
\begin{equation}\label{generic-main}
	\boxed{{\cal P}^\CK_{\mathfrak{g},\boldsymbol{\lambda}}(\ft) = \frac{1}{\prod\limits_{\boldsymbol{\alpha}>0} {\rm Al}^\CK(\ft^{(\bl,\boldsymbol{\alpha})})} = \frac{1}{\prod\limits_{\boldsymbol{\alpha}>0} {\rm Al}_{(\bl,\boldsymbol{\alpha})}^\CK(\ft)}\,.}
\end{equation}
Here, ${\cal P}^\CK_{\mathfrak{g},\bl}(\ft)$ is the Kashaev limit of the quantum knot invariant $P^\CK_{\mathfrak{g},\bl}(q)$, $\bl$ is the highest weight\footnote{In the case of classical Lie algebras, it is more natural to enumerate the KL quantum knot invariants not by the highest weight $\bl$, but by the corresponding Young diagram $R_{\bl}$, because for $B_n$ and $D_n$ series the expression for $\bl$ depends on $n$. Still,~\eqref{main0} is valid for any fixed $n$, but the description of KL looks better in terms of Young diagrams for any $n$, see~\eqref{so-gen-first}--\eqref{so-gen-last}
	--- to be compared with particular examples~\eqref{Kt-so(3)}--\eqref{so-last} in terms of $\bl$.}. Mostly, we consider the highest weight $\bl$
built from the 1-parameter family of representations $R=[k_1 r,\dots,k_n r]$ with coprime non-negative integers $k_i$, $i=1,\dots,n$ and $n$ being the rank of a Lie algebra $\mathfrak{g}$. Still,~\eqref{main0} seems to hold in the non-coprime case. For example, in Section~\ref{sec:Vogel}, we consider the series starting from the $\sl_N$ adjoint representation: $[2r,r^{N-2}]$. In the case of $\sl_2$, it reduces to the ray $[2r]$, which is exactly what~\eqref{main0} predicts in this case. The product of fundamental Alexander polynomials is taken over all positive roots $\boldsymbol{\alpha}$. The bracket $( \bullet, \bullet )$ is the standard scalar product, for which $(\bo_i,\ba_j) = \frac{1}{2}(\ba_j,\ba_j)\delta_{ij}$, where $\bo_i$ are fundamental weights and $\ba_j$ are positive simple roots. Due to the property of the Alexander polynomials $\Al^\CK_{[r]}(\ft) = \Al^\CK(\ft^r)$, we also write this product through symmetrically colored Alexander polynomials. 












Mostly, we check property~\eqref{generic-main} perturbatively. Namely, for the quantum knot invariant we have the following perturbative expansion:
\begin{equation}
	P^\CK_{\mathfrak{g},r\bl}(q=e^{\hbar/2}) = \sum_{n=0}^\infty \sum_{m=0}^n \alpha^\CK_{n,m} \hbar^n r^m\,.
\end{equation}
Then, the claim is that
\begin{equation}
	{\cal P}^\CK_{\mathfrak{g},\bl}(\ft=q^r) = \sum_{n=0}^\infty \alpha_{n,n}^\CK (\hbar r)^n = \sum_{n=0}^\infty \alpha_{n,n}^\CK \mathfrak{h}^n = \frac{1}{\prod\limits_{\boldsymbol{\alpha}>0} {\rm Al}^\CK(\ft^{(\bl,\boldsymbol{\alpha})})}\,.
\end{equation}
To check this fact, we expand the r.h.s. at $\ft = e^{\mathfrak{h}/2}$, $\mathfrak{h}\rightarrow 0$. An alternative verification is possible for $U_q(\sl_N)$ quantum knot invariants for which the DE is known for rectangular representations $[r^s]$, see Section~\ref{sec:DE}. See all checks in Appendix~\ref{sec:checks}.

To verify claim~\eqref{generic-main} via the perturbative expansion, we need to compute quantum knot invariants. The simplest ones are for 2-strand torus knots $T[2,n]$ with odd $n$ --- they are calculated only through quantum dimensions and quantum $\CR$-matrices eigenvalues, see Appendix~\ref{sec:dims-Casimirs-R-matrices}. Up to a monomial factor (that can be established from the unit value for the unknot $=T[2,1]=T[2,-1]$), we have:
\begin{equation}
    P^{T[2,n]}_{\mathfrak{g},\bl} = \sum_{\bl_i \in \bl \otimes \bl} \Lambda_{\bl_i}^{-n} {}_q\dim_{\bl_i}^{\mathfrak{g}}\,.
\end{equation}
The generic formula for quantum dimension is given in~\eqref{qdim-gen}. $\CR$-matrices eigenvalues are expressed through quadratic Casimir eigenvalues, see~\eqref{R-mat-eigen-gen}, where the formula for these Casimir eigenvalues can be seen in~\eqref{Casimir-gen}.

\subsection{Checks}\label{sec:checks0}

In this section we list the checks of~\eqref{main0}. The order in $\hbar$ is bounded as, for torus knots, it becomes hard to derive decompositions of tensor product of representations via the Adams rule, and for other knots, it is hard to compute quantum knot invariants and $\CR$-matrices.

For HOMFLY polynomials, we consider 2-strand torus knots and the knots $4_1$, $5_2$, $6_1$, $7_2$. We compute other quantum knot invariants only for 2-strand torus knots because of lack of quantum $\CR$-matrices for other Lie algebras. Torus knots are particularly interesting because they possess the maximum possible defects for a given number of crossings.

\paragraph{Algebra $\sl_N$.} For the $\sl_N$ Lie algebra, we have validated formula~\eqref{main0} for the following knots, series of representations and orders in $\hbar$:

\begin{equation}
    \begin{tabular}{|c||ccccccccc|}
    \hline
        knot & & & & & & $T[2,2k+1]$ & & & \\
    \hline
        series & $[r]$ & $[r^2]$ & $[r^3]$ & $[r^4]$ & $[2r,r]$ & $[3r,r]$ & $[3r,2r]$ & $[2r,r,r]$ & $[2r,r^{N-2}]$ \\
    \hline
        $\bl$ & $\bo_1$ & $\bo_2$ & $\bo_3$ & $\bo_4$ & $\bo_1 + \bo_2$ & $2\bo_1 + \bo_2$ & $\bo_1+2\bo_2$ & $\bo_1 + \bo_3$ & $\bo_1 + \bo_{N-1}$ \\
    \hline
        order & 10 & 5 & 4 & 4 & 4 & 4 & 4 & 4 & 4 \\
    \hline 
        $N$ & $N$ & $N$ & $N$ & $N$ & $N$ & $N$ & $N$ & $N$ & $N$ \\
    \hline
    \end{tabular}
\end{equation}

\begin{equation}
    \begin{tabular}{|c||ccccccc||cccc|}
    \hline
        knot & & & & $5_2$ & & & & & & $4_1$ & \\
    \hline
        series & $[r]$ & $[r^2]$ & $[r^3]$ & $[r^4]$ & $[2r,r]$ & $[3r,r]$ & $[3r,2r]$ & $[r^s]$ & $[2r,r]$ & $[3r,r]$ & $[3r,2r]$ \\
    \hline
        $\bl$ & $\bo_1$ & $\bo_2$ & $\bo_3$ & $\bo_4$ & $\bo_1 + \bo_2$ & $2\bo_1+\bo_2$ & $\bo_1+2\bo_2$ & $\bo_s$ & $\bo_1+\bo_2$ & $2\bo_1 + \bo_2$ & $\bo_1 + 2\bo_2$ \\
    \hline
        order & 10 & 8 & 6 & 2 & 4 & 2 & 2 & $\infty$ & 4 & 2 & 2 \\
    \hline 
        $N$ & $N$ & $N$ & $N$ & $N$ & 3 & 3 & 3 & $N$ & 3 & 3 & 3 \\
    \hline
    \end{tabular}
\end{equation}

\begin{equation}
    \begin{tabular}{|c||ccccc||ccccc|}
    \hline
        knot & & & & $6_1$ & & & & $7_2$ & & \\
    \hline
        series & $[r]$ & $[r^2]$ & $[2r,r]$ & $[3r,r]$ & $[3r,2r]$ & $[r]$ & $[r^2]$ & $[2r,r]$ & $[3r,r]$ & $[3r,2r]$ \\
    \hline
        $\bl$ & $\bo_1$ & $\bo_2$ & $\bo_1+\bo_2$ & $2\bo_1 + \bo_2$ & $\bo_1 + 2 \bo_2$ & $\bo_1$ & $\bo_2$ & $\bo_1 + \bo_2$ & $2\bo_1 + \bo_2$ & $\bo_1 + 2\bo_2$ \\
    \hline
        order & 10 & 6 & 5 & 2 & 2 & 6 & 6 & 5 & 2 & 2 \\
    \hline 
        $N$ & $N$ & 3,4 & 3 & 3 & 3 & $N$ & 3,4 & 3 & 3 & 3 \\
    \hline
    \end{tabular}
\end{equation}

\paragraph{Algebra $\so_N$.} For the $\so_N$ Lie algebra for an arbitrary $N$, we have checked formula~\eqref{main0} for any 2-strand torus knot $T[2,2k+1]$ for the following series of representations and orders in $\hbar$:
\begin{equation}
\begin{tabular}{|c||cccccccc|}
    \hline
    series & $[r]$ & $[r^2]$ & $[r^3]$ & $[r^4]$ & $[2r,r]$ & $[3r,r]$ & $[3r,2r]$ & $[2r,r,r]$ \\
    \hline
    order & 10 & 7 & 4 & 4 & 6 & 6 & 6 & 6 \\
    \hline
\end{tabular}
\end{equation}

\paragraph{Algebra $\sp_N$.} For the $\sp_N$ Lie algebra for an arbitrary $N$, we have checked formula~\eqref{main0} for any 2-strand torus knot $T[2,2k+1]$ for the following series of representations and orders in $\hbar$:
\begin{equation}
\begin{tabular}{|c||cccccccc|}
    \hline
    series & $[r]$ & $[r^2]$ & $[r^3]$ & $[r^4]$ & $[2r,r]$ & $[3r,r]$ & $[3r,2r]$ & $[2r,r,r]$ \\
    \hline
    order & 10 & 7 & 4 & 4 & 6 & 6 & 6 & 6 \\
    \hline
\end{tabular}
\end{equation}

\paragraph{Exceptional algebras.} We have verified formula~\eqref{main0} for any 2-strand torus knot $T[2,2k+1]$ for the following exceptional algebras, series of representations and orders in $\hbar$:

\begin{equation}
\begin{tabular}{|c||ccc|ccccc|}
\hline
    algebra & & $\mathfrak{g}_2$ & & & & $\mathfrak{f}_4$ & & \\
    \hline
    series & $r\bo_1$ & $r\bo_2$ & $r(\bo_1+\bo_2)$ & $r\bo_1$ & $r\bo_2$ & $r\bo_3$ & $r\bo_4$ & $r(\bo_1+\bo_2)$ \\
    \hline
    order & 10 & 10 & 7 & 7 & 4 & 5 & 8 & 2 \\
    \hline
\end{tabular}
\end{equation}
\begin{equation}
\begin{tabular}{|c||cccccc|ccc|c|}
	\hline
	algebra & & & $\mathfrak{e}_6$ & & & & & $\mathfrak{e}_7$ & & $\mathfrak{e}_8$ \\
	\hline
	series & $r\bo_1$ & $r\bo_2$ & $r\bo_3$ & $r\bo_4$ & $r\bo_5$ & $r\bo_6$ & $r\bo_1$ & $r\bo_2$ & $r\bo_3$ & $r\bo_1$ \\
	\hline
	order & 9 & 4 & 3 & 4 & 9 & 6 & 5 & 2 & 2 & 3 \\
	\hline
\end{tabular}
\end{equation}

\subsection{On the isomorphism relations}\label{sec:isomorphism}

In this subsection, we demonstrate that the isomorphism relations between different simple Lie algebras are inherited by KL quantum knot invariants.

\paragraph{$\so_3 \cong \sp_2 \cong \sl_2$.} The representation $[2r]=2r\bo$ of $\sl(2)$ is isomorphic to the representation $[r]=2r\bo$ of $\so(3)$ and isomorphic to the representation $[r]=r\bo$ of $\sp(2)$. These representations lie in the same series for the KL quantum link invariants. 

\paragraph{$\so_4\cong \sl_2 \oplus \sl_2$.} The quantum knot invariants are related as follows:
\begin{equation}
	K_{[r]}^\CK = (H_{[r]}^\CK)^2\,, \quad K_{[r^2]}^\CK = H_{[2r]}^\CK\,,
\end{equation}
where we denote $K$ the Kauffman polynomial. These relations lift to the KL link invariants.

\paragraph{$\so_6 \cong \sl_4$.} The representation $[r^2]=r\bo_2$ of $\sl_4$ is isomorphic to the representation $[r]=r\bo_1$ of $\so_6$. These representations lie in different series for the KL quantum link invariants, and we indeed observe that the r.h.s. of
\begin{equation}
		{\cal P}_{\mathfrak{sl}(4),[1,1]}^\CK(\ft) = \frac{1}{\Al_{[1]}(\ft^{(\bo_2,\boldsymbol{\alpha}_2)})\Al_{[1]}(\ft^{(\bo_2,\boldsymbol{\alpha}_1+\boldsymbol{\alpha}_2)})\Al_{[1]}(\ft^{(\bo_2,\boldsymbol{\alpha}_2+\boldsymbol{\alpha}_3)})\Al_{[1]}(\ft^{(\bo_2,\boldsymbol{\alpha}_1+\boldsymbol{\alpha}_2+\boldsymbol{\alpha}_3)})} = \frac{1}{(\Al_{[1]}(\ft))^4}
\end{equation}
is equal to the r.h.s. of
\begin{equation}
	{\cal P}_{\so(6),[1]}^\CK(\ft) = \frac{1}{\Al_{[1]}(\ft^{(\bo_1,\boldsymbol{\alpha}_1)})\Al_{[1]}(\ft^{(\bo_1,\boldsymbol{\alpha}_1+\boldsymbol{\alpha}_2)})\Al_{[1]}(\ft^{(\bo_1,\boldsymbol{\alpha}_1+\boldsymbol{\alpha}_3)})\Al_{[1]}(\ft^{(\bo_1,\boldsymbol{\alpha}_1+\boldsymbol{\alpha}_2+\boldsymbol{\alpha}_3)})} = \frac{1}{(\Al_{[1]}(\ft))^4}\,.
\end{equation}
The representation $[2r,r,r]$ of $\sl_4$ is isomorphic to the representation $[r^2]$ of $\so_6$.

In general, the representation $[r_1+r_2,r_1+r_3,r_2+r_3]=(r_2-r_3)\bo_1 + (r_1 - r_2)\bo_2 + (r_2+r_3)\bo_3$ of $\sl_4$ is isomorphic to the representation $[r_1,r_2,r_3]=(r_1-r_2)\bo_1+(r_2+r_3)\bo_2+(r_2-r_3)\bo_3$ of $\so_6$. The set of scalar products $(\bl,\boldsymbol{\alpha})$ turns out to be the same as the roots and weights of $\so_6$ are just reshuffled ones of $\sl_4$. Thus, the product of Alexander polynomials coincide in these two cases.

\paragraph{$\so_5 \cong \sp_4$.} The following representations are isomorphic: $[r_1+r_2,r_1-r_2]_{\sp_4} = 2r_2 \bo_1 + (r_1-r_2)\bo_2 \cong [r_1,r_2]_{\so_5}=(r_1-r_2)\bo_1 + 2r_2 \bo_2$. The corresponding Kashaev limit quantum knot invariants obviously coincide, because the root systems of $\so_5$ and $\sp_4$ are related by the following permutation: $\ba_1 \leftrightarrow \ba_2$.

\subsection{Kashaev limit for defect-zero knots}\label{sec:KL-defect-zero}
 
For defect-zero knots \cite{Kononov_2015,morozov2022evolution,arxiv.2205.12238,LM,2610.28531} (twisted, double braids, antiparallel 3-pretzels, etc),
the differential expansion for symmetric representations says
\be 
H^\CKO_{[r]}\!(A=q^N,q) = \sum_{s=0}^r \frac{[N+s-2]!}{[s]![N-2]!} 
\frac{\prod_{j=-s}^{N+s-2} \{\bt \,q^j\}}{\prod_{j=0}^{N-2} \{\bt \,q^j\}}
F_s^\CKO\!(A=q^N,q)\,,
\ee
where $\bt = q^{r+1}$.
In Kashaev limit (KL), $q=1$ with $\bt$ fixed, so that
\be 
\KL(H^\CKO_{[r]}(q^N,q)) = \sum_{s=0}^\infty \frac{(N+s-2)!}{s!(N-2)!} \{\bt\}^{2s} F_s^\CKO\!(1)\,.
\label{KLDEK0} 
\ee 
In particular, at $N=2$
\be 
\KL(J^\CKO) = \sum_{s=0}^\infty   \{\bt\}^{2s} F_s^\CKO\!(1) = \frac{1}{\Al^\CKO\!(\bt)}
\label{KL2}
\ee
with the Alexander polynomial $\Al^\CK(q) := H_{[1]}^\CK(A=1,q)$,  
and, further,\footnote{It is in fact true for an arbitrary defect,
therefore, we write $\CK$ instead of $\CKO$.
The same concerns its further generalization (\ref{KLmu}) below.
However, all the surrounding formulas with $F^\CKO$ rather than $G^\CK$ make sense only for defect zero.
They can be actually promoted to $G^\CK$ at an arbitrary $\delta_\CK$, but it will make them 
somewhat longer and less transparent.} 
\be 
\KL(H_{[r]}^\CK(q^N,q)) =  \frac{1}{\Big(\Al^\CK(\bt)\Big)^{N-1}}\,. 
\label{KLN}
\ee
The Melvin--Morton--Rozansky \cite{MeMo} formula (\ref{KL2}) is by itself a non-trivial statement 
about the DE coefficients $F_s(1)$.
In fact, it reduces to a simpler statement (\ref{FsK0}) if we consider non-positive $N$ in (\ref{KLN}) \cite{2610.28531}.
Binomial coefficients are then non-vanishing only for $s\leq |N|+1$, 
$\frac{(N+s-2)!}{s!(N-2)!} = (-)^s\frac{(|N|+1)!}{s!(|N|+1-s)!}$,
and for $N=0$,
\be 
\KL(H_{[r]}^\CKO(q^0,q)) = 1 - F_1^\CKO\!(1) \{\bt\}^2  
= \Al^\CKO\!(\bt) 
\ee 
is indeed the Alexander for defect-zero knot \cite{Kononov_2015}.
For $N=-1$ we would get
\be
\KL(H_{[r]}^\CKO(q^{-1},q)) = 1 - 2F_1^\CKO\!(1) \{\bt\}^2 + F_2^\CKO\!(1) \{\bt\}^4 
= \left(\Al^\CKO\!(\bt)\right)^2\,,
\ee
what is true, since one can check that actually  $F_2^\CKO\!(1) =  \left(F_1^\CKO\!(1)\right)^2$.
Likewise, in general, for  $\KL(H_{[r]}^\CKO(q^{1-s},q))$ we need 
\be 
F_s^\CKO\!(1) =  \left(F_1^\CKO\!(1)\right)^s\,.
\label{FsK0}
\ee
If this relation for $F_s$ at $q=1$ is known, 
we can apply it directly to (\ref{KLDEK0}) to deduce (\ref{KL2}),
without a need to use non-positive $N$.
 
Transition from (\ref{KL2}) to (\ref{KLN}) is obvious when $F_s=1$, i.e. for $\CK = 4_1$,
and --- by (\ref{FsK0}) --- for all other defect-zero knots.
Generalization to arbitrary defects is also true, but somewhat less apparent. 
 
Equation (\ref{KLN}) has a non-trivial generalization to KL for an arbitrary weight $r{\bl}$, 
associated with the Young diagram $[r k_1,\dots,r k_{N-1}]$ 
by the rule ${\bl}=\sum_{i=1}^{N-1} (k_i-k_{i+1}){\bo}_i$,
\be 
\KL(H_{r\bl}^\CK) = \prod_{\ba > 0} \frac{1}{ \Al^\CK(\bt^{\ba\bl}) }
\label{KLmu}
\ee
This implies (\ref{KLN}) for ${\bl} = {\bo}_1$, i.e. for the Young diagram $[1]$,
because such ${\bo}_1\ba =1$ for exactly $N-1$ positive roots of $\sl_N$.
 
The question is if this formula can be lifted from Kashaev limit to $H^\CK_{\bl}(A=q^N,q)$
at $q\neq 1$, i.e. what is the entry at the right upper corner of the following table:
 
\be\label{KL-tab}
\begin{array}{|ccccc|}
\hline &&&& \\
H^\CKO_{[r]}  = \sum_{k=0}^r \frac{[N+k-2]!}{[k]![N-2]!}
\frac{\prod_{j=-k}^{N+k-2} \{\bt q^j\}}{\prod_{j=0}^{N-2} \{\bt q^j\}}
F_k^\CKO\!(A=q^N,q) &&&& H_{r\bl}^\CK = \  ? \\ &&&&\\
\downarrow &&&& \downarrow \\ &&&&\\
\KL(J_{[r]}^\CKO) = \sum_{k=0}^\infty   \{\bt\}^{2k} F_k^\CKO\!(1) = \frac{1}{\Al^\CKO\!(\bt)}
&&  \longleftarrow  &&
\KL(H_{r\bl}^\CK) = \prod_{\ba >0} \frac{1}{ \Al^\CK(\bt^{\ba\bl}) } \\
&&&& \\
\hline
\end{array}
\ee

DE in rectangular representations $[r^i]$
\cite{1605.09728,Kononov_2016,1902.04140}
allows to study $\KL(H^\CKO)$ for directions $[1^i]$,
associated with other fundamental weights ${\bo}_i$.
 
Another known DE, for non-rectangular $[r,1]$
\cite{Morozov_2018,Morozov_2019}
is not enough to describe any KL --- for this we need to know the whole series like $[rk_1,rk_2]$
with coprime $k_1$ and $k_2$, ---
still it can be useful in analysis of the first line of the table.

\setcounter{equation}{0}
\section{Partial Vogel universality}\label{sec:Vogel}

In this section, we explore the application of our main result~\eqref{main0}
to the phenomena of the {\it Vogel universality} --- 
a mysterious property of a representation theory,
restricted in two seemingly unrelated ways:
to adjoint sector and to quantities, related to knots.
 
The phenomenon is that some characteristics of simple Lie algebras (see below)
can be expressed through three parameters $\alpha,\beta,\gamma$,
listed in the table:
\be
	\renewcommand{\arraystretch}{1.5}
\begin{array}{|c|c|c|c|}
	\hline   
	\text{algebra} & \alpha & \beta & \gamma  \\
	\hline  
	\sl_N &    -2 & 2 & N \\
	\hline  
	\so_N & -2 & 4 & N-4 \\
	\hline
	\sp_N  & -2 & 1 & \hbox{\small {$\frac{1}{2}$}}N+2\\
	\hline  
	\mathfrak{exc}_N & -2 & N+4 & 2N+4 \\
	\hline
\end{array}
\label{VogelT}
\ee
where all exceptional simple Lie algebras belong to the $\mathfrak{exc}$ line at special values of parameter:

\be
	\renewcommand{\arraystretch}{1.5}
\begin{array}{|c||c|c|c|c|c|c|c|c|c|c|c|c|}
	\hline 
	N & -1  & -2/3 &0 & 1 & 2 & 4 & 8 \\
	\hline  
	\mathfrak{exc}_N & \sl_3 & \mathfrak{g}_2 & \so_8 & \mathfrak{f}_4 & \mathfrak{e}_6 & \mathfrak{e}_7 & \mathfrak{e}_8 \\
	\hline
\end{array}
\label{VogelExc}
\ee
For example, it is possible to express the dimension of a Lie algebra by the following formula \cite{Vogel}:

\begin{equation}
	\dim \mathfrak{g} = \frac{(\alpha - 2t)(\beta - 2t)(\gamma - 2t)}{\alpha \beta \gamma }\,,
	\label{eq:universal-dim}
\end{equation}
where $t=\alpha+\beta+\gamma$.

There are other features that can be universalized:

\begin{enumerate}
	\item[1)] dimensions of representations appearing in decomposition of power of the adjoint representation~\cite{landsberg2006universal}; 
	\item[2)] eigenvalues of Casimir operators~\cite{mkrtchyan2012casimir,isaev2022split}; 
	\item[3)] volume of simple Lie groups~\cite{khudaverdian2017universal}; 
	\item[4)] quantum knot invariants~\cite{mironov2016universal}; etc.
\end{enumerate}

Notably, most universal formulae work only in the adjoint sector,
i.e. for tensor powers of the adjoint representation and their irreducible components.
Also, they are symmetric and homogeneous expressions of  $\alpha,\beta,\gamma$.
There are some universality formulas beyond adjoint sector \cite{Isaev,Sharov} ---
but their exact status is still obscure.
As we will see, somewhat  {\bf similar is the status of Vogel universality for
Kashaev limits:  it is nearly present in adjoint sector --- though not always,
and symmetricity is sometimes violated}.
These examples will add to the existing controversy about universality ---
in quite a non-trivial way and in quite a nontrivial subject,
which is somewhere at the boarder of representation and knot theories.

The HOMFLY invariants are analytic polynomials in $q$ and $A=q^N$, thus, it is not surprising that its KL depends on $N$ analytically. Due to the same reasoning, it is also natural that there is $N$-dependent KL of the Kauffman polynomials. Then, one can parametrize these two KL knot invariants by two values, in other words, get the universal for $\sl_N$ and $\so_N$ answer in terms of some parameters $\alpha=-2$, $\beta$, $\gamma$. A first surprising thing is that for the adjoint sector, (almost all) exceptional algebras have analytic in $N$ KL knot invariants, i.e. the answers lie on the same line. Second, KL of exceptional knot invariants is described by the same parameters $\alpha$, $\beta$, $\gamma$.

\subsection{Adjoint sector}

The adjoint sector consists of tensor powers of the adjoint representation and irreducible components of their decomposition into the direct sum. In general, there is no analytic description of the adjoint sector for any Lie algebra, i.e. there is no definite enumeration of representations highest weights forming the adjoint sector. Thus, we consider separate examples. We rely on the description of $\adj^{\otimes 2}$, $\adj^{\otimes 3}$, $\adj^{\otimes 4}$ given by A. Isaev and co-authors. Their components are separated by the values of split Casimir operator and are known to possess the universal description. 

The adjoint representation of simple Lie algebras has the following Young diagrams/highest weight vectors:
\begin{equation}\label{adj}
\begin{aligned}
    	\sl_N&:\; \bo_1 + \bo_{N-1} = [2,1^{N-2}]\,,\\ 
        \so_4&:\; 2 \bo_1\,,\quad \so_5:\; 2\bo_2\,,\quad \so_6:\; \bo_2 + \bo_3\,,\quad \so_{N>6}:\; \bo_2\,,\quad \so_{N>3}:\; [1,1]\,,\\ 
        \sp_N&:\; 2\bo_1 = [2]\,,\quad \mathfrak{g}_2:\; \bo_2\,,\quad \mathfrak{f}_4:\; \bo_1\,,\quad \mathfrak{e}_6: \; \bo_6\,,\quad \mathfrak{e}_7:\; \bo_1\,,\quad \mathfrak{e}_8:\; \bo_7\,.
\end{aligned}
\end{equation}
The tensor square of the adjoint representation decomposes as follows:
\begin{equation}
	\adj^{\otimes 2} = \underbrace{(\varnothing \oplus Y_2(\alpha) \oplus Y_2(\beta) \oplus Y_2(\gamma))}_{{\rm Sym}^2 \adj} \oplus \underbrace{(\adj \oplus X_2)}_{\Lambda^2 \adj}\,.
\end{equation}
It is easy to determine the $X_2$ representation as it lies in the antisymmetric square and differs from the adjoint representation. Namely, the $X_2$ representation corresponds to the following highest weights of simple Lie algebras:
\begin{equation}\label{X2-reps}
\begin{aligned}
    	\sl_{N>2}&:\; \bo_2 + 2 \bo_{N-1} = [3,3,2^{N-3}]\,, \\ 
        \so_6&:\; \bo_1 + 2\bo_2\,,\quad \so_7:\; \bo_1 + 2\bo_3\,,\quad \so_8:\; \bo_1 + \bo_3 + \bo_4\,,\quad \so_{N>8}: \; \bo_1 + \bo_3\,,\quad \so_{N>5}:\; [2,1,1]\,,\\ 
        \sp_N&: \; 2\bo_1 + \bo_2 = [3,1]\,,\quad {\mathfrak g}_2:\; 3\bo_1\,, \quad \mathfrak{f}_4: \; \bo_2\,,\quad \mathfrak{e}_6: \; \bo_3\,,\quad \mathfrak{e}_7:\; \bo_2\,,\quad \mathfrak{e}_8: \; \bo_6\,.
\end{aligned}
\end{equation}
In order to determine the $Y_2$ representations, one should consider the symmetric square of the adjoint representation and compare the dimensions of irreducible components with one of the $Y_2$ representation. The universal dimension of the $Y_2(\alpha)$ representation is
\begin{equation}\label{Y2-universal-dim}
	\dim_{Y_2(\alpha)}^{\mathfrak{g}} = - \frac{(3\alpha-2t)(\beta-2t)(\gamma-2t)t(\beta+t)(\gamma+t)}{\alpha^2\beta\gamma(\alpha-\beta)(\alpha-\gamma)}\,,
\end{equation}
where $t = \alpha+\beta+\gamma$. The dimension of the representation $Y_2(\beta)$ can be obtained by exchanging $\alpha \leftrightarrow \beta$ in~\eqref{Y2-universal-dim}, and the dimension of the representation $Y_2(\gamma)$ can be obtained by exchanging $\alpha \leftrightarrow \gamma$.

Thus, we find that $Y_2(\alpha) = 2 \bl_\adj$ and $Y_2(\beta)$ corresponds to the following highest weights:
\begin{equation}\label{Y2(beta)-reps}
\begin{aligned}
	\sl_{N>3}&:\; \bo_2 + \bo_{N-2} = [2,2,1^{N-4}]\,, \\ 
    \so_8&:\; 2\bo_3\,,\quad \so_9:\; 2\bo_4\,,\quad \so_{10}:\;\bo_4+\bo_5\,,\quad \so_{N>10}:\;\bo_4\,,\quad \so_{N>7}:\;[1^4]\,, \\ \sp_N&:\; 2\bo_2=[1,1]\,,\quad \mathfrak{g}_2:\; 2 \bo_1\,,\quad \mathfrak{f}_4:\; 2\bo_4\,,\quad \mathfrak{e}_6:\; \bo_1 + \bo_5\,,\quad \mathfrak{e}_7:\; \bo_5\,,\quad \mathfrak{e}_8:\; \bo_1\,.    
\end{aligned}
\end{equation}
There is no representation $Y_2(\gamma)$ for exceptional Lie algebras, while for classical Lie algebras it corresponds to the following Young diagrams/highest weights:
\begin{equation}
    \sl_N:\; \bo_{\adj} = \bo_1 + \bo_{N-1} = [2,1^{N-2}]\,,\quad \so_N:\; [2]\,,\quad \sp_N:\; \bo_2 = [1,1]\,.
\end{equation}
The tensor cube of the adjoint representation splits in not only fully symmetric and antisymmetric parts, but it also has the components of mixed symmetry type~\cite{isaev2023split,2506.15280}: 
\begin{equation}
    \adj^{\otimes 3} = \Lambda^3 \adj \oplus 2[2,1]\adj \oplus {\rm Sym}^3\adj\,,
\end{equation}
where
\begin{equation}\label{adj3-decomp}
\begin{aligned}
    \Lambda^3 \adj &= \varnothing \oplus X_2 \oplus X_3 \oplus Y_2(\alpha) \oplus Y_2(\beta) \oplus Y_2(\gamma)\,, \\
    [2,1]\adj &= 2X_1 \oplus 2X_2 \oplus Y_2(\alpha) \oplus Y_2(\beta) \oplus Y_2(\gamma) \oplus B(\alpha) \oplus B(\beta) \oplus B(\gamma) \oplus C(\alpha) \oplus C(\beta) \oplus C(\gamma)\,, \\
    {\rm Sym}^3 \adj &= 2X_1 \oplus X_2 \oplus B(\alpha) \oplus B(\beta) \oplus B(\gamma) \oplus Y_3(\alpha) \oplus Y_3(\beta) \oplus Y_3(\gamma)\,.
\end{aligned}
\end{equation}
An interesting phenomena concerns the representations $X_k\in \adj^{\otimes k}$. At an arbitrary $k$, it is Casimir space, but in general, it is not irreducible at $k > 2$ for $\sl$, $\so$, $\sp$ algebras. For exceptional algebras, they are irreducible in general.

Consider first the $X_3$ representation. To distinguish it among other representations from $\adj^{\otimes 3}$, one can use the universal formula for its dimension:
\begin{equation}
    \dim_{X_3}^{\mathfrak{g}} = \frac{1}{6}\dim\mathfrak{g}(\dim\mathfrak{g}-1)(\dim\mathfrak{g}-8)\,.
\end{equation}
The $X_3$ highest weight for algebras lying on the exceptional Vogel line is:
\begin{equation}\label{X3-reps}
	\mathfrak{g}_2:\quad 4 \bo_1\,, \quad \mathfrak{f}_4:\quad 2 \bo_3\,, \quad \mathfrak{e}_6: \quad \bo_2 + \bo_4\,, \quad \mathfrak{e}_7: \quad \bo_3 \,, \quad \mathfrak{e}_8: \quad \bo_5\,.
\end{equation}
For the $\sl_{N>4}$ Lie algebra, this representation splits into three irreducible ones: $X_3 = X'_3 \oplus \bar X'_3 \oplus X''_3$, where the representations $X'_3$ and $\bar X'_3$ are conjugate to each other. The sets $(\bl,\boldsymbol{\alpha})$ are the same for $X'_3 = \bo_3 + 3\, \bo_{N-1}$ and $\bar X'_3 = 3 \bo_1 + \bo_{N-3}$ and differ from one for $X''_3 = \bo_1 + \bo_2 + \bo_{N-2} + \bo_{N-1}$. For the $\so_{N>7}$ algebra, the representation $X_3$ splits into two irreducible ones: $X_3 = X'_3 \oplus X''_3$, where $X'_3 = [2,2,2]$ and $X''_3 = [3,1,1,1]$. For the $\sp_{N}$ algebra, $X_3 = X'_3 \oplus X''_3$, where $X'_3=3\bo_2$ and $X''_3=3\bo_1 + \bo_3$ for $N\geq 8$. We have managed to determine the $X_3$ components of classical Lie algebras because their dimensions are known~\cite{isaev2023split}:
\begin{equation}
\begin{aligned}
    \dim_{X''_3}^{\sl_N} &= \frac{1}{9}(N^2-1)^2(N^2-9)\,,\quad \dim_{X'_3}^{\sl_N} = \dim_{\bar X'_3}^{\sl_N} = \frac{1}{36}(N^2-1)(N^2-4)(N^2-9)\,, \\
    \dim_{X''_3}^{\so_N} &= \frac{1}{72}N(N^2-1)(N-3)(N^2-16)\,,\quad \dim_{X'_3}^{\so_N} = \frac{1}{144}(N-5)(N-1)N^2(N+1)(N+2)\,.
\end{aligned}
\end{equation}
For algebras $\sp_N$, these dimensions can be acquired from those of $\so_N$ by substituting $N \mapsto -N$.

The decomposition of $\adj^{\otimes 4}$ reads~\cite{avetisyan2023uniform}:
\begin{equation}
    \adj^{\otimes 4} = {\rm Sym}^4 \adj \oplus 3[3,1]\adj \oplus 2[2,2]\adj \oplus 3[2,1,1]\adj \oplus \Lambda^4 \adj\,,
\end{equation}
where
\begin{equation}
\begin{aligned}
    \Lambda^4 \adj &= \adj \oplus X_2 \oplus X_3 \oplus X_4 \oplus C(\alpha) \oplus C(\beta) \oplus C(\gamma) \oplus B(\alpha) \oplus B(\beta) \oplus B(\gamma) \oplus Y_2(\alpha) \oplus Y_2(\beta) \oplus Y_2(\gamma)\,, \\
    {\rm Sym}^4\adj &= 2\varnothing \oplus J(\alpha) \oplus J(\beta) \oplus J(\gamma) \oplus X_2 \oplus Z_3 \oplus 3Y_2(\alpha) \oplus 3Y_2(\beta) \oplus 3Y_2(\gamma) \oplus C(\alpha) \oplus C(\beta) \oplus C(\gamma) \oplus \\
    &\oplus D(\alpha,\beta,\gamma) \oplus D(\beta,\alpha,\gamma) \oplus D(\gamma,\beta,\alpha) \oplus D(\alpha,\gamma,\beta) \oplus D(\beta,\gamma,\alpha) \oplus D(\gamma,\alpha,\beta)\,, \\
    [2,2]\adj &= 2\varnothing \oplus E(\alpha) \oplus E(\beta) \oplus E(\gamma) \oplus J(\alpha) \oplus J(\beta) \oplus J(\gamma) \oplus X_3 \oplus Z_3 \oplus 2 X_2 \oplus H(\alpha) \oplus H(\beta) \oplus H(\gamma) \oplus \\ 
    &\oplus 4 Y_2(\alpha) \oplus 4 Y_2(\beta) \oplus 4Y_2(\gamma) \oplus B(\alpha) \oplus B(\beta) \oplus B(\gamma) \oplus 2C(\alpha) \oplus 2C(\beta) \oplus 2C(\gamma) \oplus \\
    &\oplus D(\alpha,\beta,\gamma) \oplus D(\beta,\alpha,\gamma) \oplus D(\gamma,\beta,\alpha) \oplus D(\alpha,\gamma,\beta) \oplus D(\beta,\gamma,\alpha) \oplus D(\gamma,\alpha,\beta)\,, \\
    [3,1]\adj &= 3\adj \oplus E(\alpha) \oplus E(\beta) \oplus E(\gamma) \oplus K_3 \oplus 6X_2 \oplus G(\alpha) \oplus G(\beta) \oplus G(\gamma) \oplus \\
    &\oplus F(\alpha,\beta,\gamma) \oplus F(\beta,\alpha,\gamma) \oplus F(\gamma,\beta,\alpha) \oplus F(\alpha,\gamma,\beta) \oplus F(\beta,\gamma,\alpha) \oplus F(\gamma,\alpha,\beta) \oplus \\ 
    &\oplus 3 Y_2(\alpha) \oplus 3Y_2(\beta) \oplus 3Y_2(\gamma) \oplus 3 B(\alpha) \oplus 3B(\beta) \oplus 3B(\gamma) \oplus 3C(\alpha) \oplus 3C(\beta) \oplus 3C(\gamma) \oplus  \\
    &\oplus Y_3(\alpha) \oplus Y_3(\beta) \oplus Y_3(\gamma) \oplus D(\beta,\alpha,\gamma) \oplus D(\gamma,\beta,\alpha) \oplus D(\alpha,\gamma,\beta) \oplus D(\beta,\gamma,\alpha) \oplus D(\gamma,\alpha,\beta)\,, \\
    [2,1,1]\adj &= 4\adj \oplus E(\alpha) \oplus E(\beta) \oplus E(\gamma) \oplus L_3 \oplus 7X_2 \oplus I(\alpha) \oplus I(\beta) \oplus I(\gamma) \oplus \\
    &\oplus F(\alpha,\beta,\gamma) \oplus F(\beta,\alpha,\gamma) \oplus F(\gamma,\beta,\alpha) \oplus F(\alpha,\gamma,\beta) \oplus F(\beta,\gamma,\alpha) \oplus F(\gamma,\alpha,\beta) \oplus \\ 
    &\oplus Y_2(\alpha) \oplus Y_2(\beta) \oplus Y_2(\gamma) \oplus 4B(\alpha) \oplus 4B(\beta) \oplus 4B(\gamma) \oplus 3C(\alpha) \oplus 3C(\beta) \oplus 3C(\gamma) \oplus Y_3(\alpha) \oplus Y_3(\beta) \oplus Y_3(\gamma)\,.
\end{aligned}
\end{equation}
Second, consider the representation $X_4 \in \adj^{\otimes 4}$ with the dimension
\begin{equation}
    \dim_{X_4}^{\mathfrak{g}} = \frac{1}{24}\dim\mathfrak{g}(\dim\mathfrak{g}-1)(\dim\mathfrak{g}-3)(\dim\mathfrak{g}-14)\,.
\end{equation}
It is irreducible for the exceptional algebras $\mathfrak{f}_4$, $\mathfrak{e}_7$ and $\mathfrak{e}_8$, but for the algebra $\mathfrak{e}_6$ it is reducible: $X_4 = X'_4 \oplus \bar X'_4$. It vanishes for the $\mathfrak{g}_2$ algebra while for other exceptional algebras, the highest weight is:
\begin{equation}\label{X4-reps}
	\mathfrak{f}_4:\; X_4=2\bo_3 + \bo_4\,, \; \mathfrak{e}_6:\; X'_4=2 \bo_2 + \bo_5\,,\; \bar X'_4 = \bo_1+2\bo_4\,, \quad \mathfrak{e}_7: \; X_4= \bo_4 + \bo_7\,,\; \mathfrak{e}_8:\; X_4= \bo_4\,.
\end{equation}
In general, the $X_4$ representation is reducible for $\sl$, $\so$, $\sp$ series. Namely, for the $\sl_{N>5}$ Lie algebras, it has many components, one of which is $X'_4=4\bo_1+\bo_{N-4}$. For the $\so_{N>9}$ algebras, $X_4 = X'_4 \oplus X''_4$ with $X'_4=[4,1^4]$ and $X''_4 = [3,2,2,1]$. In the case of $\sp_{N>7}$ Lie algebra, $X_4 = X'_4 \oplus X''_4$, where $X'_4 = \bo_1 + 2 \bo_2 + \bo_3$ and $X''_4 = 4 \bo_1 + \bo_4$. We distinguish the irreducible components of $X_4$ by the zero value of the split Casimir operator eigenvalue.

\subsection{Universality of the Kashaev limit}

There exists a universal formula describing the KL quantum knot invariants for representations including the adjoint one. 

\paragraph{Adjoint representation.} We provide the Young diagrams/highest weight vectors of the adjoint representation of simple Lie algebras in~\eqref{adj}. Formula~\eqref{generic-main} dictates the following form of the KL invariants:
\begin{equation}
\begin{aligned}
	{\cal P}_{\sl,[2,1^{N-2}]} &= \frac{1}{\Al_{[1]}(\ft)^{2(N-2)}\Al_{[2]}(\ft)}\,, \quad
	{\cal P}_{\so,[1,1]} = \frac{1}{\Al_{[1]}(\ft)^{2(N-4)}\Al_{[2]}(\ft)}\,, \quad
	{\cal P}_{\sp,[1]} = \frac{1}{\Al_{[1]}(\ft)^{N-2}\Al_{[2]}(\ft)}\,, \\
	{\cal P}_{\mathfrak{g}_2,\bo_2} &= \frac{1}{\Al_{[1]}(\ft)^{4}\Al_{[2]}(\ft)}\,,\quad
	{\cal P}_{\mathfrak{f}_4,\bo_1} = \frac{1}{\Al_{[1]}(\ft)^{14}\Al_{[2]}(\ft)}\,,\\
	{\cal P}_{\mathfrak{e}_6,\bo_6} &= \frac{1}{\Al_{[1]}(\ft)^{20}\Al_{[2]}(\ft)}\,,\quad
	{\cal P}_{\mathfrak{e}_7,\bo_1} = \frac{1}{\Al_{[1]}(\ft)^{32}\Al_{[2]}(\ft)}\,,\quad
	{\cal P}_{\mathfrak{e}_8,\bo_7} = \frac{1}{\Al_{[1]}(\ft)^{56}\Al_{[2]}(\ft)}\,.
\end{aligned}
\end{equation}
All these expressions obey the universal formula:
\begin{equation}
	{\cal P}_{\mathfrak{g},{\rm adj}} = \frac{1}{\Al_{[1]}(\ft)^{2(\beta + \gamma + 2\alpha)}\Al_{[2]}(\ft)}\,.
\label{unifadj}
\end{equation}
Note that the Kashaev limit {\bf breaks the symmetry} under permutations of $\alpha$, $\beta$, $\gamma$. This can be explained by the fact that $Y_2(\alpha)=2\bl_{\adj}$ comes from the symmetric square of the adjoint representation, and its universal formulas are not symmetric in $\alpha$, $\beta$, $\gamma$. The symmetry permutes $Y_2$ representations, that appear in knot polynomials together, and thus, the answers respect this symmetry. In our case, $Y_2$ representations belong to different series of representations, and the symmetry breaks. For other series of representations, it is also natural to expect the break of the symmetry, as such representations appear in all $\adj^{\otimes k}$, $k\geq 2$. For example, in $\adj^{\otimes 3}$~\eqref{adj3-decomp}, there appear the representations $B(\alpha)$, $B(\beta)$, $B(\gamma)$, $C(\alpha)$, $C(\beta)$, $C(\gamma)$, $Y_3(\alpha)$, $Y_3(\beta)$, $Y_3(\gamma)$ that do not respect the symmetry under permutations of $\alpha$, $\beta$, $\gamma$.

\paragraph{Representation $X_2$.} For the $X_2$ representations~\eqref{X2-reps}, the KL polynomials are
\begin{equation}\label{X2-pols}
\begin{aligned}
	{\cal P}_{\sl,[3,3,2^{N-3}]} &= \frac{1}{\Al_{[1]}(\ft)^{2(N-3)}\Al_{[2]}(\ft)^{N-3}\Al_{[3]}(\ft)^2}\,, \\
	{\cal P}_{\so,[2,1,1]} &= \frac{1}{\Al_{[1]}(\ft)^{2(N-5)}\Al_{[2]}(\ft)^{N-5}\Al_{[3]}(\ft)^2}\,, \\
	{\cal P}_{\sp,[3,1]} &= \frac{1}{\Al_{[1]}(\ft)^{N-4}\Al_{[2]}(\ft)^2 \Al_{[3]}(\ft)^{N-4}\Al_{[4]}(\ft)\Al_{[6]}(\ft)}\,, \\
	{\cal P}_{\mathfrak{g}_2,\bo_1} &= \frac{1}{\Al_{[1]}(\ft)^2\Al_{[2]}(\ft)\Al_{[3]}(\ft)^2}\,, \quad {\cal P}_{\mathfrak{f}_4,\bo_2} = \frac{1}{\Al_{[1]}(\ft)^{12}\Al_{[2]}(\ft)^6 \Al_{[3]}(\ft)^2}\,, \\
	{\cal P}_{\mathfrak{e}_6,\bo_3} &= \frac{1}{\Al_{[1]}(\ft)^{18}\Al_{[2]}(\ft)^9 \Al_{[3]}(\ft)^2}\,, \quad {\cal P}_{\mathfrak{e}_7,\bo_2} = \frac{1}{\Al_{[1]}(\ft)^{30}\Al_{[2]}(\ft)^{15} \Al_{[3]}(\ft)^2}\,, \quad {\cal P}_{\mathfrak{e}_8,\bo_6} = \frac{1}{\Al_{[1]}(\ft)^{54}\Al_{[2]}(\ft)^{27} \Al_{[3]}(\ft)^2}\,.
\end{aligned}
\end{equation}
The universal formula describing all these polynomials except for $\sp$ ones is
\begin{equation}
	{\cal P}_{\mathfrak{g}\neq\sp,X_2} = \frac{1}{\Al_{[1]}(\ft)^{2\beta + 2\gamma + 5\alpha}\Al_{[2]}(\ft)^{\beta + \gamma + \frac{5}{2}\alpha}\Al_{[3]}(\ft)^2}\,.
\label{unifX2}
\end{equation}

\paragraph{Representation $Y_2(\beta)$.} The universal formula for KL polynomials in the representation $Y_2(\beta)$, see~\eqref{Y2(beta)-reps}, describes all simple Lie algebras except for $\mathfrak{g}_2$:
\begin{equation}
	{\cal P}_{\mathfrak{g}\neq \mathfrak{g}_2,Y_2(\beta)} = \frac{1}{\Al_{[1]}(\ft)^{4(2\alpha+\gamma)}\Al_{[2]}(\ft)^{\beta-\alpha}}\,.
\label{unifY2b}
\end{equation}
This formula can be obtained from specific algebras:
\begin{equation}
\begin{aligned}
	{\cal P}_{\sl,[2,2,1^{N-4}]} &= \frac{1}{\Al_{[1]}(\ft)^{4(N-4)}\Al_{[2]}(\ft)^4}\,, \\
	{\cal P}_{\so,[1^4]} &= \frac{1}{\Al_{[1]}(\ft)^{4(N-8)}\Al_{[2]}(\ft)^6}\,, \\
	{\cal P}_{\sp,[1,1]} &= \frac{1}{\Al_{[1]}(\ft)^{2(N-4)}\Al_{[2]}(\ft)^3}\,, \\
	{\cal P}_{\mathfrak{f}_4,\bo_4} &= \frac{1}{\Al_{[1]}(\ft)^8 \Al_{[2]}(\ft)^7}\,, \\
	{\cal P}_{\mathfrak{e}_6,\bo_1+\bo_5} &= \frac{1}{\Al_{[1]}(\ft)^{16}\Al_{[2]}(\ft)^8}\,,\quad {\cal P}_{\mathfrak{e}_7,\bo_5} = \frac{1}{\Al_{[1]}(\ft)^{32}\Al_{[2]}(\ft)^{10}}\,,\quad {\cal P}_{\mathfrak{e}_8,\bo_1} = \frac{1}{\Al_{[1]}(\ft)^{64}\Al_{[2]}(\ft)^{14}}\,,
\end{aligned}
\end{equation}
but
\begin{equation}
	{\cal P}_{\mathfrak{g}_2,\bo_1} = \frac{1}{\Al_{[1]}(\ft)^2 \Al_{[2]}(\ft) \Al_{[3]}(\ft)^2}\,.
\label{unifY2bg2}
\end{equation}

\paragraph{Represenation $X_3$.} Surprisingly, there is a universal formula uniting the $X_3$ representation of the $\mathfrak{f}_4$, $\mathfrak{e}_6$, $\mathfrak{e}_7$, $\mathfrak{e}_8$ algebras (see~\eqref{X3-reps}), the $X'_3/\bar X'_3$ representation of the $\sl_N$ Lie algebra and the $X''_3$ representation of the $\so_N$ algebra:
\begin{equation}
	{\cal P}_{\mathfrak{g},X_3} = \frac{1}{\Al_{[1]}(\ft)^{3(\gamma + 2\alpha)}\Al_{[2]}(\ft^2)^{3(\alpha+\beta)}\Al_{[3]}(\ft)^{\gamma+2\alpha}\Al_{[4]}(\ft)^3}\,, \quad \mathfrak{g} = \sl_{N>4}\,,\;\so_{N>7}\,,\; \mathfrak{f}_4\,,\; \mathfrak{e}_6\,,\; \mathfrak{e}_7\,, \; \mathfrak{e}_8\,.
\label{unifX3}
\end{equation}
This formula generalizes the following expressions:
{\footnotesize \begin{equation}
\begin{aligned}
	&{\cal P}_{\sl,X'_3/\bar X'_3} = \frac{1}{\Al_{[1]}(\ft)^{3(N-4)}\Al_{[3]}(\ft)^{N-4}\Al_{[4]}(\ft)^3}\,, \\
	&{\cal P}_{\so,X''_3} = \frac{1}{\Al_{[1]}(\ft)^{3(N-8)}\Al_{[2]}(\ft)^6 \Al_{[3]}(\ft)^{N-8}\Al_{[4]}(\ft)^3}\,, \\
	&{\cal P}_{\mathfrak{f}_4,X_3} = \frac{1}{\Al_{[1]}(\ft)^6 \Al_{[2]}(\ft)^9 \Al_{[3]}(\ft)^2 \Al_{[4]}(\ft)^3}\,, \\
	&{\cal P}_{\mathfrak{e}_6,X_3} = \frac{1}{\Al_{[1]}(\ft)^{12} \Al_{[2]}(\ft)^{12} \Al_{[3]}(\ft)^4 \Al_{[4]}(\ft)^3}\,, \; {\cal P}_{\mathfrak{e}_7,X_3} = \frac{1}{\Al_{[1]}(\ft)^{24} \Al_{[2]}(\ft)^{18} \Al_{[3]}(\ft)^8 \Al_{[4]}(\ft)^3}\,, \; {\cal P}_{\mathfrak{e}_8,X_3} = \frac{1}{\Al_{[1]}(\ft)^{48} \Al_{[2]}(\ft)^{30} \Al_{[3]}(\ft)^{16} \Al_{[4]}(\ft)^3}\,,
\end{aligned}
\end{equation}}

\noindent but does not include the following ones:
\begin{equation}\label{not-univ-X3}
\begin{aligned}
	{\cal P}_{\sl,X''_3} &= \frac{1}{\Al_{[1]}(\ft)^{2(N-3)}\Al_{[2]}(\ft)^{2N-7}\Al_{[3]}(\ft)^2 \Al_{[4]}(\ft)}\,, \\
	{\cal P}_{\so,X'_3} &= \frac{1}{\Al_{[1]}(\ft)^{3(N-6)}\Al_{[2]}(\ft)^3}\,,  \\
	{\cal P}_{\sp,X'_3} &= \frac{1}{\Al_{[1]}(\ft)^{2(N-4)}\Al_{[2]}(\ft)^3}\,, \quad {\cal P}_{\sp,X''_3} = \frac{1}{\Al_{[1]}(\ft)^{2(N-6)}\Al_{[2]}(\ft)^3\Al_{[3]}(\ft)^2\Al_{[4]}(\ft)^{N-6}\Al_{[5]}(\ft)^2\Al_{[8]}(\ft)}\,, \\
	{\cal P}_{\mathfrak{g}_2,X_3} &= \frac{1}{\Al_{[1]}(\ft)^2 \Al_{[2]}(\ft) \Al_{[3]}(\ft)^2}\,.
\end{aligned}
\end{equation}

\paragraph{Representation $X_4$.} The universal formula exists for the exceptional algebras $\mathfrak{e}_7$, $\mathfrak{e}_8$, for the $\mathfrak{e}_6$ for $X'_4/\bar X'_4$ (for highest weights of $X_4$ see~\eqref{X4-reps}), for the $\sl_{N>5}$ Lie algebras for $X'_4$ and for the $\so_{N>9}$ algebras for $X'_4$:
\begin{equation}
	{\cal P}_{\mathfrak{g},X_4} = \frac{1}{\Al_{[1]}(\ft)^{2(2\gamma - \beta + 4\alpha)}\Al_{[2]}(\ft^2)^{3(\alpha+\beta)}\Al_{[3]}(\ft)^{2(\alpha+\beta)}\Al_{[4]}(\ft)^{2\alpha-\frac{1}{2}\beta+\gamma}\Al_{[5]}(\ft)^4}\,, \; \mathfrak{g} = \sl_{N>5}\,,\; \so_{N>9}\,,\; \mathfrak{e}_6\,,\; \mathfrak{e}_7\,, \; \mathfrak{e}_8\,.
	\label{unifX4}
\end{equation}
It unites the following formulas:
\begin{equation}
\begin{aligned}
	{\cal P}_{\sl,X'_4} &= \frac{1}{\Al_{[1]}(\ft)^{4(N-5)}\Al_{[4]}^{N-5}\Al_{[5]}(\ft)^4}\,, \\
	{\cal P}_{\so,X'_4} &= \frac{1}{\Al_{[1]}(\ft)^{4(N-10)}\Al_{[2]}(\ft)^6 \Al_{[3]}(\ft)^4 \Al_{[4]}(\ft)^{N-10}\Al_{[5]}(\ft)^4}\,, \\
	{\cal P}_{\mathfrak{e}_6,X'_4/\bar X'_4} &= \frac{1}{\Al_{[1]}(\ft)^4 \Al_{[2]}(\ft)^{12} \Al_{[3]}(\ft)^8 \Al_{[4]}(\ft) \Al_{[5]}(\ft)^4}\,,\\
	{\cal P}_{\mathfrak{e}_7,X_4} &= \frac{1}{\Al_{[1]}(\ft)^{16} \Al_{[2]}(\ft)^{18} \Al_{[3]}(\ft)^{12} \Al_{[4]}(\ft)^4 \Al_{[5]}(\ft)^4}\,,\\
	{\cal P}_{\mathfrak{e}_8,X_4} &= \frac{1}{\Al_{[1]}(\ft)^{40} \Al_{[2]}(\ft)^{30} \Al_{[3]}(\ft)^{20} \Al_{[4]}(\ft)^{10} \Al_{[5]}(\ft)^4}\,,
\end{aligned}
\end{equation}
but does not generalize the following ones:
\begin{equation}\label{not-univ-X4}
\begin{aligned}
	{\cal P}_{\so,X''_4} &= \frac{1}{\Al_{[1]}(\ft)^{N-4}\Al_{[2]}(\ft)^{2N-15}\Al_{[3]}(t)^{N-6}\Al_{[4]}(\ft)^2\Al_{[5]}(\ft)^2}\,, \\
	{\cal P}_{\sp,X'_4} &= \frac{1}{\Al_{[1]}(\ft)^{N-5} \Al_{[2]}(\ft)^2 \Al_{[3]}(\ft)^{N-5} \Al_{[4]}(\ft)^{N-5} \Al_{[5]}(\ft) \Al_{[6]}(\ft) \Al_{[7]}(\ft) \Al_{[8]}(\ft)}\,, \\
	{\cal P}_{\sp,X''_4} &= \frac{1}{\Al_{[1]}(\ft)^{3(N-8)}\Al_{[2]}(\ft)^6 \Al_{[4]}(\ft)^3 \Al_{[5]}(\ft)^{N-8} \Al_{[6]}(\ft)^3 \Al_{[10]}(\ft)}\,, \\
	{\cal P}_{\mathfrak{f}_4,X_4} &= \frac{1}{\Al_{[1]}(\ft)\Al_{[2]}(\ft)^3\Al_{[3]}(\ft)^3 \Al_{[4]}(\ft)^4 \Al_{[5]}(\ft)^3 \Al_{[6]}(\ft)^3 \Al_{[7]}(\ft) \Al_{[8]}(\ft) \Al_{[10]}(\ft)^3}
\end{aligned}
\end{equation}
and answers for the $X_4$ components of the $\sl_N$ algebra.

\subsection{Vogel-story summary}

Currently, our observations about Vogel universality of 
the limiting formula (\ref {KLHk1kN_G}) can be summarized in the following table
("unif" provides references for the formula in the universal form): 
{\scriptsize \be
\begin{array}{c||c|c|c|c|c|c|c|c||c}
{\rm rep} & \sl_N & \so_N & \sp_N & \quad \mathfrak{g}_2 & \quad \mathfrak{f}_4 &
\quad \mathfrak{e}_6 & \quad \mathfrak{e}_7 & \quad \mathfrak{e}_8 & {\rm unif}\\
\hline\hline
{\rm adj}
& \bo_1+ \bo_{N-1} & [1,1] & 2\bo_1
&  \bo_2 & \bo_1
& \bo_6 &\bo_1& \bo_7 & (\ref{unifadj}) \\
\hline\hline
X_2
&\bo_2 + 2 \bo_{N-1} & [2,1,1]
& 
& 3\bo_1 &  \bo_2
& \bo_3 & \bo_2 & \bo_6  & (\ref{unifX2}) \\
\hline
&&& 2\bo_1 + \bo_2 &&&&&& \eqref{X2-pols} \\
\hline\hline
Y_2(\alpha) & 2\bl_{\rm adj} =\ \ 2\bo_1+ 2\bo_{N-1} & [2,2] & 4\bo_1
&  2\bo_2 & 2\bo_1
& 2\bo_6 &2\bo_1& 2\bo_7 & (\ref{unifadj}) \\
\hline \hline
Y_2(\beta) 
&  \bo_2 + \bo_{N-2} &  [1^4] & 2\bo_2
&  & 2\bo_4
& \bo_1 + \bo_5 & \bo_5 & \bo_1&(\ref{unifY2b})\\
\hline
&&&&2 \boldsymbol{\lambda}_1 &&&&& (\ref{unifY2bg2}) \\
\hline\hline
X_3
& X_3'=\bo_3 + 3 \bo_{N-1} & X''_3 = [3,1,1,1] &
&  & 2 \bo_3
& \bo_2 + \bo_4 & \bo_3& \bo_5
& (\ref{unifX3})\\
& \bar X'_3 = 3 \bo_1 + \bo_{N-3} & & &&&&&\\
\hline
&X''_3 = \bo_1 + \bo_2 + \bo_{N-2} + \bo_{N-1}
& X'_3 = [2,2,2] & X'_3 = 3\bo_2& 4 \bo_1 & &&&  & \eqref{not-univ-X3} \\
& & & X''_3 = 3\bo_1 + \bo_3 & & & & & \\
\hline\hline
X_4 & X'_4 = 4\bo_1 + \bo_{N-4} & X'_4 = [4,1^4] & & & & X'_4 = 2\bo_2 + \bo_5 & \bo_4 + \bo_7 & \bo_4 & (\ref{unifX4}) \\
& & & & & & \bar X'_4 = \bo_1 + 2\bo_4 & & \\
\hline
& \ldots & X''_4 = [3,2,2,1] & X'_4 = \bo_1 + 2\bo_2 + \bo_3 & & 2\bo_3 + \bo_4 & & & & \eqref{not-univ-X4} \\
& & & X''_4 = 4\bo_1 + \bo_4 & & & & & & 
\end{array}
\nn
\ee}

Unlike the split Casimir operator~\cite{isaev2022split}, KL distinguishes irreducible components. For example, in $\adj^{\otimes 3}$, there is the $X_3$ representation that is reducible for classical Lie algebras. The corresponding KL knot invariant isolates the irreducible components of $\sl_N$ and $\so_N$ algebras. Perhaps, Kashaev limits allow to extract from knots
more about representation theory than it is usually expected \cite{mironov2016universal}, and can be used to distinguish ``knot-degeneracies'' between
otherwise-unseparable representations.

Another interesting fact is that the universal KL knot invariants are not symmetric with respect to permutations of the Vogel parameters $\alpha$, $\beta$, $\gamma$.

\setcounter{equation}{0}
\section{Conclusion}\label{sec:concl}

In this paper, we have proposed and validated formula~\eqref{main0} for the Kashaev limit (KL) of quantum knot invariants for any Lie algebra and its 1-parametric representation. As an implication, we have also constructed (partially) universal KL knot invariants.

Some future directions of research are as follows. 

\medskip

\noindent $\bullet$ It is known~\cite{garoufalidis2026lift} that $\sl_2$ KL knot invariants possess Reshetikhin--Turaev description. It is interesting to construct $\CR_\ft$-matrices reproducing KL knot invariants~\eqref{main0} for other simple Lie algebras and representations.

\medskip

\noindent $\bullet$ There is the following limit at the roots of unity~\cite{willetts2022unification}:
\begin{equation}
    { \lim\limits_{\stackrel{r\rightarrow \infty}{q\rightarrow e^{i\pi/k}}}} J_{[r]}^\CK(q) = \frac{{\rm ADO}^\CK_k(\ft)}{\Al^\CK(\ft)}\,,
\end{equation}
where ${\rm ADO}^\CK_k$ are knot invariants for nilpotent representation of $U_q(\sl_2)$ at the root of unity $q = e^{i\pi/k}$. Are there analogous relations for other simple Lie algebras and their representations?

\medskip

\noindent $\bullet$ It is natural to wonder what are KL knot invariants for an arbitrary representation. Consider, for example, a generic 2-parametric representation of $\sl_3$ with the highest weight $p_1 \bo_1 + p_2 \bo_2$. One can propose the following formula:
\begin{equation}\label{2-param-KL-sl3}
    \KL(H_{p_1 \bo_1 + p_2 \bo_2}^\CK(q^3,q)) = \frac{1}{\Al^\CK(\ft_1)\Al^\CK(\ft_2)\Al^\CK(\ft_1\ft_2)}\,,
\end{equation}
where $\ft_1 = q^{p_1}$, $\ft_2 = q^{p_2}$ are then considered to be fixed parameters. This formula reproduces our results for 1-parametric representations of the highest weight $r\bl$ with a fixed $\bl$. The goal now is to check, prove and extend the simplest example~\eqref{2-param-KL-sl3}.

\medskip

\noindent $\bullet$ It is interesting to find the higher terms of the decomposition of $P_{\mathfrak{g},r\bl}^\CK$ in powers of $(q-1)$ at $q\rightarrow 1$, $r\rightarrow \infty$. Is it possible to sum up this series to obtain the exact answer for $H^\CK_{r\bl}$ from~\eqref{KL-tab}?

\section*{Acknowledgments}

We are grateful for the enlightening discussions to L. Bishler, And. Morozov, A. Provorov, A. Sleptsov.

Funding for this publication was generously provided by the Priority 2030 Academic Leadership Initiative,
contributing to the educational work of ”Universities for a New Generation of Leaders”, a project within the
framework of the federal Youth and Children program.

\paragraph{Tool use.} We are grateful to R. Feger, T. Kephart, and R. Saskowski, et al. for developing LieART Mathematica package. We also acknowledge ChatGPT for minor code-writing. All results were
verified by the authors, who take full responsibility for the content.

\appendix

\setcounter{equation}{0}
\section{Basics of simple Lie algebras and their representations}\label{sec:Lie} 

In this section, we describe basic aspects of simple Lie algebras that we use in our study.

\subsection{Classification of simple Lie algebras}

Simple Lie algebras are classified by Dynkin diagrams. Below, we list all such diagrams and assign positive simple roots to vertices as they appear in the calculations. This enumeration and some other conventions coincide with those from~\cite{feger2015lieart,feger2020lieart} as we use the Mathematica application ``LieART'' for some of our computations.

Simple Lie algebras fall into two types: four infinite series $A_n$, $B_n$, $C_n$ and $D_n$, called {\it classical Lie algebras}, and five {\it exceptional algebras} $\mathfrak{e}_6$, $\mathfrak{e}_7$, $\mathfrak{e}_8$, $\mathfrak{f}_4$ and $\mathfrak{g}_2$ with their rank as subscript. Classical Lie algebras are represented by the following Dynkin diagrams:
\begin{equation}
A_n = \mathfrak{sl}_{n+1}:
\begin{picture}(300,30)(-130,-2.5)

\put(-20,0){\line(1,0){45}}
\put(25,0){\line(1,0){25}}

\put(-100,0){\line(1,0){60}}

\put(-35,0){\mbox{$\ldots$}}

\put(-100,0){\circle*{5}}
\put(-75,0){\circle*{5}}
\put(-50,0){\circle*{5}}
\put(0,0){\circle*{5}}
\put(25,0){\circle*{5}}
\put(50,0){\circle*{5}}

\put(-105,-10){\mbox{$\ba_1$}}
\put(-80,-10){\mbox{$\ba_2$}}
\put(-55,-10){\mbox{$\ba_3$}}
\put(-10,-10){\mbox{$\ba_{n-2}$}}
\put(20,-10){\mbox{$\ba_{n-1}$}}
\put(50,-10){\mbox{$\ba_{n}$}}
    
\end{picture}
\end{equation}

\begin{equation}
B_n = \mathfrak{so}_{2n+1}:
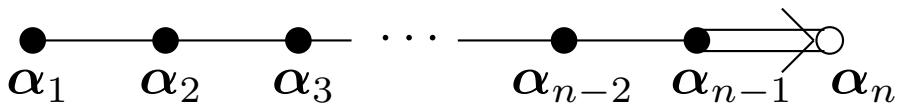
\begin{picture}(300,30)(-130,-2.5)

\put(-20,0){\line(1,0){45}}
\put(25,-2){\line(1,0){24}}
\put(25,2){\line(1,0){24}}

\put(41,-6){\line(1,1){6}}
\put(41,6){\line(1,-1){6}}

\put(-100,0){\line(1,0){60}}

\put(-35,0){\mbox{$\ldots$}}

\put(-100,0){\circle*{5}}
\put(-75,0){\circle*{5}}
\put(-50,0){\circle*{5}}
\put(0,0){\circle*{5}}
\put(25,0){\circle*{5}}
\put(50,0){\circle{5}}

\put(-105,-10){\mbox{$\ba_1$}}
\put(-80,-10){\mbox{$\ba_2$}}
\put(-55,-10){\mbox{$\ba_3$}}
\put(-10,-10){\mbox{$\ba_{n-2}$}}
\put(20,-10){\mbox{$\ba_{n-1}$}}
\put(50,-10){\mbox{$\ba_{n}$}}
    
\end{picture}
\end{equation}

\begin{equation}
C_n = \mathfrak{sp}_n:
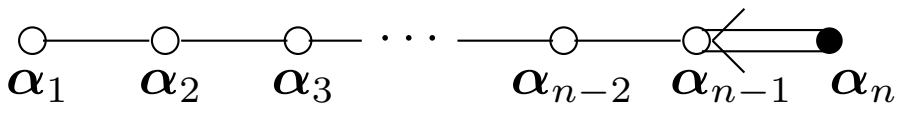
\begin{picture}(300,30)(-130,-2.5)

\put(-20,0){\line(1,0){18}}
\put(2,0){\line(1,0){20}}
\put(26,-2){\line(1,0){25}}
\put(26,2){\line(1,0){25}}

\put(28,0){\line(1,1){6}}
\put(28,0){\line(1,-1){6}}

\put(-98,0){\line(1,0){20}}
\put(-72,0){\line(1,0){20}}
\put(-48,0){\line(1,0){10}}

\put(-35,0){\mbox{$\ldots$}}

\put(-100,0){\circle{5}}
\put(-75,0){\circle{5}}
\put(-50,0){\circle{5}}
\put(0,0){\circle{5}}
\put(25,0){\circle{5}}
\put(50,0){\circle*{5}}

\put(-105,-10){\mbox{$\ba_1$}}
\put(-80,-10){\mbox{$\ba_2$}}
\put(-55,-10){\mbox{$\ba_3$}}
\put(-10,-10){\mbox{$\ba_{n-2}$}}
\put(20,-10){\mbox{$\ba_{n-1}$}}
\put(50,-10){\mbox{$\ba_{n}$}}
    
\end{picture}
\end{equation}

\begin{equation}
    D_n = \mathfrak{so}_{2n}:
    
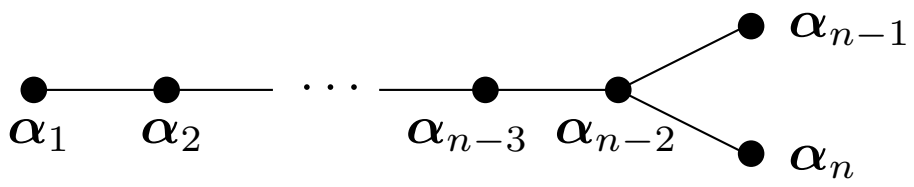
\begin{picture}(300,30)(-40,-2.5)
        \put(0,0){\line(1,0){45}}
\put(65,0){\line(1,0){45}}

\put(110,0){\line(2,1){25}}
\put(110,0){\line(2,-1){25}}

\put(50,0){\mbox{$\ldots$}}

\put(0,0){\circle*{5}}
\put(25,0){\circle*{5}}
\put(110,0){\circle*{5}}
\put(85,0){\circle*{5}}

\put(135,12){\circle*{5}}
\put(135,-12){\circle*{5}}

\put(-5,-10){\mbox{$\ba_1$}}
\put(20,-10){\mbox{$\ba_2$}}
\put(70,-10){\mbox{$\ba_{n-3}$}}
\put(98,-10){\mbox{$\ba_{n-2}$}}
\put(142,10){\mbox{$\ba_{n-1}$}}
\put(142,-15){\mbox{$\ba_{n}$}}

    \end{picture}
\end{equation}

\bigskip

\noindent Here, the arrows are directed from a longer simple positive root to a shorter one. Simple longer roots (or all roots if they come in one length) 
are represented by filled dots $\bullet$, while open dots $\circ$ represent shorter roots.

Exceptional groups correspond to the following Dynkin diagrams:
\begin{equation}
    E_6: 
    
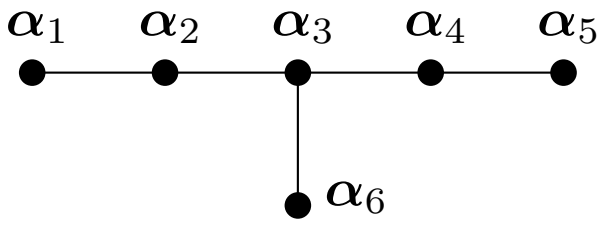
\begin{picture}(300,30)(-80,-10)
\put(0,0){\line(1,0){100}}
\put(50,0){\line(0,-1){25}}

\put(0,0){\circle*{5}}
\put(25,0){\circle*{5}}
\put(50,0){\circle*{5}}
\put(75,0){\circle*{5}}
\put(100,0){\circle*{5}}
\put(50,-25){\circle*{5}}

\put(-5,7){\mbox{$\ba_1$}}
\put(20,7){\mbox{$\ba_2$}}
\put(45,7){\mbox{$\ba_3$}}
\put(70,7){\mbox{$\ba_4$}}
\put(95,7){\mbox{$\ba_5$}}
\put(55,-25){\mbox{$\ba_6$}}

    \end{picture}
\end{equation}

\begin{equation}
    E_7: 
    
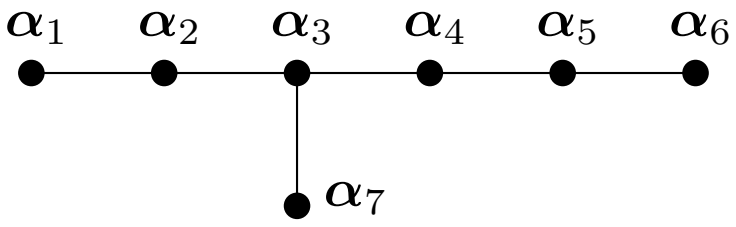
\begin{picture}(300,30)(-80,-10)
\put(-25,0){\line(1,0){125}}
\put(25,0){\line(0,-1){25}}

\put(-25,0){\circle*{5}}
\put(0,0){\circle*{5}}
\put(25,0){\circle*{5}}
\put(50,0){\circle*{5}}
\put(75,0){\circle*{5}}
\put(100,0){\circle*{5}}
\put(25,-25){\circle*{5}}

\put(-30,7){\mbox{$\ba_1$}}
\put(-5,7){\mbox{$\ba_2$}}
\put(20,7){\mbox{$\ba_3$}}
\put(45,7){\mbox{$\ba_4$}}
\put(70,7){\mbox{$\ba_5$}}
\put(95,7){\mbox{$\ba_6$}}
\put(30,-25){\mbox{$\ba_7$}}

    \end{picture}
\end{equation}

\medskip

\begin{equation}
    E_8: 
    
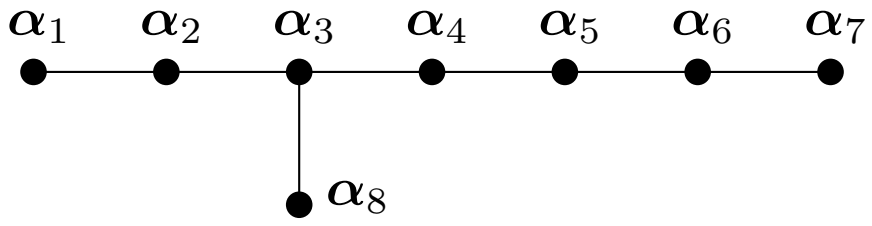
\begin{picture}(300,30)(-80,-10)
\put(-50,0){\line(1,0){150}}
\put(0,0){\line(0,-1){25}}

\put(-50,0){\circle*{5}}
\put(-25,0){\circle*{5}}
\put(0,0){\circle*{5}}
\put(25,0){\circle*{5}}
\put(50,0){\circle*{5}}
\put(75,0){\circle*{5}}
\put(100,0){\circle*{5}}
\put(0,-25){\circle*{5}}

\put(-55,7){\mbox{$\ba_1$}}
\put(-30,7){\mbox{$\ba_2$}}
\put(-5,7){\mbox{$\ba_3$}}
\put(20,7){\mbox{$\ba_4$}}
\put(45,7){\mbox{$\ba_5$}}
\put(70,7){\mbox{$\ba_6$}}
\put(95,7){\mbox{$\ba_7$}}
\put(5,-25){\mbox{$\ba_8$}}

    \end{picture}
\end{equation}
\begin{equation}\label{G2}
    G_2: 
    
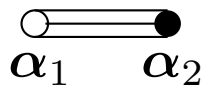
\begin{picture}(300,30)(-30,-2.5)
    \put(0,0){\circle{5}}
    \put(25,0){\circle*{5}}

    \put(-5,-10){\mbox{$\ba_1$}}
    \put(20,-10){\mbox{$\ba_2$}}

    \put(0,2.5){\line(1,0){25}}
    \put(2,0){\line(1,0){23}}
    \put(0,-2.5){\line(1,0){25}}
    \end{picture}
\end{equation}

\begin{equation}
    F_4:
    
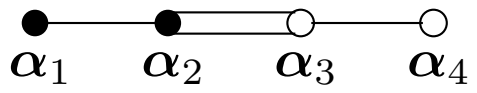
\begin{picture}(300,30)(-30,-2.5)
\put(0,0){\line(1,0){25}}
\put(25,2){\line(1,0){24}}
\put(25,-2){\line(1,0){24}}
\put(52,0){\line(1,0){21}}

\put(0,0){\circle*{5}}
\put(25,0){\circle*{5}}
\put(50,0){\circle{5}}
\put(75,0){\circle{5}}

\put(-5,-10){\mbox{$\ba_1$}}
\put(20,-10){\mbox{$\ba_2$}}
\put(45,-10){\mbox{$\ba_3$}}
\put(70,-10){\mbox{$\ba_4$}}

    \end{picture}
\end{equation}

\bigskip

In this paper, we use the following normalization of roots. For the $A_n$ series, all positive simple roots $\ba_j$ are of the same length, and $(\ba_j,\ba_j) = 2$. In the case of $B_n$ series, the first $n-1$ simple roots are long, and $(\ba_{\rm long},\ba_{\rm long}) = 2$, and the last root is short: $(\ba_n,\ba_n)=1$. It is important that for $B_1$, only the short simple root remains. For the $D_n$ series, all simple roots are of the same length: $(\ba_j,\ba_j)=2$. In the case of symplectic algebras $C_n$, first $n-1$ simple roots are short with $(\ba_{\rm short},\ba_{\rm short}) = 2$, while for the long root $(\ba_n,\ba_n)=4$. For the exceptional group $G_2$, there are the following scalar products: $(\ba_1,\ba_1)=2$, $(\ba_2,\ba_2)=6$. In the case of the exceptional group $F_4$, we normalize: $(\ba_1,\ba_1)= (\ba_2,\ba_2) = 2$, $(\ba_3,\ba_3) = (\ba_4,\ba_4) = 1$. For the exceptional groups $E_n$, all $(\ba_j,\ba_j)=2$. 

\begin{figure}[h!]
\begin{picture}(300,160)(-250,-80)

\thicklines

\put(0,0){\vector(1,0){45}}
\put(0,0){\vector(-1,0){45}}
\put(0,0){\vector(0,1){70}}
\put(0,0){\vector(0,-1){70}}

\put(0,0){\vector(-2,1){65}}
\put(0,0){\vector(2,-1){65}}
\put(0,0){\vector(2,1){65}}
\put(0,0){\vector(-2,-1){65}}
\put(0,0){\vector(-1,1.5){23}}
\put(0,0){\vector(1,-1.5){23}}
\put(0,0){\vector(1,1.5){23}}
\put(0,0){\vector(-1,-1.5){23}}

\put(45,5){\mbox{$\boldsymbol{\alpha}$}}
\put(-50,5){\mbox{$-\boldsymbol{\alpha}$}}
\put(65,20){\mbox{$\boldsymbol{\beta}+3\boldsymbol{\alpha}$}}
\put(25,35){\mbox{$\boldsymbol{\beta}+2\boldsymbol{\alpha}$}}
\put(5,65){\mbox{$2\boldsymbol{\beta}+3\boldsymbol{\alpha}$}}
\put(-35,40){\mbox{$\boldsymbol{\beta}+\boldsymbol{\alpha}$}}
\put(-70,35){\mbox{$\boldsymbol{\beta}$}}
    
\end{picture}
    \caption{\footnotesize Roots of the exceptional group $G_2$.}
    \label{fig:D-G2}
\end{figure}
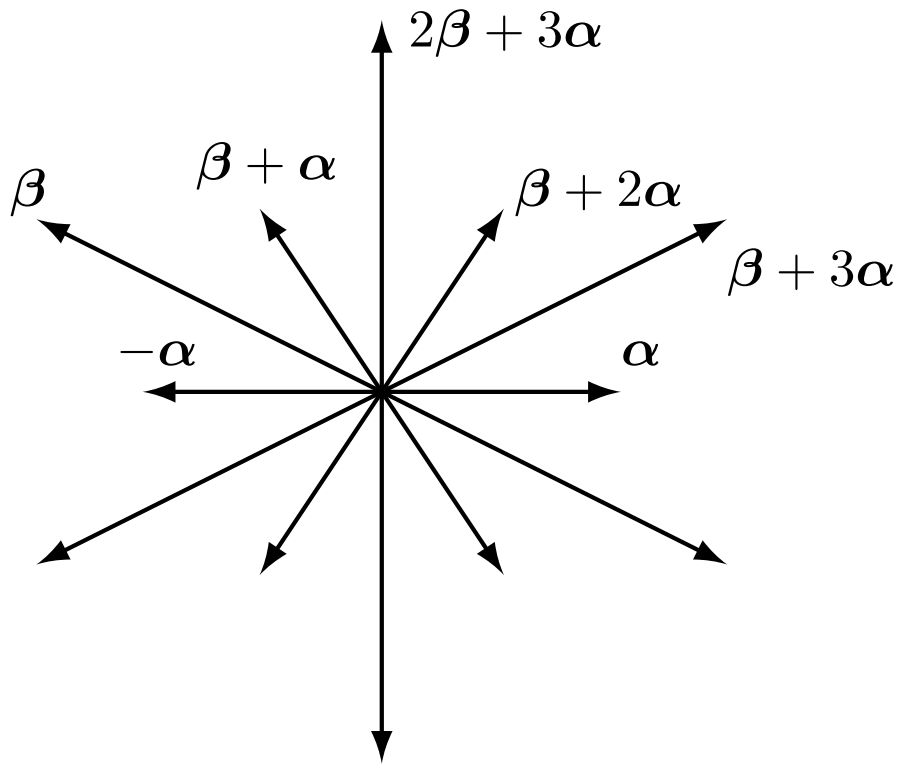

Root systems of algebras of rank 2 can be drawn on a plane. Positive roots of the $\sl_3$ algebra are shown in Fig.\,\ref{fig:A2}, ones of the $\so_5$ are presented in Fig.\,\ref{fig:B2}, and the root system of the $\mathfrak{g}_2$ Lie algebra is drawn in Fig.\,\ref{fig:D-G2}.

\begin{figure}[h!]
	\begin{picture}(300,140)(-180,-40)
		
		\put(50,20){\vector(1,0){50}}
		\put(50,20){\vector(0,1){50}}
		\put(50,20){\vector(1,1){50}}
		\put(50,20){\vector(1,1){25}}
		\put(50,20){\vector(-1,1){50}}
		
		\put(105,25){\mbox{$\boldsymbol{\alpha}_2$}}
		\put(105,55){\mbox{$2\boldsymbol{\alpha}_2+\boldsymbol{\alpha}_1$}}
		\put(80,40){\mbox{$\bo_2$}}
		\put(55,80){\mbox{$\boldsymbol{\alpha}_1+\boldsymbol{\alpha}_2=\bo_1$}}
		\put(8,70){\mbox{$\boldsymbol{\alpha}_1$}}
		
		\put(55,95){\mbox{$w_1$}}
		\put(120,80){\mbox{$w_2$}}
		\multiput(50,20)(0,9){9}{\line(0,1){4}}
		\multiput(50,20)(8,8){9}{\line(0.5,0.5){3.5}}
		
		\put(50,20){\circle*{5}}
		\put(50,72){\circle*{5}}
		\put(102,20){\circle*{5}}
		\put(-2,20){\circle*{5}}
		\put(50,-32){\circle*{5}}
		
	\end{picture}
	\caption{\footnotesize $B_2=\so_5$ positive roots $\ba_1$, $\ba_2$, $\ba_1+\ba_2$, $2\ba_2+\ba_1$. We normalize $|\ba_1|=\sqrt{2}$, $|\ba_2|=1$, so that $(\bo_1,\ba_1)=1$, and $(\bo_2,\ba_2)=\frac{1}{2}$. The Weyl group is generated by reflections about the dashed axes. Thick points denote vectors of the 5-dimensional defining representation. Its highest weight vector $\bl = \bo_1$ is the upper one. In general, $\bl = p_1\bo_1 + p_2 \bo_2$ with $p_{1,2}\in \mathbb{Z}_{\geq 0}$.}
	\label{fig:B2}
\end{figure}

\subsection{Representations}

In this subsection, we briefly outline how to construct finite-dimensional irreducible representations of highest weight. Such representations are enumerated by a {\it highest weight}:
\begin{equation}
    \bl = \sum_{i=1}^n p_i \bo_i\,,\quad p_i \in \mathbb{Z}_{\geq 0}\,,
\end{equation}
where $n$ is the rank of a simple Lie algebra and $\bo_i$ are {\it fundamental vectors} defined by
\begin{equation}\label{sc-prod-root-fundvec}
2\frac{(\bo_i,\boldsymbol{\alpha}_j)}{(\ba_j,\ba_j)} \equiv (\bo_i,\ba_j^\vee) = \delta_{ij}\,,
\end{equation}
i.e. the projection of $\bo_j$ onto the simple positive root $\ba_j$ is equal to $\frac{1}{2}$ of the length of this root. Here we define the coroot:
\begin{equation}
    \ba^\vee = \frac{2\ba}{(\ba,\ba)}\,.
\end{equation}
Other weights of a representation are built by the action of the lowering operators, i.e. by moving along negative simple roots $-\ba_i$, and applying Weyl reflections. Fundamental weights of $\sl_3$ and weights of its defining representation are drawn in Fig.\,\ref{fig:A2}, and those of $\so_5$ Lie algebra can be seen in Fig.\,\ref{fig:B2}.

Finite-dimensional irreducible representations of highest weight of classical Lie algebras can also be labelled by Young diagrams $R=[r_1,r_2,\dots,r_n]$, where $r_i$ is the length of the $i$-th row, and rows are enumerated from top to bottom. The connection between Young diagrams and highest weights is as follows.

\medskip

\noindent $\bullet$ For the $A_n$ series, given a highest weight $\bl = p_1 \bo_1 + p_2 \bo_2 + \dots + p_n \bo_n $, where $n = N-1$ is the rank of the $\sl_N$ Lie algebra, a corresponding Young diagram is $R = [r_1 = p_1 + p_2 + \dots p_n,\, r_2 = p_2 + \dots + p_n,\,\dots,\, r_n = p_n]$. The inverse transformation relates a Young diagram $R=[r_1,r_2,\dots,r_n]$ with a corresponding highest weight as follows: $\bl = \sum\limits_{i=1}^{n}(r_i - r_{i+1})\bo_i$. Provide the examples:
\begin{equation}
	\ydiagram{3,2} \ \leftrightarrow \ \bl = \bo_1 + 2 \bo_2\,, \quad \ydiagram{4} \ \leftrightarrow \ \bl = 4 \bo_1\,, \quad \ydiagram{5,5} \ \leftrightarrow \ \bl = 5 \bo_2\,, \quad \ydiagram{4,3,2,1} \ \leftrightarrow \ \bl = \bo_1 + \bo_2 + \bo_3 + \bo_4
\end{equation}

\noindent $\bullet$ Consider the $B_n$ series. Given a Young diagram $R=[r_1,r_2,\dots,r_n]$, a corresponding highest weight is $\bl = \sum\limits_{i=1}^{n-1}(r_i - r_{i+1})\bo_i + 2 r_n \bo_n$, where $n$ is the rank of the $\so_{N=2n+1}$ Lie algebra. Note that unlike the $\sl_N$ case, the correspondence between Young diagrams and highest weights now depends on $N$. We provide the examples:
\begin{equation}
\begin{aligned}
	\so(3)&:\quad \ydiagram{1} \ \leftrightarrow \ \bl = 2 \bo_1\,, \quad \ydiagram{2} \ \leftrightarrow \ \bl = 4 \bo_1\,, \quad \ydiagram{3} \ \leftrightarrow \ \bl = 6 \bo_1 \\
	\so(5)&:\quad \ydiagram{1} \ \leftrightarrow \ \bl = \bo_1\,, \quad \ydiagram{1,1} \ \leftrightarrow \ \bl = 2 \bo_2\,, \quad \ydiagram{2,1} \ \leftrightarrow \ \bl = \bo_1 + 2 \bo_2 \\
	\so(7)&:\quad \ydiagram{1} \ \leftrightarrow \ \bl = \bo_1\,, \quad \ydiagram{1,1} \ \leftrightarrow \ \bl = \bo_2\,, \quad \ydiagram{1,1,1} \ \leftrightarrow \ \bl = 2 \bo_3\,, \quad \ydiagram{2,1} \ \leftrightarrow \ \bl = \bo_1 + \bo_2 \\
	\so(9)&:\quad \ydiagram{1} \ \leftrightarrow \ \bl = \bo_1\,, \quad \ydiagram{1,1} \ \leftrightarrow \ \bl = \bo_2\,, \quad \ydiagram{1,1,1} \ \leftrightarrow \ \bl = \bo_3\,, \quad \ydiagram{2,1} \ \leftrightarrow \ \bl = \bo_1 + \bo_2
\end{aligned}
\end{equation}

\noindent $\bullet$ In the case of $D_n$ series, $\bl = \sum\limits_{i=1}^{n-2}(r_i - r_{i+1})\bo_i + (r_{n-1} + r_n) \bo_{n-1} + (r_{n-1} - r_n) \bo_n$, where $R=[r_1,r_2,\dots,r_n]$ is a Young diagram. List the examples:
\begin{equation}
\begin{aligned}
    \so(4)&:\quad \ydiagram{1} \ \leftrightarrow \ \bl = \bo_1 + \bo_2\,, \quad \ydiagram{1,1} \ \leftrightarrow \ \bl = 2 \bo_1\,, \quad \ydiagram{2,1} \ \leftrightarrow \ \bl = 3 \bo_1 + \bo_2 \\
    \so(6)&:\quad \ydiagram{1} \ \leftrightarrow \ \bl = \bo_1\,, \quad \ydiagram{1,1} \ \leftrightarrow \ \bl = \bo_2 + \bo_3\,,\quad \ydiagram{1,1,1} \ \leftrightarrow \ \bl = 2 \bo_2\,, \quad \ydiagram{2,1} \ \leftrightarrow \ \bl = \bo_1 + \bo_2 + \bo_3 \\
    \so(8)&:\quad \ydiagram{1} \ \leftrightarrow \ \bl = \bo_1\,, \quad \ydiagram{1,1} \ \leftrightarrow \ \bl = \bo_2\,, \quad \ydiagram{1,1,1} \ \leftrightarrow \ \bl = \bo_3 + \bo_4\,, \quad \ydiagram{2,1} \ \leftrightarrow \ \bl = \bo_1 + \bo_2 
\end{aligned}
\end{equation}

\noindent $\bullet$ For the $C_n$ series, the connection between Young diagrams and highest weights is the same as in the $A_n$ case: $\bl = \sum\limits_{i=1}^{n}(r_i - r_{i+1})\bo_i$.

\subsection{Decomposition of tensor products of representations}

Tensor products of irreducible representations can be decomposed into a direct sum of irreducible representations:
\begin{equation}\label{deco-tensor-product}
    V_{\boldsymbol{\Lambda}_1}\otimes V_{\boldsymbol{\Lambda}_2} = \bigoplus_i V_{\bl_i}^{\oplus m_i}\,,
\end{equation}
where $m_i$ is called the {\it multiplicity} of an irreducible representation $V_{\bl_i}$.

To compute the right-side of~\eqref{deco-tensor-product}, add all weights of the representation $\boldsymbol{\Lambda}_2$ to each weight of $\boldsymbol{\Lambda}_1$. The resulting weights belong to different irreducible representations $\bl_i$, which must be sorted out in order to find highest weights. Instead of all weights, one can consider just the dominant weights\footnote{A weight with only non-negative coordinates is called a {\it dominant weight}.} in the product, as each of the dominant weights represents an orbit in the irreducible representations $\bl_i$. 

Let us illustrate this procedure with the $\sl_2$ example. The fundamental representation $\Box$ consists of two weights $\bo$ and $-\bo$. The tensor product $\Box\otimes \Box$ includes the following dominant weights. One weight $2\bo = \bo + \bo$ and two weights $\boldsymbol{0}$: $\bo+(-\bo)$ and $(-\bo)+\bo$. The weight $2\bo$ is the highest weight of the representation $\ydiagram{2}\,$ that also includes one of the weights $\boldsymbol{0}$, and the remaining weight $\boldsymbol{0}$ is the highest weight of the singlet representation $\varnothing$. Thus, we obtain the following decomposition: $\Box\otimes\Box = \varnothing \oplus \ydiagram{2}\,$. In general, one has $[m]\otimes [n] = \bigoplus\limits_{k=|m-n|}^{m+n}[k]$.  


\subsection{Characters}\label{sec:characters}

Let $V_{\bl}$ be a finite-dimensional representation with weight-space decomposition:
\begin{equation}
    V_{\bl} = \bigoplus_{\bn} V_{\bn}\,,\quad M_{\bl}(\bn) = \dim V_{\bn}\,.
\end{equation}
All weights $\bn$ can be obtained from the highest weight $\bl$ via the action of lowering generators and Weyl reflections: $\bn = \bl - \sum\limits_{i=1}^r n_i \ba_i\,$, $n_i\in\mathbb Z_{\ge 0}\,$, where $r$ is the rank of a simple Lie algebra. 

The character of a representation $V_{\bl}$ is the sum
\begin{equation}\label{char-def}
    \chi_{\bl} = \sum_{\bn} M_{\bl}(\bn) e^{\bn}\,.
\end{equation}
Here $e^{\bn}$ is a formal symbol such that 
\begin{equation}
    e^{\bn_1}e^{\bn_2} = e^{\bn_1+\bn_2}\,,\quad e^0 = 1\,.
\end{equation}
The coefficient of \(e^{\bn}\) gives the multiplicity of the weight \(\bn\).

Let an algebra rank be $r$. Then, one can introduce variables $x_i = e^{\bo_i}$, and a weight $\bn = \sum_i a_i \bo_i$ corresponds to the monomial
\begin{equation}
    e^{\bn} = x_1^{a_1}\dots x_r^{a_r}\,.
\end{equation}
Characters are helpful when decomposing tensor products of representations:
\begin{equation}
    V_{\boldsymbol{\Lambda}_1} \otimes V_{\boldsymbol{\Lambda}_2} = \bigoplus_{\bl} N_{\boldsymbol{\Lambda}_1\boldsymbol{\Lambda}_2}^{\bl} V_{\bl} \quad \Longleftrightarrow \quad \chi_{\boldsymbol{\Lambda}_1\otimes \boldsymbol{\Lambda}_2} = \chi_{\boldsymbol{\Lambda}_1} \chi_{\boldsymbol{\Lambda}_2} = \sum_{\bl} N_{\boldsymbol{\Lambda}_1\boldsymbol{\Lambda}_2}^{\bl} \chi_{\bl}\,,
\end{equation}
where $N_{\boldsymbol{\Lambda}_1\boldsymbol{\Lambda}_2}^{\bl}$ is the multiplicity of a representation $V_{\bl}\in V_{\boldsymbol{\Lambda}_1}\otimes V_{\boldsymbol{\Lambda}_2}$ and is actually the same as $m_i$ in~\eqref{deco-tensor-product}. This relation is rather obvious: it follows from the definition of the character~\eqref{char-def} and the fact that weights are summed when taking the tensor product of representations.

One can also define the Adams operation on characters:
\begin{equation}
    \hat \psi^{(k)}(\chi_{\bl}) = \sum_{\bn} M_{\bl}(\bn) e^{k\bn}\,,\quad k=1,2,\dots
\end{equation}
In $x_i=e^{\bo_i}$ variables, this rule takes the especially simple form:
\begin{equation}
    \hat \psi^{(k)}\chi_{\bl}(x_1,\dots,x_n) = \chi_{\bl}(x_1^k,\dots,x_n^k)\,.
\end{equation}
We will get use of the following formula for an arbitrary representation $V_{\boldsymbol{\lambda}}$:
\begin{equation}\label{psi^2-Adams}
    \hat\psi^{(2)} \chi_{\boldsymbol{\lambda}} = \chi_{{\rm Sym}^2 \boldsymbol{\lambda}} - \chi_{\Lambda^2 \boldsymbol{\lambda}}\,.
\end{equation}
It follows from the definition of a character of the Lie group element $g$ acting on $V_{\bl}$ via a representation $\rho_{\bl}$:
\begin{equation}
    \chi_{\bl}(g) = \tr \rho_{\bl}(g)\,,
\end{equation}
and the expressions for projectors on symmetric and antisymmetric squares. This relation~\eqref{psi^2-Adams} allows to find out whether a representation from $V_{\boldsymbol{\lambda}}^{\otimes 2}$ comes from the symmetric ${\rm Sym}$ or antisymmetric $\Lambda$ squares. The corresponding signs enter the $\CR$-matrix eigenvalues, see~\eqref{R-mat-eigen-gen}.

Characters of classical simple Lie algebras are the celebrated Schur polynomials. Schur polynomials in $\boldsymbol{x}$ naturally extend to polynomials in the power sums $p_k$, forming a complete basis of the corresponding polynomial ring. The Adams operations likewise extend to an action on the time variables:
\begin{equation}\label{Adams-times}
    \hat \psi^{(m)} \chi_{\bl}(p_k) = \chi_{\bl}(p_{mk})\,.
\end{equation}
Below, we write down explicit formulas for the Schur polynomials that allow to calculate them efficiently.

\medskip 

\noindent $\bullet$ For the $A_n$ series, there is the Jacobi–Trudi formula, which expresses a Schur function in terms of complete homogeneous symmetric functions:
\begin{equation}
    s_{\bl} = \det_{1 \leq i,j \leq n}(h_{\lambda_i-i+j})\,,
\end{equation}
where
\begin{equation}
h_k(x_1,\ldots,x_n)
=\sum_{\substack{r_1+\cdots+r_n=k\\r_i\ge 0}}
x_1^{r_1}\cdots x_n^{r_n}.
\end{equation}
Schur polynomials can be rewritten in terms of the power sums:
\begin{equation}
p_k=\sum_{i=1}^{n}x_i^k\,.
\end{equation}

\noindent $\bullet$ For the $B_n$ series, the orthogonal analogue of the Jacobi--Trudi formula is
\begin{equation}
    s^{B}_{\boldsymbol{\lambda}} = \det_{1 \leq i,j \leq n}(h_{\lambda_i-i+j} - h_{\lambda_i - i - j +1})\,.
\end{equation}
These expressions can be rewritten in terms of the variables
\begin{equation}
    p_k^B = 1 + \sum_{i=1}^n (x_i^k + x_i^{-k})\,.
\end{equation}

\noindent $\bullet$ For the $C_n$ series, there is the symplectic Jacobi--Trudi formula:
\begin{equation}
s^C_{\bl}
=\frac12\det_{1\le i,j\le n}
\left(h_{\lambda_i-i+j}+h_{\lambda_i-i-j+2}\right)\,.
\end{equation}
It can be expressed in terms of the variables $p_k^C$:
\begin{equation}
    p_k^C = \sum_{i=1}^n (x_i^k + x_i^{-k})\,.
\end{equation}

\noindent $\bullet$ For the $D_n$ series, the orthogonal analogue of the Jacobi--Trudi formula is
\begin{equation}
    s_{\boldsymbol{\lambda}}^D = \det_{1 \leq i,j \leq n} (h_{\lambda_i - i +j} - h_{\lambda_i - i - j})\,.
\end{equation}
These orthogonal Schur polynomials can be also rewritten in terms of $p_k$:
\begin{equation}
    p_k^D = \sum_{i=1}^n (x_i^k + x_i^{-k})\,.
\end{equation}
These formulas allow to compute characters for classical Lie algebras quickly. It is also convenient to decompose~\eqref{psi^2-Adams} together with~\eqref{Adams-times}, as characters are polynomials in the power sums $p_k$ while they are polynomials in $x_i$ and $x_i^{-1}$.

\subsection{Dimensions, second Casimir operators, $\CR$-matrices eigenvalues}\label{sec:dims-Casimirs-R-matrices}

In this subsection, we introduce formulas for building blocks of quantum knot invariants for 2-strand torus knots. 

The generic formula for the dimension of an irreducible representation is
\begin{equation}
	\dim_R^{\mathfrak{g}} = \prod_{\boldsymbol{\alpha}>0} \frac{(\boldsymbol{\lambda}_R+\boldsymbol{\rho},\boldsymbol{\alpha})}{(\boldsymbol{\rho},\boldsymbol{\alpha})}\,,
\end{equation}
where $\boldsymbol{\lambda}_R$ is the highest weight of the representation labeled by a Young diagram $R$, $\boldsymbol{\rho}$ is the Weyl vector being the half-sum of all positive roots, and the product is taken over all positive roots.

This formula can be quantized to give the following expression for the quantum dimension:
\begin{equation}\label{qdim-gen}
	{}_q \dim_R^{\mathfrak{g}} = \prod_{\boldsymbol{\alpha}>0} \frac{[(\boldsymbol{\lambda}_R+\boldsymbol{\rho},\boldsymbol{\alpha})]}{[(\boldsymbol{\rho},\boldsymbol{\alpha})]}\,.
\end{equation}
The quantum dimensions for classical Lie algebras can be also computed as Schur polynomials at the special point $\boldsymbol{x}=q^{2 \boldsymbol{\rho}}$:
\be \label{Qdims-Schur}
    {}_q\dim^{\sl}_R = s_R\left(p_k = \frac{\{A^k\}}{\{q^k\}}\right)\,,\nn\\ \nn \\ 
    \quad {}_q\dim^{\so}_R = s^B_R\left(p_k = \frac{\{A^k\}}{\{q^k\}}\right) = s^D_R\left(p_k = \frac{(1-A^{-k}q^{-k})(A^k q^k+q^{2k})}{(q^{2k}-1)}\right)\,,\nn\\ \nn\\
    \quad {}_q\dim^{\sp}_R = s^C_R\left(p_k = \frac{(1-A^{-k}q^{k})(A^k q^k+1)}{(q^{2k}-1)}\right)\,.
\ee
The table of quantum dimensions for $\sl$, $\so$ and $\sp$ series is presented in Table~\ref{tab:Qdims}. 

Actually, for exceptional algebras, there is no traditional relation between Young diagrams and highest weights. In this case, dimensions can be labelled just by a highest weight $\bl$.

\begin{table}[h!]
	\renewcommand{\arraystretch}{1.8}
	\centering
\begin{tabular}{|c|c|c|c|}
	\hline
	& $\sl_N$ & $\so_N$ & $\sp_N$ \\
	\hline
	${}_q\dim_{[1]}$ & $\frac{\{A\}}{\{q\}}$ & 
    $\frac{(A+q)(Aq-1)}{Aq\{q\}}$
    & 
    $\frac{(A-q)(Aq+1)}{Aq\{q\}}$
    \\
	\hline
	${}_q\dim_{[2]}$ & $\frac{\{A\}\{A q\}}{\{q\}\{q^2\}}$ & 
    $\frac{(A+q)(Aq^3-1)\{A\}}{Aq^2\{q^2\}\{q\}}$
    & 
    $\frac{(A-q)(Aq^3+1)\{A\}}{Aq^2\{q^2\}\{q\}}$
    \\
	\hline
	${}_q\dim_{[3]}$ & $\frac{\{A\}\{A q\}\{A q^2\}}{\{q\}\{q^2\}\{q^3\}}$ & 
    $\frac{(A+q)(Aq^5-1)\{A\}\{A q\}}{Aq^3\{q^3\}\{q^2\}\{q\}}$
    & 
    $\frac{(A-q)(Aq^5+1)\{A\}\{A q\}}{Aq^3\{q^3\}\{q^2\}\{q\}}$
    \\
	\hline
	${}_q\dim_{[2,1]}$ & $\frac{\{A\}\{A q\}\{A/q\}}{\{q^3\}\{q\}^2}$ & 
    $\frac{(A+q^3)(Aq^3-1)\{A q\}\{A q^{-1}\}}{Aq^3\{q^3\}\{q\}^2}$
    & 
    $\frac{(A-q^3)(Aq^3+1)\{A q\}\{A q^{-1}\}}{Aq^3\{q^3\}\{q\}^2}$
    \\
	\hline
	${}_q\dim_{[2,2]}$ & $\frac{\{A\}^2\{A q\}\{A/q\}}{\{q^3\}\{q\} \{q^2\}^2}$ & 
    $\frac{(A+q)(Aq-1)(A+q^3)(Aq^3-1)\{A q^2\}\{A q^{-2}\}}{A^2q^4\{q\}\{q^2\}^2 \{q^3\}}$
    & 
    $\frac{(A-q)(Aq+1)(A-q^3)(Aq^3+1)\{A q^2\}\{A q^{-2}\}}{A^2q^4\{q\}\{q^2\}^2 \{q^3\}}$
    \\
	\hline
\end{tabular}
\caption{\footnotesize Quantum dimensions of the representations of the $\sl$, $\so$ and $\sp$ algebras. In the $\sl_N$ case, $A=q^N$; for the $\so_N$ algebra, $A = q^{N-1}$; and for the $\sp_N$, $A=q^{N+1}$.}\label{tab:Qdims}
\end{table}

The generic formula for the quadratic Casimir invariants is:
\begin{equation}\label{Casimir-gen}
	C_R = (\boldsymbol{\lambda}_R,\boldsymbol{\lambda}_R+2\boldsymbol{\rho})\,.
\end{equation}
Then, the $\CR$-matrix eigenvalues are:
\begin{equation}\label{R-mat-eigen-gen}
	\Lambda_R = \varepsilon_R \, q^{C_R/2}\,,
\end{equation}
where $\varepsilon_R$ is a sign depending on whether the representation $R$ comes from symmetric or antisymmetric square. This sign can be obtained from the Adams rule for the Schur polynomials, see~\eqref{psi^2-Adams}. For classical Lie algebras, there is a simpler formula:
\begin{equation}
	\Lambda_R = \varepsilon_R\, q^{\varkappa_R} A^{|R|/2}\,,
\end{equation}
where 
\begin{equation}\label{kappa}
    \varkappa_R = \sum_{(i,j)\in R}(j-i)
\end{equation}
is a sum over all boxes of a Young diagram $R$.

Provide the simplest example of computation of signs $\varepsilon_R$ using the Adams rule. Let us consider $[1]\otimes [1] = [2] \oplus [1,1]$ for the $\sl(N)$ Lie algebra. According to Section~\ref{sec:characters}, we take
\begin{equation}
    \hat \psi^{(2)} s_{[1]}(p_k) = s_{[1]}(p_{2k}) = p_2 = \frac{1}{2}(p_1^2 + p_2) - \frac{1}{2}(p_1^2 - p_2) = s_{[2]} - s_{[1,1]}\,.
\end{equation}
Thus, we get $\varepsilon_{[2]} = +1$, $\varepsilon_{[1,1]} = -1$.


\setcounter{equation}{0}
\section{Checks of generalized MMR-identity~\eqref{main0}}\label{sec:checks}

In this appendix, we list numerous examples, where we explicitly calculate Kashaev limits, 
like we explained in Section~\ref{sec:checks0}.
In all of them, the formula~\eqref{main0} describes the result for these 1-parametric series of representations. Note that this is expected to be true for the series $r\bl = [k_1r,k_2r,\ldots]$, where $k_i$ do not need to be coprime --- despite we did not include such examples in this list. 
Also, these explicit examples demonstrate that Kashaev limits in~\eqref{main0} are indeed naturally
described by the pairing $(\bo_i, \ba_j) = \frac{1}{2}\delta_{ij}(\ba_j,\ba_j)$ rather than by the scale invariant $\langle \bo_i,\ba_j \rangle = \delta_{ij}$.

Technically, we present this list in a more convenient form: 
by enumerating particular $\bl$ for particular groups in terms of their Young diagram labeling,
then apply~\eqref{main0} and then rewrite the result explicitly in terms of $\bt$.
But actually, it was this final result which was deduced from the series in KL.
We remind that the series could be also changed for polynomials by analytical continuation
to negative ranks of the underlying algebra --- what we have also checked in some of these examples.

\subsection{Algebras $\sl_N$}\label{sec:checks-sl(N)}

\paragraph{DE checks for representations $[r^2]$.} For the quadratic representations $[r^2]$ for knots $3_1$ and $4_1$, one can check our main formula~\eqref{main0} using~\eqref{su(N)-[r^2]-tref},~\eqref{su(N)-[r^2]-fig-eight}.

\medskip

\noindent $\bullet$ $\mathfrak{sl}_3$. For the knot $3_1$, we have~\eqref{su(3)-[r^2]-tref}:
\begin{equation}\label{su(3)-[r^2]-t-tref}
	H_{[r^2]}^{3_1}(q,A=q^3|\ft) = \sum_{p=0}^\infty (-)^p q^{p(p+5)}[p+1] \left( \prod_{i=0}^{p-1} \{\ft\, q^{i+3}\}\{\ft\, q^{-i}\} \right)\,.
\end{equation}
At the point $q=1$, we obtain:
\begin{equation}
	H_{[r^2]}^{3_1}(1,1|\ft) = \sum_{p=0}^\infty (-)^p (p+1) \{\ft\}^{2p} = \frac{1}{(1+\{\ft\}^2)^2} = \frac{1}{(\Al^{3_1}_{[1]}(\ft))^2}\,.
\end{equation}
For the knot $4_1$, we have~\eqref{su(3)-[r^2]-fig-eight}:
\begin{equation}\label{su(3)-[r^2]-t-fig-eight}
	H_{[r^2]}^{4_1}(q,A=q^3|\ft) = \sum_{p=0}^\infty [p+1] \left( \prod_{i=0}^{p-1} \{\ft\, q^{i+3}\}\{\ft\, q^{-i}\} \right)\,.
\end{equation}
For $q\rightarrow 1$, we obtain:
\begin{equation}
	H_{[r^2]}^{4_1}(1,1|\ft) = \sum_{p=0}^\infty (p+1) \{\ft\}^{2p} = \frac{1}{(1-\{\ft\}^2)^2} = \frac{1}{(\Al^{4_1}_{[1]}(\ft))^2}\,.
\end{equation}

\medskip


\noindent $\bullet$ $\mathfrak{sl}_4$. For the knot $3_1$, we have from~\eqref{su(N)-[r^2]-tref}:
\begin{equation}
	H^{3_1}_{[r^2]}(q,A=q^4|\ft)\Big|_{q\rightarrow 1} = \underbrace{\left( \sum_{k=0}^\infty \{\ft\}^{4k} \right)}_{\frac{1}{1-\{\ft\}^4}} \underbrace{\left( \sum_{p=0}^\infty (-)^p (p+1)^2 \{\ft\}^{2p} \right)}_{\frac{1-\{\ft\}^2}{(1+\{\ft\}^2)^3}} = \frac{1}{(1+\{\ft\}^2)^4} = \frac{1}{(\Al_{[1]}^{3_1}(\ft))^4}\,.
\end{equation}
For the knot $4_1$, we obtain from~\eqref{su(N)-[r^2]-fig-eight}:
\begin{equation}
	H^{4_1}_{[r^2]}(q,A=q^4|t)\Big|_{q\rightarrow 1} = \underbrace{\left( \sum_{k=0}^\infty \{\ft\}^{4k} \right)}_{\frac{1}{1-\{\ft\}^4}} \underbrace{\left( \sum_{p=0}^\infty (p+1)^2 \{\ft\}^{2p} \right)}_{\frac{1+\{\ft\}^2}{(1-\{\ft\}^2)^3}} = \frac{1}{(1-\{\ft\}^2)^4} = \frac{1}{(\Al_{[1]}^{4_1}(\ft))^4}\,.
\end{equation}

\medskip

\noindent $\bullet$ $\mathfrak{sl}_5$. For the knot $3_1$, we have from~\eqref{su(N)-[r^2]-tref}:
\begin{equation}
	H^{3_1}_{[r^2]}(q,A=q^5|\ft)\Big|_{q\rightarrow 1} = 1 - 6 \{\ft\}^2 + 21 \{\ft\}^4 - 56 \{\ft\}^6 + 126 \{\ft\}^8 + \dots = \sum_{n=0}^\infty (-)^n \binom{n+5}{5} \{\ft\}^{2n} = \frac{1}{(1+\{\ft\}^2)^6} = \frac{1}{(\Al_{[1]}^{3_1}(\ft))^6}\,.
\end{equation}
For the knot $4_1$, we obtain from~\eqref{su(N)-[r^2]-fig-eight}:
\begin{equation}
	H^{4_1}_{[r^2]}(q,A=q^5|\ft)\Big|_{q\rightarrow 1} = 1 + 6 \{\ft\}^2 + 21 \{\ft\}^4 + 56 \{\ft\}^6 + 126 \{\ft\}^8 + \dots = \sum_{n=0}^\infty \binom{n+5}{5} \{\ft\}^{2n} = \frac{1}{(1-\{\ft\}^2)^6} = \frac{1}{(\Al_{[1]}^{4_1}(\ft))^6}\,.
\end{equation}

\noindent $\bullet$ $\mathfrak{sl}_6$.
For the knot $3_1$, we have from~\eqref{su(N)-[r^2]-tref}:
\begin{equation}
	H^{3_1}_{[r^2]}(q,A=q^6|\ft)\Big|_{q\rightarrow 1} = 1 - 8 \{\ft\}^2 + 36 \{\ft\}^4 - 120 \{\ft\}^6 + 330 \{\ft\}^8 + \dots = \frac{1}{(1+\{\ft\}^2)^8} = \frac{1}{(\Al_{[1]}^{3_1}(\ft))^8}\,.
\end{equation}
For the knot $4_1$, we obtain from~\eqref{su(N)-[r^2]-fig-eight}:
\begin{equation}
	H^{4_1}_{[r^2]}(q,A=q^6|\ft)\Big|_{q\rightarrow 1} = 1 + 8 \{\ft\}^2 + 36 \{\ft\}^4 + 120 \{\ft\}^6 + 330 \{\ft\}^8 + \dots = \frac{1}{(1-\{\ft\}^2)^8} = \frac{1}{(\Al_{[1]}^{4_1}(\ft))^8}\,.
\end{equation}

\paragraph{Perturbative checks. Algebra $\mathfrak{sl}_3$.} For the Lie algebra $\mathfrak{sl}_3$, there are 2 positive simple roots $\boldsymbol{\alpha}_{1,2}$, and all the positive roots are $\boldsymbol{\alpha}_1$, $\boldsymbol{\alpha}_2$, $\boldsymbol{\alpha}_1 + \boldsymbol{\alpha}_2$. The finite-dimensional representations of $\mathfrak{sl}(3)$ are the representations of the highest weight $\bl = p_1\bo_1 + p_2 \bo_2$ with $p_{1,2}\in \mathbb{Z}_{\geq 0}$. See Fig.\,\ref{fig:A2}. We use the normalization of simple roots $(\ba_j,\ba_j)=2$ such that $(\bo_i,\ba_j)=\delta_{ij}$.

\medskip
	
\noindent $\bullet$ For the symmetric representations $[r]$, consider the highest weight $\bl = \bo_1$, so that
\begin{equation}\label{su3-r}
	\KL(H_{[r]}(q,A=q^3)) = \frac{1}{\Al_{[1]}(\ft^{(\bo_1,\boldsymbol{\alpha}_1)})\Al_{[1]}(\ft^{(\bo_1,\boldsymbol{\alpha}_1+\boldsymbol{\alpha}_2)})} = \frac{1}{(\Al_{[1]}(\ft))^2}\,.
\end{equation}

\noindent $\bullet$ For the rectangular representations $[r^2]$, consider the highest weight $\bl = \bo_2$ associated with the Young diagram $[1,1]$, so that
\begin{equation}\label{su3-r2}
	\KL(H_{[r^2]}(q,A=q^3)) = \frac{1}{\Al_{[1]}(\ft^{(\bo_2,\boldsymbol{\alpha}_2)})\Al_{[1]}(\ft^{(\bo_2,\boldsymbol{\alpha}_1+\boldsymbol{\alpha}_2)})} = \frac{1}{(\Al_{[1]}(\ft))^2}\,.
\end{equation}

\noindent $\bullet$ For representations $[2r,r]$, we consider the highest weight $\bl = \bo_1 + \bo_2$, where $\bo_{1,2}$ are the fundamental vectors, so that
\begin{equation}
	\KL(H_{[2r,r]}(q,A=q^3)) = \frac{1}{\Al_{[1]}(\ft^{(\bo_1 + \bo_2,\boldsymbol{\alpha}_1)})\Al_{[1]}(\ft^{(\bo_1 + \bo_2,\boldsymbol{\alpha}_2)})\Al_{[1]}(\ft^{(\bo_1 + \bo_2,\boldsymbol{\alpha}_1+\boldsymbol{\alpha}_2)})} = \frac{1}{(\Al_{[1]}(\ft))^2 \Al_{[2]}(\ft)}\,.
\end{equation}

\noindent $\bullet$ For representations $[3r,r]$, the highest weight $\bl = 2\bo_1 + \bo_2$, so that
\begin{equation}
	\KL(H_{[3r,r]}(q,A=q^3)) = \frac{1}{\Al_{[1]}(\ft^{( 2\bo_1 + \bo_2,\boldsymbol{\alpha}_1 )})\Al_{[1]}(\ft^{( 2\bo_1 + \bo_2,\boldsymbol{\alpha}_2)})\Al_{[1]}(\ft^{( 2\bo_1 + \bo_2,\boldsymbol{\alpha}_1+\boldsymbol{\alpha}_2 )})} = \frac{1}{\Al_{[1]}(\ft) \Al_{[2]}(\ft) \Al_{[3]}(\ft)}\,.
\end{equation}

\noindent $\bullet$ For representations $[3r,2r]$, the highest weight $\bl = \bo_1 + 2\bo_2$, so that
\begin{equation}
	\KL(H_{[3r,2r]}(q,A=q^3)) = \frac{1}{\Al_{[1]}(\ft^{(\bo_1 + 2\bo_2,\boldsymbol{\alpha}_1)})\Al_{[1]}(\ft^{(\bo_1 + 2\bo_2,\boldsymbol{\alpha}_2)})\Al_{[1]}(\ft^{(\bo_1 + 2\bo_2,\boldsymbol{\alpha}_1+\boldsymbol{\alpha}_2)})} = \frac{1}{\Al_{[1]}(\ft) \Al_{[2]}(\ft) \Al_{[3]}(\ft)}\,.
\end{equation}

\paragraph{Algebra $\mathfrak{sl}_4$.} For the Lie algebra $\mathfrak{sl}_4$, there are 3 positive simple roots $\boldsymbol{\alpha}_{1,2,3}$. All the positive roots are obtained from positive simple roots by Weyl reflections; they are $\boldsymbol{\alpha}_{1,2,3}$, $\boldsymbol{\alpha}_1+\boldsymbol{\alpha}_2$, $\boldsymbol{\alpha}_2+\boldsymbol{\alpha}_3$, $\boldsymbol{\alpha}_1+\boldsymbol{\alpha}_2+\boldsymbol{\alpha}_3$. The finite-dimensional representations of $\mathfrak{sl}_4$ are the representations of the highest weight $\bl = p_1\bo_1 + p_2 \bo_2 + p_3 \bo_3$ with $p_{1,2,3}\in \mathbb{Z}_{\geq 0}$.

\medskip

\noindent $\bullet$ For the symmetric representations $[r]$, the highest weight $\bl = \bo_1$, so that
\begin{equation}
	\KL(H_{[r]}(q,A=q^4)) = \frac{1}{\Al_{[1]}(\ft^{(\bo_1,\boldsymbol{\alpha}_1)})\Al_{[1]}(\ft^{(\bo_1,\boldsymbol{\alpha}_1+\boldsymbol{\alpha}_2)})\Al_{[1]}(\ft^{(\bo_1,\boldsymbol{\alpha}_1+\boldsymbol{\alpha}_2+\boldsymbol{\alpha}_3)})} = \frac{1}{(\Al_{[1]}(\ft))^3}\,.
\end{equation}

\noindent $\bullet$ For the rectangular representations $[r^2]$, the highest weight $\bl = \bo_2$, so that
\begin{equation}\label{[r^2]-su(4)}
	\KL(H_{[r^2]}(q,A=q^4)) = \frac{1}{\Al_{[1]}(\ft^{(\bo_2,\boldsymbol{\alpha}_2)})\Al_{[1]}(\ft^{(\bo_2,\boldsymbol{\alpha}_1+\boldsymbol{\alpha}_2)})\Al_{[1]}(\ft^{(\bo_2,\boldsymbol{\alpha}_2+\boldsymbol{\alpha}_3)})\Al_{[1]}(\ft^{(\bo_2,\boldsymbol{\alpha}_1+\boldsymbol{\alpha}_2+\boldsymbol{\alpha}_3)})} = \frac{1}{(\Al_{[1]}(\ft))^4}\,.
\end{equation}

\noindent $\bullet$ For the rectangular representations $[r^3]$, the highest weight $\bl = \bo_3$, so that
\begin{equation}
	\KL(H_{[r^3]}(q,A=q^4)) = \frac{1}{\Al_{[1]}(\ft^{(\bo_3,\boldsymbol{\alpha}_3)})
\Al_{[1]}(\ft^{(\bo_3,\boldsymbol{\alpha}_2+\boldsymbol{\alpha}_3)})
\Al_{[1]}(\ft^{(\bo_3,\boldsymbol{\alpha}_1+\boldsymbol{\alpha}_2+\boldsymbol{\alpha}_3)})} = \frac{1}{(\Al_{[1]}(\ft))^3}\,.
\end{equation}

\noindent $\bullet$ For the representations $[2r,r]$, the highest weight $\bl = \bo_1 + \bo_2$, so that
{\small \begin{equation}
\begin{aligned}
	\KL(H_{[2r,r]}(q,A=q^4)) &= \frac{1}{\Al_{[1]}(\ft^{(\bo_1+ \bo_2,\boldsymbol{\alpha}_1)})\Al_{[1]}(\ft^{(\bo_1+ \bo_2,\boldsymbol{\alpha}_2)})\Al_{[1]}(\ft^{(\bo_1+ \bo_2,\boldsymbol{\alpha}_1+\boldsymbol{\alpha}_2)})\Al_{[1]}(\ft^{(\bo_1+ \bo_2,\boldsymbol{\alpha}_2+\boldsymbol{\alpha}_3)})\Al_{[1]}(\ft^{(\bo_1+ \bo_2,\boldsymbol{\alpha}_1+\boldsymbol{\alpha}_2+\boldsymbol{\alpha}_3)})} = \\
	&= \frac{1}{(\Al_{[1]}(\ft))^3(\Al_{[2]}(\ft))^2}\,.
\end{aligned}
\end{equation}}

\noindent $\bullet$ For the representations $[3r,r]$, the highest weight $\bl = 2\bo_1 + \bo_2$, so that
{\small \begin{equation}
		\begin{aligned}
			\KL(H_{[3r,r]}(q,A=q^4)) &= \frac{1}{\Al_{[1]}(\ft^{( 2\bo_1+ \bo_2,\boldsymbol{\alpha}_1)})\Al_{[1]}(\ft^{( 2\bo_1+ \bo_2,\boldsymbol{\alpha}_2)})\Al_{[1]}(\ft^{( 2\bo_1+ \bo_2,\boldsymbol{\alpha}_1+\boldsymbol{\alpha}_2)})\Al_{[1]}(\ft^{( 2\bo_1+ \bo_2,\boldsymbol{\alpha}_2+\boldsymbol{\alpha}_3)})\Al_{[1]}(\ft^{( 2\bo_1+ \bo_2,\boldsymbol{\alpha}_1+\boldsymbol{\alpha}_2+\boldsymbol{\alpha}_3)})} = \\
			&= \frac{1}{(\Al_{[1]}(\ft))^2 \Al_{[2]}(\ft) (\Al_{[3]}(\ft))^2}\,.
		\end{aligned}
\end{equation}}

\noindent $\bullet$ For the representations $[3r,2r]$, the highest weight $\bl = \bo_1 + 2\bo_2$, so that
{\small \begin{equation}
		\begin{aligned}
			\KL(H_{[3r,2r]}(q,A=q^4)) &= \frac{1}{\Al_{[1]}(\ft^{(\bo_1+ 2\bo_2,\boldsymbol{\alpha}_1)})\Al_{[1]}(\ft^{(\bo_1+ 2\bo_2,\boldsymbol{\alpha}_2)})\Al_{[1]}(\ft^{(\bo_1+ 2\bo_2,\boldsymbol{\alpha}_1+\boldsymbol{\alpha}_2)})\Al_{[1]}(\ft^{(\bo_1+ 2\bo_2,\boldsymbol{\alpha}_2+\boldsymbol{\alpha}_3)})\Al_{[1]}(\ft^{(\bo_1+ 2\bo_2,\boldsymbol{\alpha}_1+\boldsymbol{\alpha}_2+\boldsymbol{\alpha}_3)})} = \\
			&= \frac{1}{\Al_{[1]}(\ft)(\Al_{[2]}(\ft))^2 (\Al_{[3]}(\ft))^2}\,.
		\end{aligned}
\end{equation}}

\noindent $\bullet$ For the representations $[2r,r,r]$, the highest weight $\bl = \bo_1 + \bo_3$, so that
{\small \begin{equation}
		\begin{aligned}
			\KL(H_{[2r,r,r]}(q,A=q^4)) &= \frac{1}{\Al_{[1]}(\ft^{(\bo_1+ \bo_3,\boldsymbol{\alpha}_1)})\Al_{[1]}(\ft^{(\bo_1+ \bo_3,\boldsymbol{\alpha}_3)})\Al_{[1]}(\ft^{(\bo_1+ \bo_3,\boldsymbol{\alpha}_1+\boldsymbol{\alpha}_2)})\Al_{[1]}(\ft^{(\bo_1+ \bo_3,\boldsymbol{\alpha}_2+\boldsymbol{\alpha}_3)})\Al_{[1]}(\ft^{(\bo_1+ \bo_3,\boldsymbol{\alpha}_1+\boldsymbol{\alpha}_2+\boldsymbol{\alpha}_3)})} = \\
			&= \frac{1}{(\Al_{[1]}(\ft))^4 \Al_{[2]}(\ft)}\,.
		\end{aligned}
\end{equation}}

\paragraph{Algebra $\mathfrak{sl}_5$.} For the Lie algebra $\mathfrak{sl}_5$, there are 4 positive simple roots $\boldsymbol{\alpha}_{1,2,3,4}$. All the positive roots are obtained from positive simple roots by Weyl reflections; they are $\boldsymbol{\alpha}_{1,2,3,4}$, $\boldsymbol{\alpha}_1+\boldsymbol{\alpha}_2$, $\boldsymbol{\alpha}_2+\boldsymbol{\alpha}_3$, $\boldsymbol{\alpha}_3+\boldsymbol{\alpha}_4$, $\boldsymbol{\alpha}_1+\boldsymbol{\alpha}_2+\boldsymbol{\alpha}_3$, $\boldsymbol{\alpha}_2+\boldsymbol{\alpha}_3+\boldsymbol{\alpha}_4$, $\boldsymbol{\alpha}_1+\boldsymbol{\alpha}_2+\boldsymbol{\alpha}_3+\boldsymbol{\alpha}_4$. The finite-dimensional representations of $\mathfrak{sl}_5$ are the representations of the highest weight $\bl = p_1\bo_1 + p_2 \bo_2 + p_3 \bo_3 + p_4 \bo_4$ with $p_{1,2,3,4}\in \mathbb{Z}_{\geq 0}$.

\medskip

\noindent $\bullet$ For the symmetric representations $[r]$, the highest weight $\bl = \bo_1$, so that
\begin{equation}
	\KL(H_{[r]}(q,A=q^5)) = \frac{1}{\Al_{[1]}(\ft^{(\bo_1,\boldsymbol{\alpha}_1)})\Al_{[1]}(\ft^{(\bo_1,\boldsymbol{\alpha}_1+\boldsymbol{\alpha}_2)})\Al_{[1]}(\ft^{(\bo_1,\boldsymbol{\alpha}_1+\boldsymbol{\alpha}_2+\boldsymbol{\alpha}_3)})\Al_{[1]}(\ft^{(\bo_1,\boldsymbol{\alpha}_1+\boldsymbol{\alpha}_2+\boldsymbol{\alpha}_3+\boldsymbol{\alpha}_4)})} = \frac{1}{(\Al_{[1]}(\ft))^4}\,.
\end{equation}

\noindent $\bullet$ For the rectangular representations $[r^2]$, the highest weight $\bl = \bo_2$, so that
{\small \begin{equation}
\begin{aligned}
	\KL(H_{[r^2]}(q,A=q^5)) &= \frac{1}{\Al(\ft^{(\bo_2,\boldsymbol{\alpha}_2)})\Al(\ft^{(\bo_2,\boldsymbol{\alpha}_1+\boldsymbol{\alpha}_2)})\Al(\ft^{(\bo_2,\boldsymbol{\alpha}_2+\boldsymbol{\alpha}_3)})\Al(\ft^{(\bo_2,\boldsymbol{\alpha}_1+\boldsymbol{\alpha}_2+\boldsymbol{\alpha}_3)})\Al(\ft^{(\bo_2,\boldsymbol{\alpha}_2+\boldsymbol{\alpha}_3+\boldsymbol{\alpha}_4)})\Al(\ft^{(\bo_2,\boldsymbol{\alpha}_1+\boldsymbol{\alpha}_2+\boldsymbol{\alpha}_3+\boldsymbol{\alpha}_4)})} = \\
	&= \frac{1}{(\Al_{[1]}(\ft))^6}\,.
\end{aligned}
\end{equation}}

\noindent $\bullet$ For the rectangular representations $[r^3]$, the highest weight $\bl = \bo_3$, so that
{\small \begin{equation}
		\begin{aligned}
			\KL(H_{[r^3]}(q,A=q^5)) &= \frac{1}{\Al(\ft^{(\bo_3,\boldsymbol{\alpha}_3)})\Al(\ft^{(\bo_3,\boldsymbol{\alpha}_2+\boldsymbol{\alpha}_3)})\Al(\ft^{(\bo_3,\boldsymbol{\alpha}_3+\boldsymbol{\alpha}_4)})\Al(\ft^{(\bo_3,\boldsymbol{\alpha}_1+\boldsymbol{\alpha}_2+\boldsymbol{\alpha}_3)})\Al(\ft^{(\bo_3,\boldsymbol{\alpha}_2+\boldsymbol{\alpha}_3+\boldsymbol{\alpha}_4)})\Al(\ft^{(\bo_3,\boldsymbol{\alpha}_1+\boldsymbol{\alpha}_2+\boldsymbol{\alpha}_3+\boldsymbol{\alpha}_4)})} = \\
			&= \frac{1}{(\Al_{[1]}(\ft))^6}\,.
		\end{aligned}
\end{equation}}

\noindent $\bullet$ For the rectangular representations $[r^4]$, the highest weight $\bl = \bo_4$, so that
\begin{equation}
	\KL(H_{[r^4]}(q,A=q^5)) = \frac{1}{\Al_{[1]}(\ft^{(\bo_4,\boldsymbol{\alpha}_4)})\Al_{[1]}(\ft^{(\bo_4,\boldsymbol{\alpha}_3+\boldsymbol{\alpha}_4)})\Al_{[1]}(\ft^{(\bo_4,\boldsymbol{\alpha}_2+\boldsymbol{\alpha}_3+\boldsymbol{\alpha}_4)})\Al_{[1]}(\ft^{(\bo_4,\boldsymbol{\alpha}_1+\boldsymbol{\alpha}_2+\boldsymbol{\alpha}_3+\boldsymbol{\alpha}_4)})} = \frac{1}{(\Al_{[1]}(\ft))^4}\,.
\end{equation}

\noindent $\bullet$ For the representations $[2r,r]$, the highest weight $\bl = \bo_1+\bo_2$, so that
\begin{equation}
\begin{aligned}
	&\KL(H_{[2r,r]}(q,A=q^5)) = \frac{1}{\Al_{[1]}(\ft^{(\bo_1+\bo_2,\boldsymbol{\alpha}_1)})\Al_{[1]}(\ft^{(\bo_1+\bo_2,\boldsymbol{\alpha}_2)})\Al_{[1]}(\ft^{(\bo_1+\bo_2,\boldsymbol{\alpha}_1+\boldsymbol{\alpha}_2)})\Al_{[1]}(\ft^{(\bo_1+\bo_2,\boldsymbol{\alpha}_2+\boldsymbol{\alpha}_3)})} \times \\
	&\times \frac{1}{\Al_{[1]}(\ft^{(\bo_1+\bo_2,\boldsymbol{\alpha}_1+\boldsymbol{\alpha}_2+\boldsymbol{\alpha}_3)})\Al_{[1]}(\ft^{(\bo_1+\bo_2,\boldsymbol{\alpha}_2+\boldsymbol{\alpha}_3+\boldsymbol{\alpha}_4)})\Al_{[1]}(\ft^{(\bo_1+\bo_2,\boldsymbol{\alpha}_1+\boldsymbol{\alpha}_2+\boldsymbol{\alpha}_3+\boldsymbol{\alpha}_4)})}  = \frac{1}{(\Al_{[1]}(\ft))^4 (\Al_{[2]}(\ft))^3}\,.
\end{aligned}
\end{equation}

\noindent $\bullet$ For the representations $[3r,r]$, the highest weight $\bl = 2\bo_1+\bo_2$, so that
\begin{equation}
	\begin{aligned}
		&\KL(H_{[3r,r]}(q,A=q^5)) = \frac{1}{\Al_{[1]}(\ft^{( 2\bo_1+\bo_2,\boldsymbol{\alpha}_1)})\Al_{[1]}(\ft^{( 2\bo_1+\bo_2,\boldsymbol{\alpha}_2)})\Al_{[1]}(\ft^{( 2\bo_1+\bo_2,\boldsymbol{\alpha}_1+\boldsymbol{\alpha}_2)})\Al_{[1]}(\ft^{( 2\bo_1+\bo_2,\boldsymbol{\alpha}_2+\boldsymbol{\alpha}_3)})} \times \\
		&\times \frac{1}{\Al_{[1]}(\ft^{( 2\bo_1+\bo_2,\boldsymbol{\alpha}_1+\boldsymbol{\alpha}_2+\boldsymbol{\alpha}_3)})\Al_{[1]}(\ft^{( 2\bo_1+\bo_2,\boldsymbol{\alpha}_2+\boldsymbol{\alpha}_3+\boldsymbol{\alpha}_4)})\Al_{[1]}(\ft^{( 2\bo_1+\bo_2,\boldsymbol{\alpha}_1+\boldsymbol{\alpha}_2+\boldsymbol{\alpha}_3+\boldsymbol{\alpha}_4)})}  = \frac{1}{(\Al_{[1]}(\ft))^3 \Al_{[2]}(\ft) (\Al_{[3]}(\ft))^3}\,.
	\end{aligned}
\end{equation}

\noindent $\bullet$ For the representations $[3r,2r]$, the highest weight $\bl = \bo_1+2\bo_2$, so that
\begin{equation}
	\begin{aligned}
		&\KL(H_{[3r,2r]}(q,A=q^5)) = \frac{1}{\Al_{[1]}(\ft^{(\bo_1+2\bo_2,\boldsymbol{\alpha}_1)})\Al_{[1]}(\ft^{(\bo_1+2\bo_2,\boldsymbol{\alpha}_2)})\Al_{[1]}(\ft^{(\bo_1+2\bo_2,\boldsymbol{\alpha}_1+\boldsymbol{\alpha}_2)})\Al_{[1]}(\ft^{(\bo_1+2\bo_2,\boldsymbol{\alpha}_2+\boldsymbol{\alpha}_3)})} \times \\
		&\times \frac{1}{\Al_{[1]}(\ft^{(\bo_1+2\bo_2,\boldsymbol{\alpha}_1+\boldsymbol{\alpha}_2+\boldsymbol{\alpha}_3)})\Al_{[1]}(\ft^{(\bo_1+2\bo_2,\boldsymbol{\alpha}_2+\boldsymbol{\alpha}_3+\boldsymbol{\alpha}_4)})\Al_{[1]}(\ft^{(\bo_1+2\bo_2,\boldsymbol{\alpha}_1+\boldsymbol{\alpha}_2+\boldsymbol{\alpha}_3+\boldsymbol{\alpha}_4)})}  = \frac{1}{\Al_{[1]}(\ft) (\Al_{[2]}(\ft))^3 (\Al_{[3]}(\ft))^3}\,.
	\end{aligned}
\end{equation}

\noindent $\bullet$ For the representations $[2r,r,r]$, the highest weight $\bl = \bo_1+\bo_3$, so that
{\small \begin{equation}\label{sl-last}
	\begin{aligned}
		\KL(H_{[2r,r,r]}(q,A=q^5)) &= \frac{1}{\Al_{[1]}(\ft^{(\bo_1+\bo_3,\boldsymbol{\alpha}_1)})\Al_{[1]}(\ft^{(\bo_1+\bo_3,\boldsymbol{\alpha}_3)})\Al_{[1]}(\ft^{(\bo_1+\bo_3,\boldsymbol{\alpha}_1+\boldsymbol{\alpha}_2)})\Al_{[1]}(\ft^{(\bo_1+\bo_3,\boldsymbol{\alpha}_2+\boldsymbol{\alpha}_3)})\Al_{[1]}(\ft^{(\bo_1+\bo_3,\boldsymbol{\alpha}_3+\boldsymbol{\alpha}_4)})} \times \\
		&\times \frac{1}{\Al_{[1]}(\ft^{(\bo_1+\bo_3,\boldsymbol{\alpha}_1+\boldsymbol{\alpha}_2+\boldsymbol{\alpha}_3)})\Al_{[1]}(\ft^{(\bo_1+\bo_3,\boldsymbol{\alpha}_2+\boldsymbol{\alpha}_3+\boldsymbol{\alpha}_4)})\Al_{[1]}(\ft^{(\bo_1+\bo_3,\boldsymbol{\alpha}_1+\boldsymbol{\alpha}_2+\boldsymbol{\alpha}_3+\boldsymbol{\alpha}_4)})}  = \frac{1}{(\Al_{[1]}(\ft))^6 (\Al_{[2]}(\ft))^2}\,.
	\end{aligned}
\end{equation}}

\paragraph{Algebra $\mathfrak{sl}_N$.}

The $\frac{N(N-1)}{2}$ positive roots form a triangle:

{\footnotesize
\be
\!\!\!\!\!\!\!\!\!\!\!\!\!\!\!\!\!\!\!\!\!\!
\begin{array}{cccccccccccc}
\boldsymbol{\alpha}_1 \!\!\! && \boldsymbol{\alpha}_2 && \boldsymbol{\alpha}_3 && \ldots && \boldsymbol{\alpha}_{N-2}&& \!\!\!\!\! \boldsymbol{\alpha}_{N-1} \\
& \boldsymbol{\alpha}_1+\boldsymbol{\alpha}_2 && \!\!\! \boldsymbol{\alpha}_2+\boldsymbol{\alpha}_3 &&
\boldsymbol{\alpha}_3+\boldsymbol{\alpha}_4 &\ldots & \boldsymbol{\alpha}_{N-3}+\boldsymbol{\alpha}_{N-2} &&
\boldsymbol{\alpha}_{N-2}+\boldsymbol{\alpha}_{N-1} \\
&&\!\!\!\!\!\boldsymbol{\alpha}_1+\boldsymbol{\alpha}_2+\boldsymbol{\alpha}_3\!\!\!\!\! &&
\!\!\!\!\!\boldsymbol{\alpha}_2+\boldsymbol{\alpha}_3 + \boldsymbol{\alpha}_4 && \ldots\!\!\!\!\! &&
\!\!\!\!\!\!\!\!\!\!\boldsymbol{\alpha}_{N-3}+\boldsymbol{\alpha}_{N-2}+\boldsymbol{\alpha}_{N-1}
\!\!\!\!\!\!\!\!\!\! \\ \\
&&&&&& \ldots \\ \\
&&&&&&\boldsymbol{\alpha}_{1}+\ldots+\boldsymbol{\alpha}_{N-1}
\end{array}
\nn
\ee
}

\bigskip

\noindent
with $N-1$ simple roots in the first line.
The non-trivial antisymmetric representations $[1^s]$ with $1\leq s\leq N-1$
are associated with the fundamental weights $ \bo_s$,
which have non-vanishing products with $s(N-s)$
positive roots, all these product are equal to unity.
For $s=1$ these are products with roots, involving $\boldsymbol{\alpha}_1$ ---
these are $N-1$ along the l.h.s. of the table.
For $s=2$ we need to count roots, involving $\boldsymbol{\alpha}_2$ --- there is a total $1+2+2+\ldots + 2 +1=
(N-1)+(N-3)=2(N-2)$ (items correspond to lines in the table).
For $s=3$ we have $1+2+3+3+\ldots +3+2+1=(N-1)+(N-3)+(N-5) =3(N-3)$.
And so on.
This $s(N-s)$ is exactly what needed to match (\ref{KLrect}).

Also, in general, from the above calculations, we guess:
\begin{equation}
	\KL(H_{[2r,r]}(q,A=q^N)) = \frac{1}{\Al_{[1]}(\ft)^{N-1}\Al_{[2]}(\ft)^{N-2}}\,,
\end{equation}
\begin{equation}
	\KL(H_{[3r,r]}(q,A=q^N)) = \frac{1}{\Al_{[1]}(\ft)^{N-2}\Al_{[2]}(\ft)\Al_{[3]}(\ft)^{N-2}}\,,
\end{equation}
\begin{equation}
	\KL(H_{[3r,2r]}(q,A=q^N)) = \frac{1}{\Al_{[1]}(\ft)\Al_{[2]}(\ft)^{N-2}\Al_{[3]}(\ft)^{N-2}}\,,
\end{equation}
\begin{equation}
	\KL(H_{[2r,r,r]}(q,A=q^N)) = \frac{1}{\Al_{[1]}(\ft)^{2(N-2)}\Al_{[2]}(\ft)^{N-3}}\,,
\end{equation}
\begin{equation}
	\KL(H_{[2r,r^{N-2}]}(q,A=q^N)) = \frac{1}{\Al_{[1]}(\ft)^{2(N-2)}\Al_{[2]}(\ft)}\,.
\end{equation}

\subsection{Algebras $\so_N$}

First, we should calculate Kauffman polynomials. For 2-strand torus knots, it is enough to know only $\so$ quantum dimensions and $\CR$-matrices eigenvalues expressed through quadratic Casimir invariants:
\begin{equation}
	|\Lambda_R| = q^{\varkappa_R} A^{\frac{|R|}{2}}\,,\quad \varkappa_R = \sum_{\{i,j\}\in R}(i-j)
\end{equation}
Signs of eigenvalues are easily obtained via the Adams rule. Framing factors can be chosen so that the Kauffman polynomial for the unknot equals $1$. Tensor product of irreducible representations can be decomposed using the equality between quantum dimensions. See details in Appendix~\ref{sec:Lie}.

\medskip

\noindent $\bullet$ For the fundamental representation, we have:
\begin{equation}
	[1] \otimes [1] = [2]_+ \oplus [1,1]_- \oplus \varnothing_+\,,
\end{equation}
where we indicate by $+$ and $-$ representations coming from symmetric and antisymmetric squares respectively, and the eigenvalues:
\begin{equation}
	\Lambda_\varnothing = 1\,, \quad \Lambda_{[2]} = q A\,, \quad \Lambda_{[1,1]} = -q^{-1}A\,,
\end{equation}
so that for odd $n$ for torus knots $T[2,n]$, the Kauffman polynomial is
\begin{equation}
	K_{[1]}^{[2,n]} = \frac{A^{2n}}{{}_q\dim^{\so}_{[1]}}\left( q^{-n} A^{-n} {}_q\dim^{\so}_{[2]} - q^n A^{-n} {}_q\dim^{\so}_{[1,1]} + 1 \right)\,.
\end{equation}

\noindent $\bullet$ For the first symmetric representation,
\begin{equation}
	[2]\otimes [2] = [4]_+ \oplus [3,1]_- \oplus [2,2]_+ \oplus [2]_+ \oplus [1,1]_- \oplus \varnothing_+\,,
\end{equation}
and the eigenvalues:
\begin{equation}
	\begin{aligned}
		\Lambda_\varnothing &= 1\,, \quad \Lambda_{[2]} = q A\,, \quad \Lambda_{[1,1]} = -q^{-1}A\,, \\
		\Lambda_{[4]} &= q^6 A^2\,, \quad \Lambda_{[3,1]} = -q^2 A^2\,, \quad \Lambda_{[2,2]} = A^2\,,
	\end{aligned}
\end{equation}
so that for odd $n$,
\begin{equation}
	K_{[2]}^{[2,n]} = \frac{q^{4n}A^{4n}}{{}_q\dim_{[2]}^{\so}} \left( q^{-6n} A^{-2n} {}_q\dim_{[4]}^{\so} - q^{-2n} A^{-2n} {}_q\dim_{[3,1]}^{\so} + A^{-2n} {}_q\dim_{[2,2]}^{\so} + q^{-n} A^{-n} {}_q\dim_{[2]}^{\so} - q^n A^{-n} {}_q\dim_{[1,1]}^{\so} + 1 \right)\,.
\end{equation}

\noindent $\bullet$ For the representation $[3]$, we have:
\begin{equation}
	[3]\otimes [3] = [6]_+ \oplus [5,1]_- \oplus [4,2]_+ \oplus [3,3]_- \oplus [4]_+ \oplus [3,1]_- \oplus [2,2]_+ \oplus [2]_+ \oplus [1,1]_- \oplus \varnothing_+\,,
\end{equation}
and the eigenvalues:
\begin{equation}
	\begin{aligned}
		\Lambda_\varnothing &= 1\,, \quad \Lambda_{[2]} = q A\,, \quad \Lambda_{[1,1]} = -q^{-1}A\,, \\
		\Lambda_{[4]} &= q^6 A^2\,, \quad \Lambda_{[3,1]} = -q^2 A^2\,, \quad \Lambda_{[2,2]} = A^2\,, \\
		\Lambda_{[6]} &= q^{15} A^3\,, \quad \Lambda_{[5,1]} = -q^9 A^3\,, \quad \Lambda_{[4,2]} = q^5 A^3\,, \quad \Lambda_{[3,3]} = -q^3 A^3\,,
	\end{aligned}
\end{equation}
so that for odd $n$,
\begin{equation}
	\begin{aligned}
		K^{[2,n]}_{[3]} &= \frac{q^{12n} A^{6n}}{{}_q\dim^\so_{[3]}} \big( q^{-15n} A^{-3n} {}_q\dim^\so_{[6]} - q^{-9n} A^{-3n} {}_q\dim^\so_{[5,1]} + q^{-5n} A^{-3n} {}_q\dim^\so_{[4,2]} - q^{-3n} A^{-3n} {}_q\dim^\so_{[3,3]} + \\
		&+ q^{-6n} A^{-2n} {}_q\dim_{[4]}^{\so} - q^{-2n} A^{-2n} {}_q\dim_{[3,1]}^{\so} + A^{-2n} {}_q\dim_{[2,2]}^{\so} + q^{-n} A^{-n} {}_q\dim_{[2]}^{\so} - q^n A^{-n} {}_q\dim_{[1,1]}^{\so} + 1 \big)\,.
	\end{aligned}
\end{equation}

\noindent $\bullet$ For the representation $[4]$,
\begin{equation}
	[4] \otimes [4] = [8]_+ \oplus [7,1]_- \oplus [6,2]_+ \oplus [5,3]_- \oplus [4,4]_+ \oplus [6]_+ \oplus [5,1]_- \oplus [4,2]_+ \oplus [3,3]_- \oplus [4]_+ \oplus [3,1]_- \oplus [2,2]_+ \oplus [2]_+ \oplus [1,1]_- \oplus \varnothing_+\,,
\end{equation}
and the eigenvalues:
\begin{equation}
	\begin{aligned}
		\Lambda_\varnothing &= 1\,, \quad \Lambda_{[2]} = q A\,, \quad \Lambda_{[1,1]} = -q^{-1}A\,, \\
		\Lambda_{[4]} &= q^6 A^2\,, \quad \Lambda_{[3,1]} = -q^2 A^2\,, \quad \Lambda_{[2,2]} = A^2\,, \\
		\Lambda_{[6]} &= q^{15} A^3\,, \quad \Lambda_{[5,1]} = -q^9 A^3\,, \quad \Lambda_{[4,2]} = q^5 A^3\,, \quad \Lambda_{[3,3]} = -q^3 A^3\,, \\
		\Lambda_{[8]} &= q^{28} A^4\,, \quad \Lambda_{[7,1]} = -q^{20} A^4\,, \quad \Lambda_{[6,2]} = q^{14} A^4\,, \quad \Lambda_{[5,3]} = -q^{10} A^4\,, \quad \Lambda_{[4,4]} = q^8 A^4\,,
	\end{aligned}
\end{equation}
so that for odd $n$,
{\small \begin{equation}
		\begin{aligned}
			K^{[2,n]}_{[4]} &= \frac{q^{24n} A^{8n}}{{}_q\dim^\so_{[4]}} \big( q^{-28n} A^{-4n} {}_q\dim^\so_{[8]} - q^{-20n} A^{-4n} {}_q\dim^\so_{[7,1]} + q^{-14n} A^{-4n} {}_q\dim^\so_{[6,2]} - q^{-10n} A^{-4n} {}_q\dim^\so_{[5,3]} + q^{-8n}A^{-4n} {}_q\dim^\so_{[4,4]} +  \\
			&+ q^{-15n} A^{-3n} {}_q\dim^\so_{[6]} - q^{-9n} A^{-3n} {}_q\dim^\so_{[5,1]} + q^{-5n} A^{-3n} {}_q\dim^\so_{[4,2]} - q^{-3n} A^{-3n} {}_q\dim^\so_{[3,3]} + \\
			&+ q^{-6n} A^{-2n} {}_q\dim_{[4]}^{\so} - q^{-2n} A^{-2n} {}_q\dim_{[3,1]}^{\so} + A^{-2n} {}_q\dim_{[2,2]}^{\so} + q^{-n} A^{-n} {}_q\dim_{[2]}^{\so} - q^n A^{-n} {}_q\dim_{[1,1]}^{\so} + 1 \big)\,.
		\end{aligned}
\end{equation}}

\noindent $\bullet$ For the first antisymmetric representation,
\begin{equation}
	[1,1]\otimes [1,1] = [1,1,1,1]_+ \oplus [2,1,1]_- \oplus [2,2]_+ \oplus [1,1]_- \oplus [2]_+ \oplus \varnothing_+\,,
\end{equation}
and the eigenvalues:
\begin{equation}
	\begin{aligned}
		\Lambda_\varnothing &= 1\,, \quad \Lambda_{[2]} = q A\,, \quad \Lambda_{[1,1]} = -q^{-1}A\,, \\
		\Lambda_{[1,1,1,1]} &= q^{-6} A^2\,, \quad \Lambda_{[2,1,1]} = -q^{-2} A^2\,, \quad \Lambda_{[2,2]} = A^2\,,
	\end{aligned}
\end{equation}
so that for odd $n$,
\begin{equation}
	K_{[1,1]}^{[2,n]} = \frac{q^{-4n}A^{4n}}{{}_q\dim_{[1,1]}^{\so}} \left( q^{6n} A^{-2n} {}_q\dim_{[1,1,1,1]}^{\so} - q^{2n} A^{-2n} {}_q\dim_{[2,1,1]}^{\so} + A^{-2n} {}_q\dim_{[2,2]}^{\so} + q^{-n} A^{-n} {}_q\dim_{[2]}^{\so} - q^n A^{-n} {}_q\dim_{[1,1]}^{\so} + 1 \right)\,.
\end{equation}

\noindent $\bullet$ For the representation $[2,2]$, we have:
{\small\begin{equation}
		\begin{aligned}
			&[2,2]\otimes [2,2] = \varnothing_+ \oplus [2]_+ \oplus [4]_+ \oplus [1,1]_- \oplus [2,2]_+ \oplus [2,2]_+ \oplus [3,1]_- \oplus [3,3]_- \oplus [4,2]_+ \oplus [4,4]_+ \oplus [2,1,1]_- \oplus [2,2,2]_+ \oplus [3,2,1]_+ \oplus \\
			&\oplus [3,2,1]_- \oplus [4,1,1]_- \oplus [4,2,2]_+ \oplus [4,3,1]_- \oplus [1,1,1,1]_+ \oplus [2,2,1,1]_- \oplus [2,2,2,2]_+ \oplus [3,1,1,1]_+ \oplus [3,2,2,1]_- \oplus [3,3,1,1]_+\,,
		\end{aligned}
\end{equation}}
and the eigenvalues:
\begin{equation}
	\begin{aligned}
		\Lambda_\varnothing &= 1\,, \quad \Lambda_{[2]} = q A\,, \quad \Lambda_{[1,1]} = -q^{-1}A\,, \\
		\Lambda_{[1,1,1,1]} &= q^{-6} A^2\,, \quad \Lambda_{[2,1,1]} = -q^{-2} A^2\,, \quad \Lambda_{[2,2]} = A^2\,, \quad \Lambda_{[4]} = q^6 A^2\,, \quad \Lambda_{[3,1]} = -q^2 A^2\,, \\
		\Lambda_{[3,3]} &= - q^3 A^3\,, \; \Lambda_{[4,2]} = q^5 A^3\,, \; \Lambda_{[2,2,2]} = q^{-3} A^3\,, \; \Lambda_{[3,2,1]} = \pm A^3\,, \; \Lambda_{[4,1,1]} = -q^3 A^3\,,\; \Lambda_{[2,2,1,1]} = - q^{-5} A^3\,, \; \Lambda_{[3,1,1,1]} = q^{-3} A^3\,, \\
		\Lambda_{[4,4]} &= q^8 A^4\,, \quad \Lambda_{[4,2,2]} = q^2 A^4\,, \quad \Lambda_{[2,2,2,2]} = q^{-8} A^4\,, \quad \Lambda_{[3,2,2,1]} = - q^{-4} A^4\,, \quad \Lambda_{[3,3,1,1]} = q^{-2} A^4\,, \quad \Lambda_{[4,3,1]} = -q^4 A^4\,,
	\end{aligned}
\end{equation}
so that for odd $n$,
\begin{equation}
	\begin{aligned}
		K_{[2,2]}^{[2,n]} &= \frac{A^{8n}}{{}_q\dim^\so_{[2,2]}}\big( q^{-8n}A^{-4n}{}_q\dim^\so_{[4,4]} + q^{-2n} A^{-4n} {}_q\dim^\so_{[4,2,2]} + q^{8n} A^{-4n} {}_q\dim^\so_{[2,2,2,2]} - q^{4n} A^{-4n} {}_q\dim^\so_{[3,2,2,1]} + \\
		&+ q^{2n} A^{-4n} {}_q\dim^\so_{[3,3,1,1]} - q^{-4n} A^{-4n} {}_q\dim^\so_{[4,3,1]} - q^{-3n} A^{-3n} {}_q\dim^\so_{[3,3]} + q^{-5n} A^{-3n} {}_q\dim^\so_{[4,2]} + \\
		&+ q^{3n} A^{-3n} {}_q\dim^\so_{[2,2,2]} - q^{-3n} A^{-3n} {}_q\dim^\so_{[4,1,1]} - q^{5n} A^{-3n} {}_q\dim^\so_{[2,2,1,1]} + q^{3n} A^{-3n} {}_q\dim^\so_{[3,1,1,1]} + \\
		&+ q^{6n} A^{-2n} {}_q\dim^\so_{[1,1,1,1]} - q^{2n} A^{-2n} {}_q\dim^\so_{[2,1,1]} + A^{-2n} {}_q\dim^\so_{[2,2]} + q^{-6n} A^{-2n} {}_q\dim^\so_{[4]} - q^{-2n} A^{-2n} {}_q\dim^\so_{[3,1]} + \\
		&+ q^{-n} A^{-n} {}_q\dim_{[2]}^{\so} - q^n A^{-n} {}_q\dim_{[1,1]}^{\so} + 1 \big)\,,
	\end{aligned}
\end{equation}
and so on.

Also note that for the $B_n$ series, we use the normalization $(\ba_j,\ba_j)=2$ for $j=1,\dots,n-1$ and $(\ba_n,\ba_n)=1$, so that $(\bo_i,\ba_j)=\delta_{ij}$ for $j=1,\dots,n-1$, and $(\bo_i,\ba_n)=\frac{1}{2}\delta_{in}$. In the case of $D_n$ series, all simple roots are of the same length, and $(\bo_i,\ba_j)=\delta_{ij}$.

\paragraph{Algebra $\mathfrak{so}_3$.} For the Lie algebra $\mathfrak{so}_3 \cong \sl_2$, there is only one positive root $\boldsymbol{\alpha}_1$. The finite-dimensional representations of $\mathfrak{so}_3$ are the representations of the highest weight $\bl = p_1 \bo_1$ with $p_1\in \mathbb{Z}_{\geq 0}$.

\medskip

\noindent $\bullet$ For the symmetric representations $[r]$, the vector\footnote{The representation of $\bl = \bo_1$ is the spinor representation, and we consider vector representations enumerated by Young diagrams.} $\bl = 2\bo_1 = [1]$, and the Kashaev limit for the corresponding Kauffman polynomials is
\begin{equation}\label{Kt-so(3)}
	\KL(K_{[r]}(q,A=q^2)) = \frac{1}{\Al_{[1]}(\ft^{(2\bo_1,\boldsymbol{\alpha}_1)})} = \frac{1}{\Al_{[1]}(\ft)}\,.
\end{equation}

\paragraph{Algebra $\mathfrak{so}_4$.} For the Lie algebra $\mathfrak{so}_4 \cong \sl_2\oplus \sl_2$, there are 2 positive simple roots $\boldsymbol{\alpha}_{1,2}$, and all the positive roots are $\boldsymbol{\alpha}_1$, $\boldsymbol{\alpha}_2$. The finite-dimensional representations of $\mathfrak{so}(4)$ are the representations of the highest weight $\bl = p_1\bo_1 + p_2 \bo_2$ with $p_{1,2}\in \mathbb{Z}_{\geq 0}$.

\medskip

\noindent $\bullet$ For the symmetric representations $[r]$, the highest weight $\bl = \bo_1 + \bo_2$, so that
\begin{equation}
	\KL(K_{[r]}(q,A=q^3)) = \frac{1}{\Al_{[1]}(\ft^{(\bo_1+\bo_2,\boldsymbol{\alpha}_1)})\Al_{[1]}(\ft^{(\bo_1+\bo_2,\boldsymbol{\alpha}_2)})} = \frac{1}{(\Al_{[1]}(\ft))^2}\,.
\end{equation}

\noindent $\bullet$ For the representations $[r^2]$, the highest weight $\bl = 2\bo_1$, so that
\begin{equation}
	\KL(K_{[r^2]}(q,A=q^3)) = \frac{1}{\Al_{[1]}(\ft^{(2\bo_1,\boldsymbol{\alpha}_1)})} = \frac{1}{\Al_{[2]}(\ft)}\,.
\end{equation}

\noindent $\bullet$ For the representations $[2r,r]$, the highest weight $\bl = 3\bo_1+\bo_2$, so that
\begin{equation}
	\KL(K_{[2r,r]}(q,A=q^3)) = \frac{1}{\Al_{[1]}(\ft^{(3\bo_1+\bo_2,\boldsymbol{\alpha}_1)})\Al_{[1]}(\ft^{(3\bo_1+\bo_2,\boldsymbol{\alpha}_2)})} = \frac{1}{\Al_{[1]}(\ft)\Al_{[3]}(\ft)}\,.
\end{equation}

\noindent $\bullet$ For the representations $[3r,r]$, the highest weight $\bl = 4\bo_1+2\bo_2$, so that
\begin{equation}
	\KL(K_{[3r,r]}(q,A=q^3)) = \frac{1}{\Al_{[1]}(\ft^{(4\bo_1+2\bo_2,\boldsymbol{\alpha}_1)})\Al_{[1]}(\ft^{(4\bo_1+2\bo_2,\boldsymbol{\alpha}_2)})} = \frac{1}{\Al_{[2]}(\ft)\Al_{[4]}(\ft)}\,.
\end{equation}

\noindent $\bullet$ For the representations $[3r,2r]$, the highest weight $\bl = 5\bo_1+\bo_2$, so that
\begin{equation}
	\KL(K_{[3r,2r]}(q,A=q^3)) = \frac{1}{\Al_{[1]}(\ft^{(5\bo_1+\bo_2,\boldsymbol{\alpha}_1)})\Al_{[1]}(\ft^{(5\bo_1+\bo_2,\boldsymbol{\alpha}_2)})} = \frac{1}{\Al_{[1]}(\ft)\Al_{[5]}(\ft)}\,.
\end{equation}

\paragraph{Algebra $\mathfrak{so}_5$.} For the Lie algebra $\mathfrak{so}_5$, there are 2 positive simple roots $\boldsymbol{\alpha}_{1,2}$, and all the positive roots are $\boldsymbol{\alpha}_1$, $\boldsymbol{\alpha}_2$, $\boldsymbol{\alpha}_1 + \boldsymbol{\alpha}_2$, $\boldsymbol{\alpha}_1 + 2\boldsymbol{\alpha}_2$. The finite-dimensional representations of $\mathfrak{so}_5$ are the representations of the highest weight $\bl = p_1\bo_1 + p_2 \bo_2$ with $p_{1,2}\in \mathbb{Z}_{\geq 0}$. See Fig.\,\ref{fig:B2}.

\medskip

\noindent $\bullet$ For the symmetric representations $[r]$, the highest weight $\bl = \bo_1$, so that
\begin{equation}
	\KL(K_{[r]}(q,A=q^4)) = \frac{1}{\Al_{[1]}(\ft^{(\bo_1,\boldsymbol{\alpha}_1)})\Al_{[1]}(\ft^{(\bo_1,\boldsymbol{\alpha}_1+\boldsymbol{\alpha}_2)})\Al_{[1]}(\ft^{(\bo_1,\boldsymbol{\alpha}_1+2\boldsymbol{\alpha}_2)})} = \frac{1}{(\Al_{[1]}(\ft))^3}\,.
\end{equation}

\noindent $\bullet$ For the representations $[r^2]$, the vector $\bl = 2\bo_2 $, and
\begin{equation}\label{Kt-so(5)-[r^2]}
	\KL(K_{[r^2]}(q,A=q^4)) = \frac{1}{\Al_{[1]}(\ft^{(2\bo_2,\boldsymbol{\alpha}_2)})\Al_{[1]}(\ft^{(2\bo_2,\boldsymbol{\alpha}_1+\boldsymbol{\alpha}_2)})\Al_{[1]}(\ft^{(2\bo_2,\boldsymbol{\alpha}_1+2\boldsymbol{\alpha}_2)})} = \frac{1}{(\Al_{[1]}(\ft))^2\Al_{[2]}(\ft)}\,.
\end{equation}

\medskip

\noindent $\bullet$ For the representations $[2r,r]$, the vector $\bl = \bo_1+2\bo_2$, and
\begin{equation}
\begin{aligned}
	\KL(K_{[2r,r]}(q,A=q^4)) &= \frac{1}{\Al_{[1]}(\ft^{(\bo_1+2\bo_2,\boldsymbol{\alpha}_1)})\Al_{[1]}(\ft^{(\bo_1+2\bo_2,\boldsymbol{\alpha}_2)})\Al_{[1]}(\ft^{(\bo_1+2\bo_2,\boldsymbol{\alpha}_1+\boldsymbol{\alpha}_2)})\Al_{[1]}(\ft^{(\bo_1+2\bo_2,\boldsymbol{\alpha}_1+2\boldsymbol{\alpha}_2)})} = \\
	&= \frac{1}{(\Al_{[1]}(\ft))^2\Al_{[2]}(\ft)\Al_{[3]}(\ft)}\,.
\end{aligned}
\end{equation}

\noindent $\bullet$ For the representations $[3r,r]$, the highest weight is $\bl = 2(\bo_1+\bo_2)$, so that
\begin{equation}
	\begin{aligned}
		\KL(K_{[3r,r]}(q,A=q^4)) &= \frac{1}{\Al_{[1]}(\ft^{(2\bo_1+2\bo_2,\boldsymbol{\alpha}_1)})\Al_{[1]}(\ft^{(2\bo_1+2\bo_2,\boldsymbol{\alpha}_2)})\Al_{[1]}(\ft^{(2\bo_1+2\bo_2,\boldsymbol{\alpha}_1+\boldsymbol{\alpha}_2)})\Al_{[1]}(\ft^{(2\bo_1+2\bo_2,\boldsymbol{\alpha}_1+2\boldsymbol{\alpha}_2)})} = \\
		&= \frac{1}{\Al_{[1]}(\ft)\Al_{[2]}(\ft)\Al_{[3]}(\ft)\Al_{[4]}(\ft)}\,.
	\end{aligned}
\end{equation}

\noindent $\bullet$ For the representations $[3r,2r]$, the highest weight is $\bl = \bo_1+4\bo_2$, so that
\begin{equation}
	\begin{aligned}
		\KL(K_{[3r,2r]}(q,A=q^4)) &= \frac{1}{\Al_{[1]}(\ft^{(\bo_1+4\bo_2,\boldsymbol{\alpha}_1)})\Al_{[1]}(\ft^{(\bo_1+4\bo_2,\boldsymbol{\alpha}_2)})\Al_{[1]}(\ft^{(\bo_1+4\bo_2,\boldsymbol{\alpha}_1+\boldsymbol{\alpha}_2)})\Al_{[1]}(\ft^{(\bo_1+4\bo_2,\boldsymbol{\alpha}_1+2\boldsymbol{\alpha}_2)})} = \\
		&= \frac{1}{\Al_{[1]}(\ft)\Al_{[2]}(\ft)\Al_{[3]}(\ft)\Al_{[5]}(\ft)}\,.
	\end{aligned}
\end{equation}

\paragraph{Algebra $\mathfrak{so}_6$.} For the Lie algebra $\mathfrak{so}_6$, there are 3 positive simple roots $\boldsymbol{\alpha}_{1,2,3}$, and all the positive roots are $\boldsymbol{\alpha}_{1,2,3}$, $\boldsymbol{\alpha}_1 + \boldsymbol{\alpha}_2$, $\boldsymbol{\alpha}_1 + \boldsymbol{\alpha}_3$, $\boldsymbol{\alpha}_1 + \boldsymbol{\alpha}_2 + \boldsymbol{\alpha}_3$. The finite-dimensional representations of $\mathfrak{so}_6$ are the representations of the highest weight $\bl = p_1\bo_1 + p_2 \bo_2  + p_3 \bo_3$ with $p_{1,2,3}\in \mathbb{Z}_{\geq 0}$.

\medskip

\noindent $\bullet$ For the symmetric representations $[r]$, the highest weight $\bl = \bo_1$, so that
\begin{equation}\label{[r]-so(6)}
	\KL(K_{[r]}(q,A=q^5)) = \frac{1}{\Al_{[1]}(\ft^{(\bo_1,\boldsymbol{\alpha}_1)})\Al_{[1]}(\ft^{(\bo_1,\boldsymbol{\alpha}_1+\boldsymbol{\alpha}_2)})\Al_{[1]}(\ft^{(\bo_1,\boldsymbol{\alpha}_1+\boldsymbol{\alpha}_3)})\Al_{[1]}(\ft^{(\bo_1,\boldsymbol{\alpha}_1+\boldsymbol{\alpha}_2+\boldsymbol{\alpha}_3)})} = \frac{1}{(\Al_{[1]}(\ft))^4}\,.
\end{equation}

\noindent $\bullet$ For the representations $[r^2]$, the highest weight $\bl = \bo_2 + \bo_3$, so that
\begin{equation}
\begin{aligned}
		\KL(K_{[r^2]}(q,A=q^5)) &= \frac{1}{\Al_{[1]}(\ft^{(\bo_2+\bo_3,\boldsymbol{\alpha}_2)})\Al_{[1]}(\ft^{(\bo_2+\bo_3,\boldsymbol{\alpha}_3)})\Al_{[1]}(\ft^{(\bo_2+\bo_3,\boldsymbol{\alpha}_1+\boldsymbol{\alpha}_2)})\Al_{[1]}(\ft^{(\bo_2+\bo_3,\boldsymbol{\alpha}_1+\boldsymbol{\alpha}_3)})\Al_{[1]}(\ft^{(\bo_2+\bo_3,\boldsymbol{\alpha}_1+\boldsymbol{\alpha}_2+\boldsymbol{\alpha}_3)})} \\
		&= \frac{1}{(\Al_{[1]}(\ft))^4\Al_{[2]}(\ft)}\,.
\end{aligned}
\end{equation}

\noindent $\bullet$ For the representations $[r^3]$, the highest weight $\bl = 2 \bo_2$, so that
\begin{equation}
	\KL(K_{[r^3]}(q,A=q^5)) = \frac{1}{\Al_{[1]}(\ft^{(2\bo_2,\boldsymbol{\alpha}_2)})\Al_{[1]}(\ft^{(2\bo_2,\boldsymbol{\alpha}_1+\boldsymbol{\alpha}_2)})\Al_{[1]}(\ft^{(2\bo_2,\boldsymbol{\alpha}_1+\boldsymbol{\alpha}_2+\boldsymbol{\alpha}_3)})} = \frac{1}{(\Al_{[2]}(\ft))^3}\,.
\end{equation}

\noindent $\bullet$ For the representations $[2r,r]$, the highest weight $\bl = \bo_1+\bo_2+\bo_3$, so that
\begin{equation}
	\begin{aligned}
		\KL(K_{[2r,r]}(q,A=q^5)) &= \frac{1}{\Al_{[1]}(\ft^{(\bo_1+\bo_2+\bo_3,\boldsymbol{\alpha}_1)})\Al_{[1]}(\ft^{(\bo_1+\bo_2+\bo_3,\boldsymbol{\alpha}_2)})\Al_{[1]}(\ft^{(\bo_1+\bo_2+\bo_3,\boldsymbol{\alpha}_3)})\Al_{[1]}(\ft^{(\bo_1+\bo_2+\bo_3,\boldsymbol{\alpha}_1+\boldsymbol{\alpha}_2)})}\times \\
		&\times \frac{1}{\Al_{[1]}(\ft^{(\bo_1+\bo_2+\bo_3,\boldsymbol{\alpha}_1+\boldsymbol{\alpha}_3)})\Al_{[1]}(\ft^{(\bo_1+\bo_2+\bo_3,\boldsymbol{\alpha}_1+\boldsymbol{\alpha}_2+\boldsymbol{\alpha}_3)})}  = \frac{1}{(\Al_{[1]}(\ft))^3(\Al_{[2]}(\ft))^2\Al_{[3]}(\ft)}\,.
	\end{aligned}
\end{equation}

\noindent $\bullet$ For the representations $[2r,r,r]$, the highest weight $\bl = \bo_1+2\bo_2$, so that
\begin{equation}
	\begin{aligned}
		\KL(K_{[2r,r,r]}(q,A=q^5)) &= \frac{1}{\Al_{[1]}(\ft^{(\bo_1+2\bo_2,\boldsymbol{\alpha}_1)})\Al_{[1]}(\ft^{(\bo_1+2\bo_2,\boldsymbol{\alpha}_2)})\Al_{[1]}(\ft^{(\bo_1+2\bo_2,\boldsymbol{\alpha}_1+\boldsymbol{\alpha}_2)})}\times \\
		&\times \frac{1}{\Al_{[1]}(\ft^{(\bo_1+2\bo_2,\boldsymbol{\alpha}_1+\boldsymbol{\alpha}_3)})\Al_{[1]}(\ft^{(\bo_1+2\bo_2,\boldsymbol{\alpha}_1+\boldsymbol{\alpha}_2+\boldsymbol{\alpha}_3)})}  = \frac{1}{(\Al_{[1]}(\ft))^2\Al_{[2]}(\ft)(\Al_{[3]}(\ft))^2}\,.
	\end{aligned}
\end{equation}

\noindent $\bullet$ For the representations $[3r,r]$, the highest weight $\bl = 2\bo_1+\bo_2+\bo_3$, so that
\begin{equation}
	\begin{aligned}
		\KL(K_{[3r,r]}(q,A=q^5)) &= \frac{1}{\Al_{[1]}(\ft^{(2\bo_1+\bo_2+\bo_3,\boldsymbol{\alpha}_1)})\Al_{[1]}(\ft^{(2\bo_1+\bo_2+\bo_3,\boldsymbol{\alpha}_2)})\Al_{[1]}(\ft^{(2\bo_1+\bo_2+\bo_3,\boldsymbol{\alpha}_3)})\Al_{[1]}(\ft^{(2\bo_1+\bo_2+\bo_3,\boldsymbol{\alpha}_1+\boldsymbol{\alpha}_2)})}\times \\
		&\times \frac{1}{\Al_{[1]}(\ft^{(2\bo_1+\bo_2+\bo_3,\boldsymbol{\alpha}_1+\boldsymbol{\alpha}_3)})\Al_{[1]}(\ft^{(2\bo_1+\bo_2+\bo_3,\boldsymbol{\alpha}_1+\boldsymbol{\alpha}_2+\boldsymbol{\alpha}_3)})}  = \frac{1}{(\Al_{[1]}(\ft))^2\Al_{[2]}(\ft)(\Al_{[3]}(\ft))^2\Al_{[4]}(\ft)}\,.
	\end{aligned}
\end{equation}

\noindent $\bullet$ For the representations $[3r,2r]$, the highest weight $\bl = \bo_1+2\bo_2+2\bo_3$, so that
\begin{equation}
	\begin{aligned}
		\KL(K_{[3r,2r]}(q,A=q^5)) &= \frac{1}{\Al_{[1]}(\ft^{(\bo_1+2\bo_2+2\bo_3,\boldsymbol{\alpha}_1)})\Al_{[1]}(\ft^{(\bo_1+2\bo_2+2\bo_3,\boldsymbol{\alpha}_2)})\Al_{[1]}(\ft^{(\bo_1+2\bo_2+2\bo_3,\boldsymbol{\alpha}_3)})\Al_{[1]}(\ft^{(\bo_1+2\bo_2+2\bo_3,\boldsymbol{\alpha}_1+\boldsymbol{\alpha}_2)})}\times \\
		&\times \frac{1}{\Al_{[1]}(\ft^{(\bo_1+2\bo_2+2\bo_3,\boldsymbol{\alpha}_1+\boldsymbol{\alpha}_3)})\Al_{[1]}(\ft^{(\bo_1+2\bo_2+2\bo_3,\boldsymbol{\alpha}_1+\boldsymbol{\alpha}_2+\boldsymbol{\alpha}_3)})}  = \frac{1}{\Al_{[1]}(\ft)(\Al_{[2]}(\ft))^2(\Al_{[3]}(\ft))^2\Al_{[5]}(\ft)}\,.
	\end{aligned}
\end{equation}

\paragraph{Algebra $\mathfrak{so}_7$.} For the Lie algebra $\mathfrak{so}_7$, there are 3 positive simple roots $\boldsymbol{\alpha}_{1,2,3}$, and all the positive roots are $\boldsymbol{\alpha}_{1,2,3}$, $\boldsymbol{\alpha}_1 + \boldsymbol{\alpha}_2$, $\boldsymbol{\alpha}_2 + \boldsymbol{\alpha}_3$, $\boldsymbol{\alpha}_1 + \boldsymbol{\alpha}_2 + \boldsymbol{\alpha}_3$, $\boldsymbol{\alpha}_2 + 2\boldsymbol{\alpha}_3$, $\boldsymbol{\alpha}_1 +\boldsymbol{\alpha}_2 + 2\boldsymbol{\alpha}_3$, $\boldsymbol{\alpha}_1 +2\boldsymbol{\alpha}_2 + 2\boldsymbol{\alpha}_3$. The finite-dimensional representations of $\mathfrak{so}_7$ are the representations of the highest weight $\bl = p_1\bo_1 + p_2 \bo_2  + p_3 \bo_3$ with $p_{1,2,3}\in \mathbb{Z}_{\geq 0}$.

\medskip

\noindent $\bullet$ For the symmetric representations $[r]$, the highest weight $\bl = \bo_1$, so that
{\small \begin{equation}
\begin{aligned}
		\KL(K_{[r]}(q,A=q^6)) &= \frac{1}{\Al_{[1]}(\ft^{(\bo_1,\boldsymbol{\alpha}_1)})\Al_{[1]}(\ft^{(\bo_1,\boldsymbol{\alpha}_1+\boldsymbol{\alpha}_2)})\Al_{[1]}(\ft^{(\bo_1,\boldsymbol{\alpha}_1+\boldsymbol{\alpha}_2+\boldsymbol{\alpha}_3)})\Al_{[1]}(\ft^{(\bo_1,\boldsymbol{\alpha}_1+\boldsymbol{\alpha}_2+2\boldsymbol{\alpha}_3)})\Al_{[1]}(\ft^{(\bo_1,\boldsymbol{\alpha}_1+2\boldsymbol{\alpha}_2+2\boldsymbol{\alpha}_3)})} = \\
		&= \frac{1}{(\Al_{[1]}(\ft))^5}\,.
\end{aligned}
\end{equation}}

\noindent $\bullet$ For the representations $[r^2]$, the highest weight $\bl = \bo_2$, so that
{\scriptsize \begin{equation}
		\begin{aligned}
			&\KL(K_{[r^2]}(q,A=q^6)) = \\
			&= \frac{1}{\Al_{[1]}(\ft^{(\bo_2,\boldsymbol{\alpha}_2)})\Al_{[1]}(\ft^{(\bo_2,\boldsymbol{\alpha}_1+\boldsymbol{\alpha}_2)})\Al_{[1]}(\ft^{(\bo_2,\boldsymbol{\alpha}_2+\boldsymbol{\alpha}_3)})\Al_{[1]}(\ft^{(\bo_2,\boldsymbol{\alpha}_2+2\boldsymbol{\alpha}_3)})\Al_{[1]}(\ft^{(\bo_2,\boldsymbol{\alpha}_1+\boldsymbol{\alpha}_2+\boldsymbol{\alpha}_3)})\Al_{[1]}(\ft^{(\bo_2,\boldsymbol{\alpha}_1+\boldsymbol{\alpha}_2+2\boldsymbol{\alpha}_3)})\Al_{[1]}(\ft^{(\bo_2,\boldsymbol{\alpha}_1+2\boldsymbol{\alpha}_2+2\boldsymbol{\alpha}_3)})} \\
			&= \frac{1}{(\Al_{[1]}(\ft))^6\Al_{[2]}(\ft)}\,.
		\end{aligned}
\end{equation}}

\noindent $\bullet$ For the representations $[r^3]$, the highest weight $\bl = 2\bo_3$, and
{\scriptsize \begin{equation}\label{so(7)-[r^3]}
		\begin{aligned}
			&\KL(K_{[r^3]}(q,A=q^6)) = \\
			&= \frac{1}{\Al_{[1]}(\ft^{(2\bo_3,\boldsymbol{\alpha}_3)})\Al_{[1]}(\ft^{(2\bo_3,\boldsymbol{\alpha}_2+\boldsymbol{\alpha}_3)})\Al_{[1]}(\ft^{(2\bo_3,\boldsymbol{\alpha}_2+2\boldsymbol{\alpha}_3)})\Al_{[1]}(\ft^{(2\bo_3,\boldsymbol{\alpha}_1+\boldsymbol{\alpha}_2+\boldsymbol{\alpha}_3)})\Al_{[1]}(\ft^{(2\bo_3,\boldsymbol{\alpha}_1+\boldsymbol{\alpha}_2+2\boldsymbol{\alpha}_3)})\Al_{[1]}(\ft^{(2\bo_3,\boldsymbol{\alpha}_1+2\boldsymbol{\alpha}_2+2\boldsymbol{\alpha}_3)})} \\
			&= \frac{1}{(\Al_{[1]}(\ft))^3(\Al_{[2]}(\ft))^3}\,.
		\end{aligned}
\end{equation}}

\medskip

\noindent $\bullet$ For the representations $[2r,r]$, the highest weight $\bl = \bo_1+\bo_2$, so that
\begin{equation}
	\begin{aligned}
		&\KL(K_{[2r,r]}(q,A=q^6)) = \\
		&= \frac{1}{\Al_{[1]}(\ft^{(\bo_1+\bo_2,\boldsymbol{\alpha}_1)})\Al_{[1]}(\ft^{(\bo_1+\bo_2,\boldsymbol{\alpha}_2)})\Al_{[1]}(\ft^{(\bo_1+\bo_2,\boldsymbol{\alpha}_1+\boldsymbol{\alpha}_2)})\Al_{[1]}(\ft^{(\bo_1+\bo_2,\boldsymbol{\alpha}_2+\boldsymbol{\alpha}_3)})\Al_{[1]}(\ft^{(\bo_1+\bo_2,\boldsymbol{\alpha}_2+2\boldsymbol{\alpha}_3)})} \times \\
		&\times \frac{1}{\Al_{[1]}(\ft^{(\bo_1+\bo_2,\boldsymbol{\alpha}_1+\boldsymbol{\alpha}_2+\boldsymbol{\alpha}_3)})\Al_{[1]}(\ft^{(\bo_1+\bo_2,\boldsymbol{\alpha}_1+\boldsymbol{\alpha}_2+2\boldsymbol{\alpha}_3)})\Al_{[1]}(\ft^{(\bo_1+\bo_2,\boldsymbol{\alpha}_1+2\boldsymbol{\alpha}_2+2\boldsymbol{\alpha}_3)})} = \frac{1}{(\Al_{[1]}(\ft))^4(\Al_{[2]}(\ft))^3\Al_{[3]}(\ft)}\,.
	\end{aligned}
\end{equation}

\noindent $\bullet$ For the representations $[2r,r,r]$, the vector $\bl = \bo_1+2\bo_3$, so that
\begin{equation}
	\begin{aligned}
		&\KL(K_{[2r,r,r]}(q,A=q^6)) = \\
		&= \frac{1}{\Al_{[1]}(\ft^{(\bo_1+2\bo_3,\boldsymbol{\alpha}_1)})\Al_{[1]}(\ft^{(\bo_1+2\bo_3,\boldsymbol{\alpha}_3)})\Al_{[1]}(\ft^{(\bo_1+2\bo_3,\boldsymbol{\alpha}_1+\boldsymbol{\alpha}_2)})\Al_{[1]}(\ft^{(\bo_1+2\bo_3,\boldsymbol{\alpha}_2+\boldsymbol{\alpha}_3)})\Al_{[1]}(\ft^{(\bo_1+2\bo_3,\boldsymbol{\alpha}_2+2\boldsymbol{\alpha}_3)})} \times \\
		&\times \frac{1}{\Al_{[1]}(\ft^{(\bo_1+2\bo_3,\boldsymbol{\alpha}_1+\boldsymbol{\alpha}_2+\boldsymbol{\alpha}_3)})\Al_{[1]}(\ft^{(\bo_1+2\bo_3,\boldsymbol{\alpha}_1+\boldsymbol{\alpha}_2+2\boldsymbol{\alpha}_3)})\Al_{[1]}(\ft^{(\bo_1+2\bo_3,\boldsymbol{\alpha}_1+2\boldsymbol{\alpha}_2+2\boldsymbol{\alpha}_3)})} = \frac{1}{(\Al_{[1]}(\ft))^4(\Al_{[2]}(\ft))^2(\Al_{[3]}(\ft))^2}\,.
	\end{aligned}
\end{equation}

\noindent $\bullet$ For the representations $[3r,r]$, the highest weight $\bl = 2\bo_1+\bo_2$, so that
{\small\begin{equation}
	\begin{aligned}
		&\KL(K_{[3r,r]}(q,A=q^6)) = \\
		&= \frac{1}{\Al_{[1]}(\ft^{(2\bo_1+\bo_2,\boldsymbol{\alpha}_1)})\Al_{[1]}(\ft^{(2\bo_1+\bo_2,\boldsymbol{\alpha}_2)})\Al_{[1]}(\ft^{(2\bo_1+\bo_2,\boldsymbol{\alpha}_1+\boldsymbol{\alpha}_2)})\Al_{[1]}(\ft^{(2\bo_1+\bo_2,\boldsymbol{\alpha}_2+\boldsymbol{\alpha}_3)})\Al_{[1]}(\ft^{(2\bo_1+\bo_2,\boldsymbol{\alpha}_2+2\boldsymbol{\alpha}_3)})} \times \\
		&\times \frac{1}{\Al_{[1]}(\ft^{(2\bo_1+\bo_2,\boldsymbol{\alpha}_1+\boldsymbol{\alpha}_2+\boldsymbol{\alpha}_3)})\Al_{[1]}(\ft^{(2\bo_1+\bo_2,\boldsymbol{\alpha}_1+\boldsymbol{\alpha}_2+2\boldsymbol{\alpha}_3)})\Al_{[1]}(\ft^{(2\bo_1+\bo_2,\boldsymbol{\alpha}_1+2\boldsymbol{\alpha}_2+2\boldsymbol{\alpha}_3)})} = \frac{1}{(\Al_{[1]}(\ft))^3\Al_{[2]}(\ft)(\Al_{[3]}(\ft))^3\Al_{[4]}(\ft)}\,.
	\end{aligned}
\end{equation}}

\noindent $\bullet$ For the representations $[3r,2r]$, the highest weight $\bl = \bo_1+2\bo_2$, so that
{\small\begin{equation}
		\begin{aligned}
			&\KL(K_{[3r,2r]}(q,A=q^6)) = \\
			&= \frac{1}{\Al_{[1]}(\ft^{(\bo_1+2\bo_2,\boldsymbol{\alpha}_1)})\Al_{[1]}(\ft^{(\bo_1+2\bo_2,\boldsymbol{\alpha}_2)})\Al_{[1]}(\ft^{(\bo_1+2\bo_2,\boldsymbol{\alpha}_1+\boldsymbol{\alpha}_2)})\Al_{[1]}(\ft^{(\bo_1+2\bo_2,\boldsymbol{\alpha}_2+\boldsymbol{\alpha}_3)})\Al_{[1]}(\ft^{(\bo_1+2\bo_2,\boldsymbol{\alpha}_2+2\boldsymbol{\alpha}_3)})} \times \\
			&\times \frac{1}{\Al_{[1]}(\ft^{(\bo_1+2\bo_2,\boldsymbol{\alpha}_1+\boldsymbol{\alpha}_2+\boldsymbol{\alpha}_3)})\Al_{[1]}(\ft^{(\bo_1+2\bo_2,\boldsymbol{\alpha}_1+\boldsymbol{\alpha}_2+2\boldsymbol{\alpha}_3)})\Al_{[1]}(\ft^{(\bo_1+2\bo_2,\boldsymbol{\alpha}_1+2\boldsymbol{\alpha}_2+2\boldsymbol{\alpha}_3)})} = \frac{1}{\Al_{[1]}(\ft)(\Al_{[2]}(\ft))^3(\Al_{[3]}(\ft))^3\Al_{[5]}(\ft)}\,.
		\end{aligned}
\end{equation}}

\paragraph{Algebra $\mathfrak{so}_8$.} For the Lie algebra $\mathfrak{so}_8$, there are 4 positive simple roots $\boldsymbol{\alpha}_{1,2,3,4}$, and all the positive roots are $\boldsymbol{\alpha}_{1,2,3,4}$, $\boldsymbol{\alpha}_1 + \boldsymbol{\alpha}_2$, $\boldsymbol{\alpha}_2 + \boldsymbol{\alpha}_3$, $\boldsymbol{\alpha}_2 + \boldsymbol{\alpha}_4$, $\boldsymbol{\alpha}_1 + \boldsymbol{\alpha}_2 + \boldsymbol{\alpha}_3$, $\boldsymbol{\alpha}_1 + \boldsymbol{\alpha}_2 + \boldsymbol{\alpha}_4$, $\boldsymbol{\alpha}_2 + \boldsymbol{\alpha}_3 + \boldsymbol{\alpha}_4$, $\boldsymbol{\alpha}_1 + \boldsymbol{\alpha}_2 + \boldsymbol{\alpha}_3 + \boldsymbol{\alpha}_4$, $\boldsymbol{\alpha}_1 + 2 \boldsymbol{\alpha}_2 + \boldsymbol{\alpha}_3 + \boldsymbol{\alpha}_4$. The finite-dimensional representations of $\mathfrak{so}_8$ are the representations of the highest weight $\bl = p_1\bo_1 + p_2 \bo_2  + p_3 \bo_3 + p_4 \bo_4$ with $p_{1,2,3,4}\in \mathbb{Z}_{\geq 0}$.

\medskip

\noindent $\bullet$ For the symmetric representations $[r]$, the highest weight $\bl = \bo_1$, so that
{\small \begin{equation}
\begin{aligned}
	&\KL(K_{[r]}(q,A=q^7)) = \\
	&= \frac{1}{\Al_{[1]}(\ft^{(\bo_1,\boldsymbol{\alpha}_1)})\Al_{[1]}(\ft^{(\bo_1,\boldsymbol{\alpha}_1+\boldsymbol{\alpha}_2)})\Al_{[1]}(\ft^{(\bo_1,\boldsymbol{\alpha}_1+\boldsymbol{\alpha}_2+\boldsymbol{\alpha}_3)})\Al_{[1]}(\ft^{(\bo_1,\boldsymbol{\alpha}_1+\boldsymbol{\alpha}_2+\boldsymbol{\alpha}_4)})\Al_{[1]}(\ft^{(\bo_1,\boldsymbol{\alpha}_1+\boldsymbol{\alpha}_2+\boldsymbol{\alpha}_3+\boldsymbol{\alpha}_4)})\Al_{[1]}(\ft^{(\bo_1,\boldsymbol{\alpha}_1+2\boldsymbol{\alpha}_2+\boldsymbol{\alpha}_3+\boldsymbol{\alpha}_4)})} \\
	&= \frac{1}{(\Al_{[1]}(\ft))^6}\,.
\end{aligned}
\end{equation}}

\noindent $\bullet$ For the representations $[r^2]$, the highest weight $\bl = \bo_2$, so that
\begin{equation}
\begin{aligned}
	&\KL(K_{[r^2]}(q,A=q^7)) = \\
	&= \frac{1}{\Al_{[1]}(\ft^{(\bo_2,\boldsymbol{\alpha}_2)})\Al_{[1]}(\ft^{(\bo_2,\boldsymbol{\alpha}_1+\boldsymbol{\alpha}_2)})\Al_{[1]}(\ft^{(\bo_2,\boldsymbol{\alpha}_2+\boldsymbol{\alpha}_3)})\Al_{[1]}(\ft^{(\bo_2,\boldsymbol{\alpha}_2+\boldsymbol{\alpha}_4)})\Al_{[1]}(\ft^{(\bo_2,\boldsymbol{\alpha}_1+\boldsymbol{\alpha}_2+\boldsymbol{\alpha}_3)})\Al_{[1]}(\ft^{(\bo_2,\boldsymbol{\alpha}_1+\boldsymbol{\alpha}_2+\boldsymbol{\alpha}_4)})}\times \\
	&\times \frac{1}{\Al_{[1]}(\ft^{(\bo_2,\boldsymbol{\alpha}_2+\boldsymbol{\alpha}_3+\boldsymbol{\alpha}_4)})\Al_{[1]}(\ft^{(\bo_2,\boldsymbol{\alpha}_1+\boldsymbol{\alpha}_2+\boldsymbol{\alpha}_3+\boldsymbol{\alpha}_4)})\Al_{[1]}(\ft^{(\bo_2,\boldsymbol{\alpha}_1+2\boldsymbol{\alpha}_2+\boldsymbol{\alpha}_3+\boldsymbol{\alpha}_4)})}  = \frac{1}{(\Al_{[1]}(\ft))^8\Al_{[2]}(\ft)}\,.
\end{aligned}
\end{equation}

\noindent $\bullet$ For the representations $[r^3]$, the highest weight $\bl = \bo_3+ \bo_4$, so that
{\footnotesize \begin{equation}
		\begin{aligned}
			&\KL(K_{[r^3]}(q,A=q^7)) = \\
			&= \frac{1}{\Al_{[1]}(\ft^{(\bo_3+\bo_4,\boldsymbol{\alpha}_3)})\Al_{[1]}(\ft^{(\bo_3+\bo_4,\boldsymbol{\alpha}_4)})\Al_{[1]}(\ft^{(\bo_3+\bo_4,\boldsymbol{\alpha}_2+\boldsymbol{\alpha}_3)})\Al_{[1]}(\ft^{(\bo_3+\bo_4,\boldsymbol{\alpha}_2+\boldsymbol{\alpha}_4)})\Al_{[1]}(\ft^{(\bo_3+\bo_4,\boldsymbol{\alpha}_1+\boldsymbol{\alpha}_2+\boldsymbol{\alpha}_3)})\Al_{[1]}(\ft^{(\bo_3+\bo_4,\boldsymbol{\alpha}_1+\boldsymbol{\alpha}_2+\boldsymbol{\alpha}_4)})}\times \\
			&\times \frac{1}{\Al_{[1]}(\ft^{(\bo_3+\bo_4,\boldsymbol{\alpha}_2+\boldsymbol{\alpha}_3+\boldsymbol{\alpha}_4)})\Al_{[1]}(\ft^{(\bo_3+\bo_4,\boldsymbol{\alpha}_1+\boldsymbol{\alpha}_2+\boldsymbol{\alpha}_3+\boldsymbol{\alpha}_4)})\Al_{[1]}(\ft^{(\bo_3+\bo_4,\boldsymbol{\alpha}_1+2\boldsymbol{\alpha}_2+\boldsymbol{\alpha}_3+\boldsymbol{\alpha}_4)})}  = \frac{1}{(\Al_{[1]}(\ft))^6(\Al_{[2]}(\ft))^3}\,.
		\end{aligned}
\end{equation}}

\noindent $\bullet$ For the representations $[r^4]$, the highest weight $\bl = 2\bo_3$, so that
\begin{equation}
		\begin{aligned}
			&\KL(K_{[r^4]}(q,A=q^7)) = \\
			&= \frac{1}{\Al_{[1]}(\ft^{(2\bo_3,\boldsymbol{\alpha}_3)})\Al_{[1]}(\ft^{(2\bo_3,\boldsymbol{\alpha}_2+\boldsymbol{\alpha}_3)})\Al_{[1]}(\ft^{(2\bo_3,\boldsymbol{\alpha}_1+\boldsymbol{\alpha}_2+\boldsymbol{\alpha}_3)})\Al_{[1]}(\ft^{(2\bo_3,\boldsymbol{\alpha}_1+\boldsymbol{\alpha}_2+\boldsymbol{\alpha}_4)})}\times \\
			&\times \frac{1}{\Al_{[1]}(\ft^{(2\bo_3,\boldsymbol{\alpha}_2+\boldsymbol{\alpha}_3+\boldsymbol{\alpha}_4)})\Al_{[1]}(\ft^{(2\bo_3,\boldsymbol{\alpha}_1+\boldsymbol{\alpha}_2+\boldsymbol{\alpha}_3+\boldsymbol{\alpha}_4)})\Al_{[1]}(\ft^{(2\bo_3,\boldsymbol{\alpha}_1+2\boldsymbol{\alpha}_2+\boldsymbol{\alpha}_3+\boldsymbol{\alpha}_4)})}  = \frac{1}{(\Al_{[2]}(\ft))^6}\,.
		\end{aligned}
\end{equation}

\noindent $\bullet$ For the representations $[2r,r]$, the highest weight $\bl = \bo_1+\bo_2$, so that
\begin{equation}
		\begin{aligned}
			&\KL(K_{[2r,r]}(q,A=q^7)) = \frac{1}{\Al_{[1]}(\ft^{(\bo_1+\bo_2,\boldsymbol{\alpha}_1)})\Al_{[1]}(\ft^{(\bo_1+\bo_2,\boldsymbol{\alpha}_2)})\Al_{[1]}(\ft^{(\bo_1+\bo_2,\boldsymbol{\alpha}_1+\boldsymbol{\alpha}_2)})\Al_{[1]}(\ft^{(\bo_1+\bo_2,\boldsymbol{\alpha}_2+\boldsymbol{\alpha}_3)})\Al_{[1]}(\ft^{(\bo_1+\bo_2,\boldsymbol{\alpha}_2+\boldsymbol{\alpha}_4)})} \times \\
			&\times \frac{1}{\Al_{[1]}(\ft^{(\bo_1+\bo_2,\boldsymbol{\alpha}_1+\boldsymbol{\alpha}_2+\boldsymbol{\alpha}_3)})\Al_{[1]}(\ft^{(\bo_1+\bo_2,\boldsymbol{\alpha}_1+\boldsymbol{\alpha}_2+\boldsymbol{\alpha}_4)})\Al_{[1]}(\ft^{(\bo_1+\bo_2,\boldsymbol{\alpha}_2+\boldsymbol{\alpha}_3+\boldsymbol{\alpha}_4)})\Al_{[1]}(\ft^{(\bo_1+\bo_2,\boldsymbol{\alpha}_1+\boldsymbol{\alpha}_2+\boldsymbol{\alpha}_3+\boldsymbol{\alpha}_4)})}\times \\
			&\times \frac{1}{\Al_{[1]}(\ft^{(\bo_1+\bo_2,\boldsymbol{\alpha}_1+2\boldsymbol{\alpha}_2+\boldsymbol{\alpha}_3+\boldsymbol{\alpha}_4)})}  = \frac{1}{(\Al_{[1]}(\ft))^5(\Al_{[2]}(\ft))^4\Al_{[3]}(\ft)}\,.
		\end{aligned}
\end{equation}

\noindent $\bullet$ For the representations $[2r,r,r]$, the highest weight $\bl = \bo_1+\bo_3+\bo_4$, so that
{\scriptsize\begin{equation}
	\begin{aligned}
		&\KL(K_{[2r,r,r]}(q,A=q^7)) = \frac{1}{\Al_{[1]}(\ft^{(\bo_1+\bo_3+\bo_4,\boldsymbol{\alpha}_1)})\Al_{[1]}(\ft^{(\bo_1+\bo_3+\bo_4,\boldsymbol{\alpha}_3)})\Al_{[1]}(\ft^{(\bo_1+\bo_3+\bo_4,\boldsymbol{\alpha}_4)})\Al_{[1]}(\ft^{(\bo_1+\bo_3+\bo_4,\boldsymbol{\alpha}_1+\boldsymbol{\alpha}_2)})\Al_{[1]}(\ft^{(\bo_1+\bo_3+\bo_4,\boldsymbol{\alpha}_2+\boldsymbol{\alpha}_3)})} \times \\
		&\times \frac{1}{\Al_{[1]}(\ft^{(\bo_1+\bo_3+\bo_4,\boldsymbol{\alpha}_2+\boldsymbol{\alpha}_4)})\Al_{[1]}(\ft^{(\bo_1+\bo_3+\bo_4,\boldsymbol{\alpha}_1+\boldsymbol{\alpha}_2+\boldsymbol{\alpha}_3)})\Al_{[1]}(\ft^{(\bo_1+\bo_3+\bo_4,\boldsymbol{\alpha}_1+\boldsymbol{\alpha}_2+\boldsymbol{\alpha}_4)})\Al_{[1]}(\ft^{(\bo_1+\bo_3+\bo_4,\boldsymbol{\alpha}_2+\boldsymbol{\alpha}_3+\boldsymbol{\alpha}_4)})}\times \\
		&\times \frac{1}{\Al_{[1]}(\ft^{(\bo_1+\bo_3+\bo_4,\boldsymbol{\alpha}_1+\boldsymbol{\alpha}_2+\boldsymbol{\alpha}_3+\boldsymbol{\alpha}_4)})\Al_{[1]}(\ft^{(\bo_1+\bo_3+\bo_4,\boldsymbol{\alpha}_1+2\boldsymbol{\alpha}_2+\boldsymbol{\alpha}_3+\boldsymbol{\alpha}_4)})}  = \frac{1}{(\Al_{[1]}(\ft))^6(\Al_{[2]}(\ft))^3(\Al_{[3]}(\ft))^2}\,.
	\end{aligned}
\end{equation}}

\noindent $\bullet$ For the representations $[3r,r]$, the highest weight $\bl = 2\bo_1+\bo_2$, so that
{\small\begin{equation}
	\begin{aligned}
		&\KL(K_{[3r,r]}(q,A=q^7)) = \frac{1}{\Al_{[1]}(\ft^{(2\bo_1+\bo_2,\boldsymbol{\alpha}_1)})\Al_{[1]}(\ft^{(2\bo_1+\bo_2,\boldsymbol{\alpha}_2)})\Al_{[1]}(\ft^{(2\bo_1+\bo_2,\boldsymbol{\alpha}_1+\boldsymbol{\alpha}_2)})\Al_{[1]}(\ft^{(2\bo_1+\bo_2,\boldsymbol{\alpha}_2+\boldsymbol{\alpha}_3)})\Al_{[1]}(\ft^{(2\bo_1+\bo_2,\boldsymbol{\alpha}_2+\boldsymbol{\alpha}_4)})} \times \\
		&\times \frac{1}{\Al_{[1]}(\ft^{(2\bo_1+\bo_2,\boldsymbol{\alpha}_1+\boldsymbol{\alpha}_2+\boldsymbol{\alpha}_3)})\Al_{[1]}(\ft^{(2\bo_1+\bo_2,\boldsymbol{\alpha}_1+\boldsymbol{\alpha}_2+\boldsymbol{\alpha}_4)})\Al_{[1]}(\ft^{(2\bo_1+\bo_2,\boldsymbol{\alpha}_2+\boldsymbol{\alpha}_3+\boldsymbol{\alpha}_4)})\Al_{[1]}(\ft^{(2\bo_1+\bo_2,\boldsymbol{\alpha}_1+\boldsymbol{\alpha}_2+\boldsymbol{\alpha}_3+\boldsymbol{\alpha}_4)})}\times \\
		&\times \frac{1}{\Al_{[1]}(\ft^{(2\bo_1+\bo_2,\boldsymbol{\alpha}_1+2\boldsymbol{\alpha}_2+\boldsymbol{\alpha}_3+\boldsymbol{\alpha}_4)})}  = \frac{1}{(\Al_{[1]}(\ft))^4\Al_{[2]}(\ft)(\Al_{[3]}(\ft))^4 \Al_{[4]}(\ft)}\,.
	\end{aligned}
\end{equation}}

\noindent $\bullet$ For the representations $[3r,2r]$, the highest weight $\bl = \bo_1+2\bo_2$, so that
{\small\begin{equation}
		\begin{aligned}
			&\KL(K_{[3r,2r]}(q,A=q^7)) = \frac{1}{\Al_{[1]}(\ft^{(\bo_1+2\bo_2,\boldsymbol{\alpha}_1)})\Al_{[1]}(\ft^{(\bo_1+2\bo_2,\boldsymbol{\alpha}_2)})\Al_{[1]}(\ft^{(\bo_1+2\bo_2,\boldsymbol{\alpha}_1+\boldsymbol{\alpha}_2)})\Al_{[1]}(\ft^{(\bo_1+2\bo_2,\boldsymbol{\alpha}_2+\boldsymbol{\alpha}_3)})\Al_{[1]}(\ft^{(\bo_1+2\bo_2,\boldsymbol{\alpha}_2+\boldsymbol{\alpha}_4)})} \times \\
			&\times \frac{1}{\Al_{[1]}(\ft^{(\bo_1+2\bo_2,\boldsymbol{\alpha}_1+\boldsymbol{\alpha}_2+\boldsymbol{\alpha}_3)})\Al_{[1]}(\ft^{(\bo_1+2\bo_2,\boldsymbol{\alpha}_1+\boldsymbol{\alpha}_2+\boldsymbol{\alpha}_4)})\Al_{[1]}(\ft^{(\bo_1+2\bo_2,\boldsymbol{\alpha}_2+\boldsymbol{\alpha}_3+\boldsymbol{\alpha}_4)})\Al_{[1]}(\ft^{(\bo_1+2\bo_2,\boldsymbol{\alpha}_1+\boldsymbol{\alpha}_2+\boldsymbol{\alpha}_3+\boldsymbol{\alpha}_4)})}\times \\
			&\times \frac{1}{\Al_{[1]}(\ft^{(\bo_1+2\bo_2,\boldsymbol{\alpha}_1+2\boldsymbol{\alpha}_2+\boldsymbol{\alpha}_3+\boldsymbol{\alpha}_4)})}  = \frac{1}{\Al_{[1]}(\ft)(\Al_{[2]}(\ft))^4(\Al_{[3]}(\ft))^4 \Al_{[5]}(\ft)}\,.
		\end{aligned}
\end{equation}}

\paragraph{Algebra $\mathfrak{so}_9$.} For the Lie algebra $\mathfrak{so}_9$, there are 4 positive simple roots $\boldsymbol{\alpha}_{1,2,3,4}$, and all the positive roots are $\boldsymbol{\alpha}_{1,2,3,4}$, $\boldsymbol{\alpha}_1 + \boldsymbol{\alpha}_2$, $\boldsymbol{\alpha}_2 + \boldsymbol{\alpha}_3$, $\boldsymbol{\alpha}_1 + \boldsymbol{\alpha}_2 + \boldsymbol{\alpha}_3$, $\boldsymbol{\alpha}_3 + 2\boldsymbol{\alpha}_4$, $\boldsymbol{\alpha}_2 + \boldsymbol{\alpha}_3 + 2\boldsymbol{\alpha}_4$, $\boldsymbol{\alpha}_1 + \boldsymbol{\alpha}_2 + \boldsymbol{\alpha}_3 + 2\boldsymbol{\alpha}_4$, $\boldsymbol{\alpha}_2 + 2 \boldsymbol{\alpha}_3 + 2\boldsymbol{\alpha}_4$, $\boldsymbol{\alpha}_1 + \boldsymbol{\alpha}_2 + 2 \boldsymbol{\alpha}_3 + 2\boldsymbol{\alpha}_4$, $\boldsymbol{\alpha}_1 + 2\boldsymbol{\alpha}_2 + 2 \boldsymbol{\alpha}_3 + 2\boldsymbol{\alpha}_4$, $\boldsymbol{\alpha}_3 + \boldsymbol{\alpha}_4$, $\boldsymbol{\alpha}_2 + \boldsymbol{\alpha}_3 + \boldsymbol{\alpha}_4$, $\boldsymbol{\alpha}_1 + \boldsymbol{\alpha}_2 + \boldsymbol{\alpha}_3 + \boldsymbol{\alpha}_4$. The finite-dimensional representations of $\mathfrak{so}_9$ are the representations of the highest weight $\bl = p_1\bo_1 + p_2 \bo_2  + p_3 \bo_3 + p_4 \bo_4$ with $p_{1,2,3,4}\in \mathbb{Z}_{\geq 0}$.

\medskip

\noindent $\bullet$ For the symmetric representations $[r]$, the highest weight $\bl = \bo_1$, so that
\begin{equation}
	\begin{aligned}
		\KL(K_{[r]}(q,A=q^8)) &= \frac{1}{\Al_{[1]}(\ft^{(\bo_1,\boldsymbol{\alpha}_1)})\Al_{[1]}(\ft^{(\bo_1,\boldsymbol{\alpha}_1+\boldsymbol{\alpha}_2)})\Al_{[1]}(\ft^{(\bo_1,\boldsymbol{\alpha}_1+\boldsymbol{\alpha}_2+\boldsymbol{\alpha}_3)})\Al_{[1]}(\ft^{(\bo_1,\boldsymbol{\alpha}_1+\boldsymbol{\alpha}_2+\boldsymbol{\alpha}_3 + 2\boldsymbol{\alpha}_4)})} \times \\
		&\times \frac{1}{\Al_{[1]}(\ft^{(\bo_1,\boldsymbol{\alpha}_1+\boldsymbol{\alpha}_2+2\boldsymbol{\alpha}_3+2\boldsymbol{\alpha}_4)})\Al_{[1]}(\ft^{(\bo_1,\boldsymbol{\alpha}_1+2\boldsymbol{\alpha}_2+2\boldsymbol{\alpha}_3+2\boldsymbol{\alpha}_4)})\Al_{[1]}(\ft^{(\bo_1,\boldsymbol{\alpha}_1+\boldsymbol{\alpha}_2+\boldsymbol{\alpha}_3+\boldsymbol{\alpha}_4)})} = \frac{1}{(\Al_{[1]}(\ft))^7}\,.
	\end{aligned}
\end{equation}

\noindent $\bullet$ For the representations $[r^2]$, the highest weight $\bl = \bo_2$, so that
{\scriptsize \begin{equation}
	\begin{aligned}
		&\KL(K_{[r^2]}(q,A=q^8)) = \frac{1}{\Al_{[1]}(\ft^{(\bo_2,\boldsymbol{\alpha}_2)})\Al_{[1]}(\ft^{(\bo_2,\boldsymbol{\alpha}_1+\boldsymbol{\alpha}_2)})\Al_{[1]}(\ft^{(\bo_2,\boldsymbol{\alpha}_2+\boldsymbol{\alpha}_3)})\Al_{[1]}(\ft^{(\bo_2,\boldsymbol{\alpha}_1+\boldsymbol{\alpha}_2+\boldsymbol{\alpha}_3)})\Al_{[1]}(\ft^{(\bo_2,\boldsymbol{\alpha}_2+\boldsymbol{\alpha}_3+2\boldsymbol{\alpha}_4)})\Al_{[1]}(\ft^{(\bo_2,\boldsymbol{\alpha}_1+\boldsymbol{\alpha}_2+\boldsymbol{\alpha}_3 + 2\boldsymbol{\alpha}_4)})} \times \\
		&\times \frac{1}{\Al_{[1]}(\ft^{(\bo_2,\boldsymbol{\alpha}_2+2\boldsymbol{\alpha}_3+2\boldsymbol{\alpha}_4)})\Al_{[1]}(\ft^{(\bo_2,\boldsymbol{\alpha}_1+\boldsymbol{\alpha}_2+2\boldsymbol{\alpha}_3+2\boldsymbol{\alpha}_4)})\Al_{[1]}(\ft^{(\bo_2,\boldsymbol{\alpha}_1+2\boldsymbol{\alpha}_2+2\boldsymbol{\alpha}_3+2\boldsymbol{\alpha}_4)})\Al_{[1]}(\ft^{(\bo_2,\boldsymbol{\alpha}_2+\boldsymbol{\alpha}_3+\boldsymbol{\alpha}_4)})\Al_{[1]}(\ft^{(\bo_2,\boldsymbol{\alpha}_1+\boldsymbol{\alpha}_2+\boldsymbol{\alpha}_3+\boldsymbol{\alpha}_4)})} = \\
		&= \frac{1}{(\Al_{[1]}(\ft))^{10}\Al_{[2]}(\ft)}\,.
	\end{aligned}
\end{equation}}

\noindent $\bullet$ For the representations $[r^3]$, the highest weight $\bl = \bo_3$, so that
{\tiny \begin{equation}
		\begin{aligned}
			&\KL(K_{[r^3]}(q,A=q^8)) = \frac{1}{\Al_{[1]}(\ft^{(\bo_3,\boldsymbol{\alpha}_3)})\Al_{[1]}(\ft^{(\bo_3,\boldsymbol{\alpha}_2+\boldsymbol{\alpha}_3)})\Al_{[1]}(\ft^{(\bo_3,\boldsymbol{\alpha}_1+\boldsymbol{\alpha}_2+\boldsymbol{\alpha}_3)})\Al_{[1]}(\ft^{(\bo_3,\boldsymbol{\alpha}_3+2\boldsymbol{\alpha}_4)})\Al_{[1]}(\ft^{(\bo_3,\boldsymbol{\alpha}_2+\boldsymbol{\alpha}_3+2\boldsymbol{\alpha}_4)})\Al_{[1]}(\ft^{(\bo_3,\boldsymbol{\alpha}_1+\boldsymbol{\alpha}_2+\boldsymbol{\alpha}_3 + 2\boldsymbol{\alpha}_4)})} \times \\
			&\times \frac{1}{\Al_{[1]}(\ft^{(\bo_3,\boldsymbol{\alpha}_2+2\boldsymbol{\alpha}_3+2\boldsymbol{\alpha}_4)})\Al_{[1]}(\ft^{(\bo_3,\boldsymbol{\alpha}_1+\boldsymbol{\alpha}_2+2\boldsymbol{\alpha}_3+2\boldsymbol{\alpha}_4)})\Al_{[1]}(\ft^{(\bo_3,\boldsymbol{\alpha}_1+2\boldsymbol{\alpha}_2+2\boldsymbol{\alpha}_3+2\boldsymbol{\alpha}_4)})\Al_{[1]}(\ft^{(\bo_3,\boldsymbol{\alpha}_3+\boldsymbol{\alpha}_4)})\Al_{[1]}(\ft^{(\bo_3,\boldsymbol{\alpha}_2+\boldsymbol{\alpha}_3+\boldsymbol{\alpha}_4)})\Al_{[1]}(\ft^{(\bo_3,\boldsymbol{\alpha}_1+\boldsymbol{\alpha}_2+\boldsymbol{\alpha}_3+\boldsymbol{\alpha}_4)})} = \\
			&= \frac{1}{(\Al_{[1]}(\ft))^{9}(\Al_{[2]}(\ft))^3}\,.
		\end{aligned}
\end{equation}}

\noindent $\bullet$ For the representations $[r^4]$, the vector $\bl = 2\bo_4$, so that
{\footnotesize \begin{equation}
		\begin{aligned}
			&\KL(K_{[r^4]}(q,A=q^8)) = \frac{1}{\Al_{[1]}(\ft^{(2\bo_4,\boldsymbol{\alpha}_4)})\Al_{[1]}(\ft^{(2\bo_4,\boldsymbol{\alpha}_3+2\boldsymbol{\alpha}_4)})\Al_{[1]}(\ft^{(2\bo_4,\boldsymbol{\alpha}_2+\boldsymbol{\alpha}_3+2\boldsymbol{\alpha}_4)})\Al_{[1]}(\ft^{(2\bo_4,\boldsymbol{\alpha}_1+\boldsymbol{\alpha}_2+\boldsymbol{\alpha}_3 + 2\boldsymbol{\alpha}_4)})\Al_{[1]}(\ft^{(2\bo_4,\boldsymbol{\alpha}_2+2\boldsymbol{\alpha}_3+2\boldsymbol{\alpha}_4)})} \times \\
			&\times \frac{1}{\Al_{[1]}(\ft^{(2\bo_4,\boldsymbol{\alpha}_1+\boldsymbol{\alpha}_2+2\boldsymbol{\alpha}_3+2\boldsymbol{\alpha}_4)})\Al_{[1]}(\ft^{(2\bo_4,\boldsymbol{\alpha}_1+2\boldsymbol{\alpha}_2+2\boldsymbol{\alpha}_3+2\boldsymbol{\alpha}_4)})\Al_{[1]}(\ft^{(2\bo_4,\boldsymbol{\alpha}_3+\boldsymbol{\alpha}_4)})\Al_{[1]}(\ft^{(2\bo_4,\boldsymbol{\alpha}_2+\boldsymbol{\alpha}_3+\boldsymbol{\alpha}_4)})\Al_{[1]}(\ft^{(2\bo_4,\boldsymbol{\alpha}_1+\boldsymbol{\alpha}_2+\boldsymbol{\alpha}_3+\boldsymbol{\alpha}_4)})} = \\
			&= \frac{1}{(\Al_{[1]}(\ft))^{4}(\Al_{[2]}(\ft))^6}\,.
		\end{aligned}
\end{equation}}

\noindent $\bullet$ For the representations $[2r,r]$, the highest weight $\bl = \bo_1+\bo_2$, so that
{\scriptsize \begin{equation}
		\begin{aligned}
			&\KL(K_{[2r,r]}(q,A=q^8)) = \frac{1}{\Al_{[1]}(\ft^{(\bo_1+\bo_2,\boldsymbol{\alpha}_1)})\Al_{[1]}(\ft^{(\bo_1+\bo_2,\boldsymbol{\alpha}_2)})\Al_{[1]}(\ft^{(\bo_1+\bo_2,\boldsymbol{\alpha}_1+\boldsymbol{\alpha}_2)})\Al_{[1]}(\ft^{(\bo_1+\bo_2,\boldsymbol{\alpha}_2+\boldsymbol{\alpha}_3)})\Al_{[1]}(\ft^{(\bo_1+\bo_2,\boldsymbol{\alpha}_1+\boldsymbol{\alpha}_2+\boldsymbol{\alpha}_3)})} \times \\
			&\times \frac{1}{\Al_{[1]}(\ft^{(\bo_1+\bo_2,\boldsymbol{\alpha}_2+\boldsymbol{\alpha}_3+2\boldsymbol{\alpha}_4)})\Al_{[1]}(\ft^{(\bo_1+\bo_2,\boldsymbol{\alpha}_1+\boldsymbol{\alpha}_2+\boldsymbol{\alpha}_3 + 2\boldsymbol{\alpha}_4)})\Al_{[1]}(\ft^{(\bo_1+\bo_2,\boldsymbol{\alpha}_2+2\boldsymbol{\alpha}_3+2\boldsymbol{\alpha}_4)})\Al_{[1]}(\ft^{(\bo_1+\bo_2,\boldsymbol{\alpha}_1+\boldsymbol{\alpha}_2+2\boldsymbol{\alpha}_3+2\boldsymbol{\alpha}_4)})} \times \\
			&\times \frac{1}{\Al_{[1]}(\ft^{(\bo_1+\bo_2,\boldsymbol{\alpha}_1+2\boldsymbol{\alpha}_2+2\boldsymbol{\alpha}_3+2\boldsymbol{\alpha}_4)})\Al_{[1]}(\ft^{(\bo_1+\bo_2,\boldsymbol{\alpha}_2+\boldsymbol{\alpha}_3+\boldsymbol{\alpha}_4)})\Al_{[1]}(\ft^{(\bo_1+\bo_2,\boldsymbol{\alpha}_1+\boldsymbol{\alpha}_2+\boldsymbol{\alpha}_3+\boldsymbol{\alpha}_4)})} = \frac{1}{(\Al_{[1]}(\ft))^{6}(\Al_{[2]}(\ft))^5\Al_{[3]}(\ft)}\,.
		\end{aligned}
\end{equation}}

\noindent $\bullet$ For the representations $[2r,r,r]$, the highest weight $\bl = \bo_1+\bo_3$, so that
{\scriptsize \begin{equation}
		\begin{aligned}
			&\KL(K_{[2r,r,r]}(q,A=q^8)) = \frac{1}{\Al_{[1]}(\ft^{(\bo_1+\bo_3,\boldsymbol{\alpha}_1)})\Al_{[1]}(\ft^{(\bo_1+\bo_3,\boldsymbol{\alpha}_3)})\Al_{[1]}(\ft^{(\bo_1+\bo_3,\boldsymbol{\alpha}_1+\boldsymbol{\alpha}_2)})\Al_{[1]}(\ft^{(\bo_1+\bo_3,\boldsymbol{\alpha}_2+\boldsymbol{\alpha}_3)})\Al_{[1]}(\ft^{(\bo_1+\bo_3,\boldsymbol{\alpha}_1+\boldsymbol{\alpha}_2+\boldsymbol{\alpha}_3)})} \times \\
			&\times \frac{1}{\Al_{[1]}(\ft^{(\bo_1+\bo_3,\boldsymbol{\alpha}_3+2\boldsymbol{\alpha}_4)})\Al_{[1]}(\ft^{(\bo_1+\bo_3,\boldsymbol{\alpha}_2+\boldsymbol{\alpha}_3+2\boldsymbol{\alpha}_4)})\Al_{[1]}(\ft^{(\bo_1+\bo_3,\boldsymbol{\alpha}_1+\boldsymbol{\alpha}_2+\boldsymbol{\alpha}_3 + 2\boldsymbol{\alpha}_4)})\Al_{[1]}(\ft^{(\bo_1+\bo_3,\boldsymbol{\alpha}_2+2\boldsymbol{\alpha}_3+2\boldsymbol{\alpha}_4)})\Al_{[1]}(\ft^{(\bo_1+\bo_3,\boldsymbol{\alpha}_1+\boldsymbol{\alpha}_2+2\boldsymbol{\alpha}_3+2\boldsymbol{\alpha}_4)})} \times \\
			&\times \frac{1}{\Al_{[1]}(\ft^{(\bo_1+\bo_3,\boldsymbol{\alpha}_1+2\boldsymbol{\alpha}_2+2\boldsymbol{\alpha}_3+2\boldsymbol{\alpha}_4)})\Al_{[1]}(\ft^{(\bo_1+\bo_3,\boldsymbol{\alpha}_3+\boldsymbol{\alpha}_4)})\Al_{[1]}(\ft^{(\bo_1+\bo_3,\boldsymbol{\alpha}_2+\boldsymbol{\alpha}_3+\boldsymbol{\alpha}_4)})\Al_{[1]}(\ft^{(\bo_1+\bo_3,\boldsymbol{\alpha}_1+\boldsymbol{\alpha}_2+\boldsymbol{\alpha}_3+\boldsymbol{\alpha}_4)})} = \frac{1}{(\Al_{[1]}(\ft))^{8}(\Al_{[2]}(\ft))^4(\Al_{[3]}(\ft))^2}\,.
		\end{aligned}
\end{equation}}

\noindent $\bullet$ For the representations $[3r,r]$, the highest weight $\bl = 2\bo_1+\bo_2$, so that
{\scriptsize \begin{equation}
		\begin{aligned}
			&\KL(K_{[3r,r]}(q,A=q^8)) = \frac{1}{\Al_{[1]}(\ft^{(2\bo_1+\bo_2,\boldsymbol{\alpha}_1)})\Al_{[1]}(\ft^{(2\bo_1+\bo_2,\boldsymbol{\alpha}_2)})\Al_{[1]}(\ft^{(2\bo_1+\bo_2,\boldsymbol{\alpha}_1+\boldsymbol{\alpha}_2)})\Al_{[1]}(\ft^{(2\bo_1+\bo_2,\boldsymbol{\alpha}_2+\boldsymbol{\alpha}_3)})\Al_{[1]}(\ft^{(2\bo_1+\bo_2,\boldsymbol{\alpha}_1+\boldsymbol{\alpha}_2+\boldsymbol{\alpha}_3)})} \times \\
			&\times \frac{1}{\Al_{[1]}(\ft^{(2\bo_1+\bo_2,\boldsymbol{\alpha}_2+\boldsymbol{\alpha}_3+2\boldsymbol{\alpha}_4)})\Al_{[1]}(\ft^{(2\bo_1+\bo_2,\boldsymbol{\alpha}_1+\boldsymbol{\alpha}_2+\boldsymbol{\alpha}_3 + 2\boldsymbol{\alpha}_4)})\Al_{[1]}(\ft^{(2\bo_1+\bo_2,\boldsymbol{\alpha}_2+2\boldsymbol{\alpha}_3+2\boldsymbol{\alpha}_4)})\Al_{[1]}(\ft^{(2\bo_1+\bo_2,\boldsymbol{\alpha}_1+\boldsymbol{\alpha}_2+2\boldsymbol{\alpha}_3+2\boldsymbol{\alpha}_4)})} \times \\
			&\times \frac{1}{\Al_{[1]}(\ft^{(2\bo_1+\bo_2,\boldsymbol{\alpha}_1+2\boldsymbol{\alpha}_2+2\boldsymbol{\alpha}_3+2\boldsymbol{\alpha}_4)})\Al_{[1]}(\ft^{(2\bo_1+\bo_2,\boldsymbol{\alpha}_2+\boldsymbol{\alpha}_3+\boldsymbol{\alpha}_4)})\Al_{[1]}(\ft^{(2\bo_1+\bo_2,\boldsymbol{\alpha}_1+\boldsymbol{\alpha}_2+\boldsymbol{\alpha}_3+\boldsymbol{\alpha}_4)})} = \frac{1}{(\Al_{[1]}(\ft))^{5}\Al_{[2]}(\ft)(\Al_{[3]}(\ft))^5\Al_{[4]}(\ft)}\,.
		\end{aligned}
\end{equation}}

\noindent $\bullet$ For the representations $[3r,2r]$, the highest weight $\bl = \bo_1+2\bo_2$, so that
{\scriptsize \begin{equation}\label{so-last}
		\begin{aligned}
			&\KL(K_{[3r,2r]}(q,A=q^8)) = \frac{1}{\Al_{[1]}(\ft^{(\bo_1+2\bo_2,\boldsymbol{\alpha}_1)})\Al_{[1]}(\ft^{(\bo_1+2\bo_2,\boldsymbol{\alpha}_2)})\Al_{[1]}(\ft^{(\bo_1+2\bo_2,\boldsymbol{\alpha}_1+\boldsymbol{\alpha}_2)})\Al_{[1]}(\ft^{(\bo_1+2\bo_2,\boldsymbol{\alpha}_2+\boldsymbol{\alpha}_3)})\Al_{[1]}(\ft^{(\bo_1+2\bo_2,\boldsymbol{\alpha}_1+\boldsymbol{\alpha}_2+\boldsymbol{\alpha}_3)})} \times \\
			&\times \frac{1}{\Al_{[1]}(\ft^{(\bo_1+2\bo_2,\boldsymbol{\alpha}_2+\boldsymbol{\alpha}_3+2\boldsymbol{\alpha}_4)})\Al_{[1]}(\ft^{(\bo_1+2\bo_2,\boldsymbol{\alpha}_1+\boldsymbol{\alpha}_2+\boldsymbol{\alpha}_3 + 2\boldsymbol{\alpha}_4)})\Al_{[1]}(\ft^{(\bo_1+2\bo_2,\boldsymbol{\alpha}_2+2\boldsymbol{\alpha}_3+2\boldsymbol{\alpha}_4)})\Al_{[1]}(\ft^{(\bo_1+2\bo_2,\boldsymbol{\alpha}_1+\boldsymbol{\alpha}_2+2\boldsymbol{\alpha}_3+2\boldsymbol{\alpha}_4)})} \times \\
			&\times \frac{1}{\Al_{[1]}(\ft^{(\bo_1+2\bo_2,\boldsymbol{\alpha}_1+2\boldsymbol{\alpha}_2+2\boldsymbol{\alpha}_3+2\boldsymbol{\alpha}_4)})\Al_{[1]}(\ft^{(\bo_1+2\bo_2,\boldsymbol{\alpha}_2+\boldsymbol{\alpha}_3+\boldsymbol{\alpha}_4)})\Al_{[1]}(\ft^{(\bo_1+2\bo_2,\boldsymbol{\alpha}_1+\boldsymbol{\alpha}_2+\boldsymbol{\alpha}_3+\boldsymbol{\alpha}_4)})} = \frac{1}{\Al_{[1]}(\ft)(\Al_{[2]}(\ft))^{5}(\Al_{[3]}(\ft))^5\Al_{[5]}(\ft)}\,.
		\end{aligned}
\end{equation}}

\paragraph{Algebras $\mathfrak{so}_N$.} In general, we guess

\begin{equation}\label{so-gen-first}
	\KL(K_{[r]}(q,A=q^{N-1}))  = \frac{1}{(\Al_{[1]}(\ft))^{N-2}}\,,
\end{equation}
\begin{equation}
	\KL(K_{[r^2]}(q,A=q^{N-1}))  = \frac{1}{(\Al_{[1]}(\ft))^{2(N-4)}\Al_{[2]}(\ft)}\,,
\end{equation}
\begin{equation}
	\KL(K_{[r^3]}(q,A=q^{N-1}))  = \frac{1}{(\Al_{[1]}(\ft))^{3(N-6)}(\Al_{[2]}(\ft))^3}\,,
\end{equation}
\begin{equation}
	\KL(K_{[r^4]}(q,A=q^{N-1}))  = \frac{1}{(\Al_{[1]}(\ft))^{4(N-8)}(\Al_{[2]}(\ft))^6}\,,
\end{equation}
\begin{equation}
	\KL(K_{[r^s]}(q,A=q^{N-1}))  = \frac{1}{(\Al_{[1]}(\ft))^{s(N-2s)}(\Al_{[2]}(\ft))^{s(s-1)/2}}\,, \quad 2s \leq N\,,
\end{equation}
\begin{equation}
	\KL(K_{[2r,r]}(q,A=q^{N-1}))  = \frac{1}{(\Al_{[1]}(\ft))^{N-3}(\Al_{[2]}(\ft))^{N-4}\Al_{[3]}(\ft)}\,,
\end{equation}
\begin{equation}
	\KL(K_{[2r,r,r]}(q,A=q^{N-1}))  = \frac{1}{(\Al_{[1]}(\ft))^{2(N-5)}(\Al_{[2]}(\ft))^{N-5}(\Al_{[3]}(\ft))^2}\,,
\end{equation}
\begin{equation}
	\KL(K_{[3r,r]}(q,A=q^{N-1}))  = \frac{1}{(\Al_{[1]}(\ft))^{N-4}\Al_{[2]}(\ft)(\Al_{[3]}(\ft))^{N-4}\Al_{[4]}(\ft)}\,,
\end{equation}
\begin{equation}\label{so-gen-last}
	\KL(K_{[3r,2r]}(q,A=q^{N-1})  = \frac{1}{\Al_{[1]}(\ft)(\Al_{[2]}(\ft))^{N-4}(\Al_{[3]}(\ft))^{N-4}\Al_{[5]}(\ft)})\,.
\end{equation}
Note that all these formulas are independent of the parity of $N$ although series $B_n$ and $D_n$ and their roots and highest weights are different. We also emphasize that despite the fact that highest weights differ for different Lie algebras, there still exist generic formulas with the same enumeration of Young diagrams --- the series with the Young diagrams $[2r,r]$, $[r^s]$ etc.

\subsection{Algebras $\sp_N$}

First, we need to calculate quantum knot invariants being polynomials in $q$ and $A = q^{2n+1}$ variables for the $\sp_{2n}$ Lie algebra. To do so, we utilize the duality between $\so_N$ and $\sp_N$ quantum knot invariants:
\begin{equation}\label{so-sp-duality}
	K_{R}^\CK(A = -q^{N+1},q) = P_{\sp,R}^\CK(A=q^{N+1},q)
\end{equation}
Thus, we compute the symplectic knot invariants from the Kauffman polynomials. 

Note that in this case of $C_n$ series, we normalize $(\ba_j,\ba_j)=2$ for $j=1,\dots,n-1$ and $(\ba_n,\ba_n)=4$, so that $(\bo_i,\ba_j)=\delta_{ij}$ for $j=1,\dots,n-1$, and $(\bo_i,\ba_n)=2\delta_{in}$.

\paragraph{Algebra $\mathfrak{sp}_4$.} For the Lie algebra $\mathfrak{sp}_4 \cong \so_5$, there are 2 positive simple roots $\boldsymbol{\alpha}_{1,2}$, and all the positive roots are $\boldsymbol{\alpha}_1$, $\boldsymbol{\alpha}_2$, $\boldsymbol{\alpha}_1 + \boldsymbol{\alpha}_2$, $2\boldsymbol{\alpha}_1 + \boldsymbol{\alpha}_2$. The finite-dimensional representations of $\mathfrak{sp}_4$ are the representations of the highest weight $\bl = p_1\bo_1 + p_2 \bo_2$ with $p_{1,2}\in \mathbb{Z}_{\geq 0}$.

\medskip

\noindent $\bullet$ For the symmetric representations $[r]$, the highest weight $\bl = \bo_1$, so that
\begin{equation}\label{sp-first}
	\KL(P_{\sp,[r]}(q,A=q^5)) = \frac{1}{\Al(\ft^{(\bo_1,\boldsymbol{\alpha}_1)})\Al(\ft^{(\bo_1,\boldsymbol{\alpha}_1+\boldsymbol{\alpha}_2)})\Al(\ft^{(\bo_1,2\boldsymbol{\alpha}_1+\boldsymbol{\alpha}_2)})} = \frac{1}{\Al_{[1]}(\ft)^2 \Al_{[2]}(\ft)}\,.
\end{equation}

\noindent $\bullet$ For the quadratic representations $[r^2]$, the vector $\bl = \bo_2$, so that
\begin{equation}
	\KL(P_{\sp,[r^2]}(q,A=q^5)) = \frac{1}{\Al(\ft^{(\bo_2,\boldsymbol{\alpha}_2)})\Al(\ft^{(\bo_2,\boldsymbol{\alpha}_1+\boldsymbol{\alpha}_2)})\Al(\ft^{(\bo_2,2\boldsymbol{\alpha}_1+\boldsymbol{\alpha}_2)})} = \frac{1}{\Al_{[2]}(\ft)^3}\,.
\end{equation}

\noindent $\bullet$ For the representations $[2r,r]$, the vector $\bl = \bo_1 + \bo_2$, so that
{\small \begin{equation}
	\KL(P_{\sp,[2r,r]}(q,A=q^5)) = \frac{1}{\Al(\ft^{(\bo_1 +\bo_2,\boldsymbol{\alpha}_1)})\Al(\ft^{(\bo_1 +\bo_2,\boldsymbol{\alpha}_2)})\Al(\ft^{(\bo_1 +\bo_2,\boldsymbol{\alpha}_1+\boldsymbol{\alpha}_2)})\Al(\ft^{(\bo_1 +\bo_2,2\boldsymbol{\alpha}_1+\boldsymbol{\alpha}_2)})} = \frac{1}{\Al_{[1]}(\ft)\Al_{[2]}(\ft)\Al_{[3]}(\ft)\Al_{[4]}(\ft)}\,.
\end{equation}}

\noindent $\bullet$ For the representations $[3r,r]$, the vector $\bl = 2\bo_1 + \bo_2$, so that
{\small \begin{equation}
		\KL(P_{\sp,[3r,r]}(q,A=q^5)) = \frac{1}{\Al(\ft^{(2\bo_1 +\bo_2,\boldsymbol{\alpha}_1)})\Al(\ft^{(2\bo_1 +\bo_2,\boldsymbol{\alpha}_2)})\Al(\ft^{(2\bo_1 +\bo_2,\boldsymbol{\alpha}_1+\boldsymbol{\alpha}_2)})\Al(\ft^{(2\bo_1 +\bo_2,2\boldsymbol{\alpha}_1+\boldsymbol{\alpha}_2)})} = \frac{1}{\Al_{[2]}(\ft)^2\Al_{[4]}(\ft)\Al_{[6]}(\ft)}\,.
\end{equation}}

\noindent $\bullet$ For the representations $[3r,2r]$, the vector $\bl = \bo_1 + 2\bo_2$, so that
{\small \begin{equation}
		\KL(P_{\sp,[3r,r]}(q,A=q^5)) = \frac{1}{\Al(\ft^{(\bo_1 + 2\bo_2,\boldsymbol{\alpha}_1)})\Al(\ft^{(\bo_1 +2\bo_2,\boldsymbol{\alpha}_2)})\Al(\ft^{(\bo_1 +2\bo_2,\boldsymbol{\alpha}_1+\boldsymbol{\alpha}_2)})\Al(\ft^{(\bo_1 +2\bo_2,2\boldsymbol{\alpha}_1+\boldsymbol{\alpha}_2)})} = \frac{1}{\Al_{[1]}(\ft)\Al_{[4]}(\ft)\Al_{[5]}(\ft)\Al_{[6]}(\ft)}\,.
\end{equation}}

\paragraph{Algebra $\mathfrak{sp}_6$.} For the Lie algebra $\mathfrak{sp}_6$, there are 3 positive simple roots $\boldsymbol{\alpha}_{1,2,3}$, and all the positive roots are $\boldsymbol{\alpha}_{1,2,3}$, $\boldsymbol{\alpha}_1 + \boldsymbol{\alpha}_2$, $\boldsymbol{\alpha}_2 + \boldsymbol{\alpha}_3$, $\boldsymbol{\alpha}_1 + \boldsymbol{\alpha}_2 + \boldsymbol{\alpha}_3$, $2\boldsymbol{\alpha}_2 + \boldsymbol{\alpha}_3$, $\boldsymbol{\alpha}_1 + 2\boldsymbol{\alpha}_2 + \boldsymbol{\alpha}_3$, $2\boldsymbol{\alpha}_1 + 2\boldsymbol{\alpha}_2 + \boldsymbol{\alpha}_3$. The finite-dimensional representations of $\mathfrak{sp}_6$ are the representations of the highest weight $\bl = p_1\bo_1 + p_2 \bo_2 + p_3 \bo_3$ with $p_{1,2,3}\in \mathbb{Z}_{\geq 0}$.

\medskip

\noindent $\bullet$ For the symmetric representations $[r]$, the highest weight $\bl = \bo_1$, so that
{\small \begin{equation}
	\KL(P_{\sp,[r]}(q,A=q^7)) = \frac{1}{\Al(\ft^{(\bo_1,\boldsymbol{\alpha}_1)})\Al(\ft^{(\bo_1,\boldsymbol{\alpha}_1+\boldsymbol{\alpha}_2)})\Al(\ft^{(\bo_1,\boldsymbol{\alpha}_1+\boldsymbol{\alpha}_2+\boldsymbol{\alpha}_3)})\Al(\ft^{(\bo_1,\boldsymbol{\alpha}_1+2\boldsymbol{\alpha}_2+\boldsymbol{\alpha}_3)})\Al(\ft^{(\bo_1,2\boldsymbol{\alpha}_1+2\boldsymbol{\alpha}_2+\boldsymbol{\alpha}_3)})} = \frac{1}{\Al_{[1]}(\ft)^4 \Al_{[2]}(\ft)}\,.
\end{equation}}

\noindent $\bullet$ For the quadratic representations $[r^2]$, the highest weight $\bl = \bo_2$, so that
{\scriptsize \begin{equation}
\begin{aligned}
		\KL(P_{\sp,[r^2]}(q,A=q^7)) &= \frac{1}{\Al(\ft^{(\bo_2,\boldsymbol{\alpha}_2)})\Al(\ft^{(\bo_2,\boldsymbol{\alpha}_1+\boldsymbol{\alpha}_2)})\Al(\ft^{(\bo_2,\boldsymbol{\alpha}_2+\boldsymbol{\alpha}_3)})\Al(\ft^{(\bo_2,\boldsymbol{\alpha}_1+\boldsymbol{\alpha}_2+\boldsymbol{\alpha}_3)})\Al(\ft^{(\bo_2,2\boldsymbol{\alpha}_2+\boldsymbol{\alpha}_3)})\Al(\ft^{(\bo_2,\boldsymbol{\alpha}_1+2\boldsymbol{\alpha}_2+\boldsymbol{\alpha}_3)})\Al(\ft^{(\bo_2,2\boldsymbol{\alpha}_1+2\boldsymbol{\alpha}_2+\boldsymbol{\alpha}_3)})} \\
		&= \frac{1}{\Al_{[1]}(\ft)^4 \Al_{[2]}(\ft)^3}\,.
\end{aligned}
\end{equation}}

\noindent $\bullet$ For the quadratic representations $[r^3]$, the vector $\bl = \bo_3$, so that
{\scriptsize \begin{equation}
		\begin{aligned}
			\KL(P_{\sp,[r^3]}(q,A=q^7)) &= \frac{1}{\Al(\ft^{(\bo_3,\boldsymbol{\alpha}_3)})\Al(\ft^{(\bo_3,\boldsymbol{\alpha}_2+\boldsymbol{\alpha}_3)})\Al(\ft^{(\bo_3,\boldsymbol{\alpha}_1+\boldsymbol{\alpha}_2+\boldsymbol{\alpha}_3)})\Al(\ft^{(\bo_3,2\boldsymbol{\alpha}_2+\boldsymbol{\alpha}_3)})\Al(\ft^{(\bo_3,\boldsymbol{\alpha}_1+2\boldsymbol{\alpha}_2+\boldsymbol{\alpha}_3)})\Al(\ft^{(\bo_3,2\boldsymbol{\alpha}_1+2\boldsymbol{\alpha}_2+\boldsymbol{\alpha}_3)})} = \frac{1}{\Al_{[2]}(\ft)^6}\,.
		\end{aligned}
\end{equation}}

\noindent $\bullet$ For the representations $[2r,r]$, the highest weight $\bl = \bo_1+\bo_2$, so that
{\scriptsize \begin{equation}
		\begin{aligned}
			\KL(P_{\sp,[2r,r]}(q,A=q^7)) &= \frac{1}{\Al(\ft^{(\bo_1+\bo_2,\boldsymbol{\alpha}_1)})\Al(\ft^{(\bo_1+\bo_2,\boldsymbol{\alpha}_2)})\Al(\ft^{(\bo_1+\bo_2,\boldsymbol{\alpha}_1+\boldsymbol{\alpha}_2)})\Al(\ft^{(\bo_1+\bo_2,\boldsymbol{\alpha}_2+\boldsymbol{\alpha}_3)})\Al(\ft^{(\bo_1+\bo_2,\boldsymbol{\alpha}_1+\boldsymbol{\alpha}_2+\boldsymbol{\alpha}_3)})\Al(\ft^{(\bo_1+\bo_2,2\boldsymbol{\alpha}_2+\boldsymbol{\alpha}_3)})} \times \\
			&\times \frac{1}{\Al(\ft^{(\bo_1+\bo_2,\boldsymbol{\alpha}_1+2\boldsymbol{\alpha}_2+\boldsymbol{\alpha}_3)})\Al(\ft^{(\bo_1+\bo_2,2\boldsymbol{\alpha}_1+2\boldsymbol{\alpha}_2+\boldsymbol{\alpha}_3)})} = \frac{1}{\Al_{[1]}(\ft)^3 \Al_{[2]}(\ft)^3 \Al_{[3]}(\ft) \Al_{[4]}(\ft)}\,.
		\end{aligned}
\end{equation}}

\noindent $\bullet$ For the representations $[3r,r]$, the highest weight $\bl = 2\bo_1+\bo_2$, so that
{\scriptsize \begin{equation}
		\begin{aligned}
			\KL(P_{\sp,[3r,r]}(q,A=q^7)) &= \frac{1}{\Al(\ft^{(2\bo_1+\bo_2,\boldsymbol{\alpha}_1)})\Al(\ft^{(2\bo_1+\bo_2,\boldsymbol{\alpha}_2)})\Al(\ft^{(2\bo_1+\bo_2,\boldsymbol{\alpha}_1+\boldsymbol{\alpha}_2)})\Al(\ft^{(2\bo_1+\bo_2,\boldsymbol{\alpha}_2+\boldsymbol{\alpha}_3)})\Al(\ft^{(2\bo_1+\bo_2,\boldsymbol{\alpha}_1+\boldsymbol{\alpha}_2+\boldsymbol{\alpha}_3)})\Al(\ft^{(2\bo_1+\bo_2,2\boldsymbol{\alpha}_2+\boldsymbol{\alpha}_3)})} \times \\
			&\times \frac{1}{\Al(\ft^{(2\bo_1+\bo_2,\boldsymbol{\alpha}_1+2\boldsymbol{\alpha}_2+\boldsymbol{\alpha}_3)})\Al(\ft^{(2\bo_1+\bo_2,2\boldsymbol{\alpha}_1+2\boldsymbol{\alpha}_2+\boldsymbol{\alpha}_3)})} = \frac{1}{\Al_{[1]}(\ft)^2 \Al_{[2]}(\ft)^2 \Al_{[3]}(\ft)^2 \Al_{[4]}(\ft) \Al_{[6]}(\ft)}\,.
		\end{aligned}
\end{equation}}

\noindent $\bullet$ For the representations $[3r,2r]$, the highest weight $\bl = \bo_1+2\bo_2$, so that
{\scriptsize \begin{equation}
		\begin{aligned}
			\KL(P_{\sp,[3r,2r]}(q,A=q^7)) &= \frac{1}{\Al(\ft^{(\bo_1+2\bo_2,\boldsymbol{\alpha}_1)})\Al(\ft^{(\bo_1+2\bo_2,\boldsymbol{\alpha}_2)})\Al(\ft^{(\bo_1+2\bo_2,\boldsymbol{\alpha}_1+\boldsymbol{\alpha}_2)})\Al(\ft^{(\bo_1+2\bo_2,\boldsymbol{\alpha}_2+\boldsymbol{\alpha}_3)})\Al(\ft^{(\bo_1+2\bo_2,\boldsymbol{\alpha}_1+\boldsymbol{\alpha}_2+\boldsymbol{\alpha}_3)})\Al(\ft^{(\bo_1+2\bo_2,2\boldsymbol{\alpha}_2+\boldsymbol{\alpha}_3)})} \times \\
			&\times \frac{1}{\Al(\ft^{(\bo_1+2\bo_2,\boldsymbol{\alpha}_1+2\boldsymbol{\alpha}_2+\boldsymbol{\alpha}_3)})\Al(\ft^{(\bo_1+2\bo_2,2\boldsymbol{\alpha}_1+2\boldsymbol{\alpha}_2+\boldsymbol{\alpha}_3)})} = \frac{1}{\Al_{[1]}(\ft) \Al_{[2]}(\ft)^2 \Al_{[3]}(\ft)^2 \Al_{[4]}(\ft) \Al_{[5]}(\ft) \Al_{[6]}(\ft)}\,.
		\end{aligned}
\end{equation}}

\noindent $\bullet$ For the representations $[2r,r,r]$, the vector $\bl = \bo_1+\bo_3$, so that
{\scriptsize \begin{equation}
		\begin{aligned}
			\KL(P_{\sp,[2r,r,r]}(q,A=q^7)) &= \frac{1}{\Al(\ft^{(\bo_1+\bo_3,\boldsymbol{\alpha}_1)})\Al(\ft^{(\bo_1+\bo_3,\boldsymbol{\alpha}_3)})\Al(\ft^{(\bo_1+\bo_3,\boldsymbol{\alpha}_1+\boldsymbol{\alpha}_2)})\Al(\ft^{(\bo_1+\bo_3,\boldsymbol{\alpha}_2+\boldsymbol{\alpha}_3)})\Al(\ft^{(\bo_1+\bo_3,\boldsymbol{\alpha}_1+\boldsymbol{\alpha}_2+\boldsymbol{\alpha}_3)})} \times \\
			&\times \frac{1}{\Al(\ft^{(\bo_1+\bo_3,2\boldsymbol{\alpha}_2+\boldsymbol{\alpha}_3)})\Al(\ft^{(\bo_1+\bo_3,\boldsymbol{\alpha}_1+2\boldsymbol{\alpha}_2+\boldsymbol{\alpha}_3)})\Al(\ft^{(\bo_1+\bo_3,2\boldsymbol{\alpha}_1+2\boldsymbol{\alpha}_2+\boldsymbol{\alpha}_3)})} = \frac{1}{\Al_{[1]}(\ft)^2 \Al_{[2]}(\ft)^3 \Al_{[3]}(\ft)^2 \Al_{[4]}(\ft)}\,.
		\end{aligned}
\end{equation}}

\paragraph{Algebra $\mathfrak{sp}_8$.} For the Lie algebra $\mathfrak{sp}_8$, there are 4 positive simple roots $\boldsymbol{\alpha}_{1,2,3,4}$, and all the positive roots are $\boldsymbol{\alpha}_{1,2,3,4}$, $\boldsymbol{\alpha}_1 + \boldsymbol{\alpha}_2$, $\boldsymbol{\alpha}_2 + \boldsymbol{\alpha}_3$, $\boldsymbol{\alpha}_3 + \boldsymbol{\alpha}_4$, $\boldsymbol{\alpha}_1 + \boldsymbol{\alpha}_2 + \boldsymbol{\alpha}_3$, $\boldsymbol{\alpha}_2 + \boldsymbol{\alpha}_3 + \boldsymbol{\alpha}_4$, $2\boldsymbol{\alpha}_3 + \boldsymbol{\alpha}_4$, $\boldsymbol{\alpha}_2 + 2\boldsymbol{\alpha}_3 + \boldsymbol{\alpha}_4$, $\boldsymbol{\alpha}_1 + \boldsymbol{\alpha}_2 + \boldsymbol{\alpha}_3 + \boldsymbol{\alpha}_4$, $\boldsymbol{\alpha}_1 + \boldsymbol{\alpha}_2 + 2\boldsymbol{\alpha}_3 + \boldsymbol{\alpha}_4$, $\boldsymbol{\alpha}_1 + 2\boldsymbol{\alpha}_2 + 2\boldsymbol{\alpha}_3 + \boldsymbol{\alpha}_4$, $2\boldsymbol{\alpha}_2 + 2\boldsymbol{\alpha}_3 + \boldsymbol{\alpha}_4$, $2\boldsymbol{\alpha}_1 + 2\boldsymbol{\alpha}_2 + 2\boldsymbol{\alpha}_3 + \boldsymbol{\alpha}_4$. The finite-dimensional representations of $\mathfrak{sp}_8$ are the representations of the highest weight $\bl = p_1\bo_1 + p_2 \bo_2 + p_3 \bo_3 + p_4 \bo_4$ with $p_{1,2,3,4}\in \mathbb{Z}_{\geq 0}$.

\medskip

\noindent $\bullet$ For the symmetric representations $[r]$, the highest weight $\bl = \bo_1$, so that
\begin{equation}
\begin{aligned}
			\KL(P_{\sp,[r]}(q,A=q^9)) &= \frac{1}{\Al(\ft^{(\bo_1,\boldsymbol{\alpha}_1)})\Al(\ft^{(\bo_1,\boldsymbol{\alpha}_1+\boldsymbol{\alpha}_2)})\Al(\ft^{(\bo_1,\boldsymbol{\alpha}_1+\boldsymbol{\alpha}_2+\boldsymbol{\alpha}_3)})\Al(\ft^{(\bo_1,\boldsymbol{\alpha}_1+\boldsymbol{\alpha}_2+\boldsymbol{\alpha}_3+\boldsymbol{\alpha}_4)})\Al(\ft^{(\bo_1,\boldsymbol{\alpha}_1+\boldsymbol{\alpha}_2+2\boldsymbol{\alpha}_3+\boldsymbol{\alpha}_4)})} \times \\
			&\times \frac{1}{\Al(\ft^{(\bo_1,\boldsymbol{\alpha}_1+2\boldsymbol{\alpha}_2+2\boldsymbol{\alpha}_3+\boldsymbol{\alpha}_4)})\Al(\ft^{(\bo_1,2\boldsymbol{\alpha}_1+2\boldsymbol{\alpha}_2+2\boldsymbol{\alpha}_3+\boldsymbol{\alpha}_4)})} = \frac{1}{\Al_{[1]}(\ft)^6 \Al_{[2]}(\ft)}\,.
\end{aligned}
\end{equation}

\noindent $\bullet$ For the quadratic representations $[r^2]$, the highest weight $\bl = \bo_2$, so that
{\small\begin{equation}
	\begin{aligned}
		&\KL(P_{\sp,[r^2]}(q,A=q^9)) = \frac{1}{\Al(\ft^{(\bo_2,\boldsymbol{\alpha}_2)})\Al(\ft^{(\bo_2,\boldsymbol{\alpha}_1+\boldsymbol{\alpha}_2)})\Al(\ft^{(\bo_2,\boldsymbol{\alpha}_2+\boldsymbol{\alpha}_3)})\Al(\ft^{(\bo_2,\boldsymbol{\alpha}_1+\boldsymbol{\alpha}_2+\boldsymbol{\alpha}_3)})\Al(\ft^{(\bo_2,\boldsymbol{\alpha}_2+\boldsymbol{\alpha}_3+\boldsymbol{\alpha}_4)})\Al(\ft^{(\bo_2,\boldsymbol{\alpha}_2+2\boldsymbol{\alpha}_3+\boldsymbol{\alpha}_4)})} \times \\
		&\times \frac{1}{\Al(\ft^{(\bo_2,\boldsymbol{\alpha}_1+\boldsymbol{\alpha}_2+\boldsymbol{\alpha}_3+\boldsymbol{\alpha}_4)})\Al(\ft^{(\bo_2,\boldsymbol{\alpha}_1+\boldsymbol{\alpha}_2+2\boldsymbol{\alpha}_3+\boldsymbol{\alpha}_4)})\Al(\ft^{(\bo_2,\boldsymbol{\alpha}_1+2\boldsymbol{\alpha}_2+2\boldsymbol{\alpha}_3+\boldsymbol{\alpha}_4)})\Al(\ft^{(\bo_2,2\boldsymbol{\alpha}_2+2\boldsymbol{\alpha}_3+\boldsymbol{\alpha}_4)})\Al(\ft^{(\bo_2,2\boldsymbol{\alpha}_1+2\boldsymbol{\alpha}_2+2\boldsymbol{\alpha}_3+\boldsymbol{\alpha}_4)})}= \\
		&= \frac{1}{\Al_{[1]}(\ft)^8 \Al_{[2]}(\ft)^3}\,.
	\end{aligned}
\end{equation}}

\noindent $\bullet$ For the quadratic representations $[r^3]$, the highest weight $\bl = \bo_3$, so that
{\scriptsize \begin{equation}
		\begin{aligned}
			&\KL(P_{\sp,[r^3]}(q,A=q^9)) = \frac{1}{\Al(\ft^{(\bo_3,\boldsymbol{\alpha}_3)})\Al(\ft^{(\bo_3,\boldsymbol{\alpha}_2+\boldsymbol{\alpha}_3)})\Al(\ft^{(\bo_3,\boldsymbol{\alpha}_3+\boldsymbol{\alpha}_4)})\Al(\ft^{(\bo_3,\boldsymbol{\alpha}_1+\boldsymbol{\alpha}_2+\boldsymbol{\alpha}_3)})\Al(\ft^{(\bo_3,\boldsymbol{\alpha}_2+\boldsymbol{\alpha}_3+\boldsymbol{\alpha}_4)})\Al(\ft^{(\bo_3,2\boldsymbol{\alpha}_3+\boldsymbol{\alpha}_4)})\Al(\ft^{(\bo_3,\boldsymbol{\alpha}_2+2\boldsymbol{\alpha}_3+\boldsymbol{\alpha}_4)})} \times \\
			&\times \frac{1}{\Al(\ft^{(\bo_3,\boldsymbol{\alpha}_1+\boldsymbol{\alpha}_2+\boldsymbol{\alpha}_3+\boldsymbol{\alpha}_4)})\Al(\ft^{(\bo_3,\boldsymbol{\alpha}_1+\boldsymbol{\alpha}_2+2\boldsymbol{\alpha}_3+\boldsymbol{\alpha}_4)})\Al(\ft^{(\bo_3,\boldsymbol{\alpha}_1+2\boldsymbol{\alpha}_2+2\boldsymbol{\alpha}_3+\boldsymbol{\alpha}_4)})\Al(\ft^{(\bo_3,2\boldsymbol{\alpha}_2+2\boldsymbol{\alpha}_3+\boldsymbol{\alpha}_4)})\Al(\ft^{(\bo_3,2\boldsymbol{\alpha}_1+2\boldsymbol{\alpha}_2+2\boldsymbol{\alpha}_3+\boldsymbol{\alpha}_4)})}= \\
			&= \frac{1}{\Al_{[1]}(\ft)^6 \Al_{[2]}(\ft)^6}\,.
		\end{aligned}
\end{equation}}

\noindent $\bullet$ For the quadratic representations $[r^4]$, the highest weight $\bl = \bo_4$, so that
{\scriptsize \begin{equation}
		\begin{aligned}
			&\KL(P_{\sp,[r^4]}(q,A=q^9)) = \frac{1}{\Al(\ft^{(\bo_4,\boldsymbol{\alpha}_4)})\Al(\ft^{(\bo_4,\boldsymbol{\alpha}_3+\boldsymbol{\alpha}_4)})\Al(\ft^{(\bo_4,\boldsymbol{\alpha}_2+\boldsymbol{\alpha}_3+\boldsymbol{\alpha}_4)})\Al(\ft^{(\bo_4,2\boldsymbol{\alpha}_3+\boldsymbol{\alpha}_4)})\Al(\ft^{(\bo_4,\boldsymbol{\alpha}_2+2\boldsymbol{\alpha}_3+\boldsymbol{\alpha}_4)})} \times \\
			&\times \frac{1}{\Al(\ft^{(\bo_4,\boldsymbol{\alpha}_1+\boldsymbol{\alpha}_2+\boldsymbol{\alpha}_3+\boldsymbol{\alpha}_4)})\Al(\ft^{(\bo_4,\boldsymbol{\alpha}_1+\boldsymbol{\alpha}_2+2\boldsymbol{\alpha}_3+\boldsymbol{\alpha}_4)})\Al(\ft^{(\bo_4,\boldsymbol{\alpha}_1+2\boldsymbol{\alpha}_2+2\boldsymbol{\alpha}_3+\boldsymbol{\alpha}_4)})\Al(\ft^{(\bo_4,2\boldsymbol{\alpha}_2+2\boldsymbol{\alpha}_3+\boldsymbol{\alpha}_4)})\Al(\ft^{(\bo_4,2\boldsymbol{\alpha}_1+2\boldsymbol{\alpha}_2+2\boldsymbol{\alpha}_3+\boldsymbol{\alpha}_4)})}= \\
			&= \frac{1}{\Al_{[2]}(\ft)^{10}}\,.
		\end{aligned}
\end{equation}}

\noindent $\bullet$ For the representations $[2r,r]$, the highest weight $\bl = \bo_1+\bo_2$, so that
{\small\begin{equation}
		\begin{aligned}
			&\KL(P_{\sp,[2r,r]}(q,A=q^9)) = \frac{1}{\Al(\ft^{(\bo_1+\bo_2,\boldsymbol{\alpha}_1)})\Al(\ft^{(\bo_1+\bo_2,\boldsymbol{\alpha}_2)})\Al(\ft^{(\bo_1+\bo_2,\boldsymbol{\alpha}_1+\boldsymbol{\alpha}_2)})\Al(\ft^{(\bo_1+\bo_2,\boldsymbol{\alpha}_2+\boldsymbol{\alpha}_3)})\Al(\ft^{(\bo_1+\bo_2,\boldsymbol{\alpha}_1+\boldsymbol{\alpha}_2+\boldsymbol{\alpha}_3)})} \times \\
			&\times \frac{1}{\Al(\ft^{(\bo_1+\bo_2,\boldsymbol{\alpha}_2+\boldsymbol{\alpha}_3+\boldsymbol{\alpha}_4)})\Al(\ft^{(\bo_1+\bo_2,\boldsymbol{\alpha}_2+2\boldsymbol{\alpha}_3+\boldsymbol{\alpha}_4)})\Al(\ft^{(\bo_1+\bo_2,\boldsymbol{\alpha}_1+\boldsymbol{\alpha}_2+\boldsymbol{\alpha}_3+\boldsymbol{\alpha}_4)})\Al(\ft^{(\bo_1+\bo_2,\boldsymbol{\alpha}_1+\boldsymbol{\alpha}_2+2\boldsymbol{\alpha}_3+\boldsymbol{\alpha}_4)})} \times \\
			&\times \frac{1}{\Al(\ft^{(\bo_1+\bo_2,\boldsymbol{\alpha}_1+2\boldsymbol{\alpha}_2+2\boldsymbol{\alpha}_3+\boldsymbol{\alpha}_4)})\Al(\ft^{(\bo_1+\bo_2,2\boldsymbol{\alpha}_2+2\boldsymbol{\alpha}_3+\boldsymbol{\alpha}_4)})\Al(\ft^{(\bo_1+\bo_2,2\boldsymbol{\alpha}_1+2\boldsymbol{\alpha}_2+2\boldsymbol{\alpha}_3+\boldsymbol{\alpha}_4)})} = \frac{1}{\Al_{[1]}(\ft)^5 \Al_{[2]}(\ft)^5 \Al_{[3]}(\ft) \Al_{[4]}(\ft)}\,.
		\end{aligned}
\end{equation}}

\noindent $\bullet$ For the representations $[3r,r]$, the highest weight $\bl = 2\bo_1+\bo_2$, so that
{\small\begin{equation}
		\begin{aligned}
			&\KL(P_{\sp,[3r,r]}(q,A=q^9)) = \frac{1}{\Al(\ft^{(2\bo_1+\bo_2,\boldsymbol{\alpha}_1)})\Al(\ft^{(2\bo_1+\bo_2,\boldsymbol{\alpha}_2)})\Al(\ft^{(2\bo_1+\bo_2,\boldsymbol{\alpha}_1+\boldsymbol{\alpha}_2)})\Al(\ft^{(2\bo_1+\bo_2,\boldsymbol{\alpha}_2+\boldsymbol{\alpha}_3)})\Al(\ft^{(2\bo_1+\bo_2,\boldsymbol{\alpha}_1+\boldsymbol{\alpha}_2+\boldsymbol{\alpha}_3)})} \times \\
			&\times \frac{1}{\Al(\ft^{(2\bo_1+\bo_2,\boldsymbol{\alpha}_2+\boldsymbol{\alpha}_3+\boldsymbol{\alpha}_4)})\Al(\ft^{(2\bo_1+\bo_2,\boldsymbol{\alpha}_2+2\boldsymbol{\alpha}_3+\boldsymbol{\alpha}_4)})\Al(\ft^{(2\bo_1+\bo_2,\boldsymbol{\alpha}_1+\boldsymbol{\alpha}_2+\boldsymbol{\alpha}_3+\boldsymbol{\alpha}_4)})\Al(\ft^{(2\bo_1+\bo_2,\boldsymbol{\alpha}_1+\boldsymbol{\alpha}_2+2\boldsymbol{\alpha}_3+\boldsymbol{\alpha}_4)})} \times \\
			&\times \frac{1}{\Al(\ft^{(2\bo_1+\bo_2,\boldsymbol{\alpha}_1+2\boldsymbol{\alpha}_2+2\boldsymbol{\alpha}_3+\boldsymbol{\alpha}_4)})\Al(\ft^{(2\bo_1+\bo_2,2\boldsymbol{\alpha}_2+2\boldsymbol{\alpha}_3+\boldsymbol{\alpha}_4)})\Al(\ft^{(2\bo_1+\bo_2,2\boldsymbol{\alpha}_1+2\boldsymbol{\alpha}_2+2\boldsymbol{\alpha}_3+\boldsymbol{\alpha}_4)})} = \frac{1}{\Al_{[1]}(\ft)^4 \Al_{[2]}(\ft)^2 \Al_{[3]}(\ft)^4 \Al_{[4]}(\ft) \Al_{[6]}(\ft)}\,.
		\end{aligned}
\end{equation}}

\noindent $\bullet$ For the representations $[3r,2r]$, the highest weight $\bl = \bo_1+2\bo_2$, so that
{\footnotesize \begin{equation}
		\begin{aligned}
			&\KL(P_{\sp,[3r,2r]}(q,A=q^9)) = \frac{1}{\Al(\ft^{(\bo_1+2\bo_2,\boldsymbol{\alpha}_1)})\Al(\ft^{(\bo_1+2\bo_2,\boldsymbol{\alpha}_2)})\Al(\ft^{(\bo_1+2\bo_2,\boldsymbol{\alpha}_1+\boldsymbol{\alpha}_2)})\Al(\ft^{(\bo_1+2\bo_2,\boldsymbol{\alpha}_2+\boldsymbol{\alpha}_3)})\Al(\ft^{(\bo_1+2\bo_2,\boldsymbol{\alpha}_1+\boldsymbol{\alpha}_2+\boldsymbol{\alpha}_3)})} \times \\
			&\times \frac{1}{\Al(\ft^{(\bo_1+2\bo_2,\boldsymbol{\alpha}_2+\boldsymbol{\alpha}_3+\boldsymbol{\alpha}_4)})\Al(\ft^{(\bo_1+2\bo_2,\boldsymbol{\alpha}_2+2\boldsymbol{\alpha}_3+\boldsymbol{\alpha}_4)})\Al(\ft^{(\bo_1+2\bo_2,\boldsymbol{\alpha}_1+\boldsymbol{\alpha}_2+\boldsymbol{\alpha}_3+\boldsymbol{\alpha}_4)})\Al(\ft^{(\bo_1+2\bo_2,\boldsymbol{\alpha}_1+\boldsymbol{\alpha}_2+2\boldsymbol{\alpha}_3+\boldsymbol{\alpha}_4)})} \times \\
			&\times \frac{1}{\Al(\ft^{(\bo_1+2\bo_2,\boldsymbol{\alpha}_1+2\boldsymbol{\alpha}_2+2\boldsymbol{\alpha}_3+\boldsymbol{\alpha}_4)})\Al(\ft^{(\bo_1+2\bo_2,2\boldsymbol{\alpha}_2+2\boldsymbol{\alpha}_3+\boldsymbol{\alpha}_4)})\Al(\ft^{(\bo_1+2\bo_2,2\boldsymbol{\alpha}_1+2\boldsymbol{\alpha}_2+2\boldsymbol{\alpha}_3+\boldsymbol{\alpha}_4)})} = \frac{1}{\Al_{[1]}(\ft) \Al_{[2]}(\ft)^4 \Al_{[3]}(\ft)^4 \Al_{[4]}(\ft) \Al_{[5]}(\ft) \Al_{[6]}(\ft)}\,.
		\end{aligned}
\end{equation}}

\noindent $\bullet$ For the representations $[2r,r,r]$, the highest weight $\bl = \bo_1+\bo_3$, so that
{\scriptsize \begin{equation}
		\begin{aligned}
			&\KL(P_{\sp,[2r,r,r]}(q,A=q^9)) = \frac{1}{\Al(\ft^{(\bo_1+\bo_3,\boldsymbol{\alpha}_1)})\Al(\ft^{(\bo_1+\bo_3,\boldsymbol{\alpha}_3)})\Al(\ft^{(\bo_1+\bo_3,\boldsymbol{\alpha}_1+\boldsymbol{\alpha}_2)})\Al(\ft^{(\bo_1+\bo_3,\boldsymbol{\alpha}_2+\boldsymbol{\alpha}_3)})\Al(\ft^{(\bo_1+\bo_3,\boldsymbol{\alpha}_3+\boldsymbol{\alpha}_4)})\Al(\ft^{(\bo_1+\bo_3,\boldsymbol{\alpha}_1+\boldsymbol{\alpha}_2+\boldsymbol{\alpha}_3)})} \times \\
			&\times \frac{1}{\Al(\ft^{(\bo_1+\bo_3,\boldsymbol{\alpha}_2+\boldsymbol{\alpha}_3+\boldsymbol{\alpha}_4)})\Al(\ft^{(\bo_1+\bo_3,2\boldsymbol{\alpha}_3+\boldsymbol{\alpha}_4)})\Al(\ft^{(\bo_1+\bo_3,\boldsymbol{\alpha}_2+2\boldsymbol{\alpha}_3+\boldsymbol{\alpha}_4)})\Al(\ft^{(\bo_1+\bo_3,\boldsymbol{\alpha}_1+\boldsymbol{\alpha}_2+\boldsymbol{\alpha}_3+\boldsymbol{\alpha}_4)})\Al(\ft^{(\bo_1+\bo_3,\boldsymbol{\alpha}_1+\boldsymbol{\alpha}_2+2\boldsymbol{\alpha}_3+\boldsymbol{\alpha}_4)})} \times \\
			&\times \frac{1}{\Al(\ft^{(\bo_1+\bo_3,\boldsymbol{\alpha}_1+2\boldsymbol{\alpha}_2+2\boldsymbol{\alpha}_3+\boldsymbol{\alpha}_4)})\Al(\ft^{(\bo_1+\bo_3,2\boldsymbol{\alpha}_2+2\boldsymbol{\alpha}_3+\boldsymbol{\alpha}_4)})\Al(\ft^{(\bo_1+\bo_3,2\boldsymbol{\alpha}_1+2\boldsymbol{\alpha}_2+2\boldsymbol{\alpha}_3+\boldsymbol{\alpha}_4)})} = \frac{1}{\Al_{[1]}(\ft)^6 \Al_{[2]}(\ft)^5 \Al_{[3]}(\ft)^2 \Al_{[4]}(\ft)}\,.
		\end{aligned}
\end{equation}}

\paragraph{Algebra $\mathfrak{sp}_{10}$.} For the Lie algebra $\mathfrak{sp}_{10}$, there are 5 positive simple roots $\boldsymbol{\alpha}_{1,2,3,4,5}$, and all the positive roots are $\boldsymbol{\alpha}_{1,2,3,4,5}$, $\boldsymbol{\alpha}_1 + \boldsymbol{\alpha}_2$, $\boldsymbol{\alpha}_2 + \boldsymbol{\alpha}_3$, $\boldsymbol{\alpha}_3 + \boldsymbol{\alpha}_4$, $\boldsymbol{\alpha}_4 + \boldsymbol{\alpha}_5$, $\boldsymbol{\alpha}_1 + \boldsymbol{\alpha}_2 + \boldsymbol{\alpha}_3$, $\boldsymbol{\alpha}_2 + \boldsymbol{\alpha}_3 + \boldsymbol{\alpha}_4$, $\boldsymbol{\alpha}_3 + \boldsymbol{\alpha}_4 + \boldsymbol{\alpha}_5$, $\boldsymbol{\alpha}_3 + 2\boldsymbol{\alpha}_4 + \boldsymbol{\alpha}_5$, $\boldsymbol{\alpha}_1 + \boldsymbol{\alpha}_2 + \boldsymbol{\alpha}_3 + \boldsymbol{\alpha}_4$, $\boldsymbol{\alpha}_2 + \boldsymbol{\alpha}_3 + \boldsymbol{\alpha}_4 + \boldsymbol{\alpha}_5$, $\boldsymbol{\alpha}_1 + \boldsymbol{\alpha}_2 + \boldsymbol{\alpha}_3 + \boldsymbol{\alpha}_4 + \boldsymbol{\alpha}_5$, $\boldsymbol{\alpha}_1 + \boldsymbol{\alpha}_2 + \boldsymbol{\alpha}_3 + 2\boldsymbol{\alpha}_4 + \boldsymbol{\alpha}_5$, $\boldsymbol{\alpha}_1 + \boldsymbol{\alpha}_2 + 2\boldsymbol{\alpha}_3 + 2\boldsymbol{\alpha}_4 + \boldsymbol{\alpha}_5$, $\boldsymbol{\alpha}_2 + 2\boldsymbol{\alpha}_3 + 2\boldsymbol{\alpha}_4 + \boldsymbol{\alpha}_5$, $\boldsymbol{\alpha}_2 + \boldsymbol{\alpha}_3 + 2\boldsymbol{\alpha}_4 + \boldsymbol{\alpha}_5$, $2\boldsymbol{\alpha}_3 + 2\boldsymbol{\alpha}_4 + \boldsymbol{\alpha}_5$, $2\boldsymbol{\alpha}_2 + 2\boldsymbol{\alpha}_3 + 2\boldsymbol{\alpha}_4 + \boldsymbol{\alpha}_5$, $\boldsymbol{\alpha}_1+2\boldsymbol{\alpha}_2 + 2\boldsymbol{\alpha}_3 + 2\boldsymbol{\alpha}_4 + \boldsymbol{\alpha}_5$, $2\boldsymbol{\alpha}_1+2\boldsymbol{\alpha}_2 + 2\boldsymbol{\alpha}_3 + 2\boldsymbol{\alpha}_4 + \boldsymbol{\alpha}_5$, $2\boldsymbol{\alpha}_4 + \boldsymbol{\alpha}_5$. The finite-dimensional representations of $\mathfrak{sp}_{10}$ are the representations of the highest weight $\bl = p_1\bo_1 + p_2 \bo_2 + p_3 \bo_3 + p_4 \bo_4 + p_5 \bo_5$ with $p_{1,2,3,4,5}\in \mathbb{Z}_{\geq 0}$.

\medskip

\noindent $\bullet$ For the symmetric representations $[r]$, the highest weight $\bl = \bo_1$, so that
{\small \begin{equation}
	\begin{aligned}
		&\KL(P_{\sp,[r]}(q,A=q^{11})) = \frac{1}{\Al(\ft^{(\bo_1,\boldsymbol{\alpha}_1)})\Al(\ft^{(\bo_1,\boldsymbol{\alpha}_1+\boldsymbol{\alpha}_2)})\Al(\ft^{(\bo_1,\boldsymbol{\alpha}_1+\boldsymbol{\alpha}_2+\boldsymbol{\alpha}_3)})\Al(\ft^{(\bo_1,\boldsymbol{\alpha}_1+\boldsymbol{\alpha}_2+\boldsymbol{\alpha}_3+\boldsymbol{\alpha}_4)})\Al(\ft^{(\bo_1,\boldsymbol{\alpha}_1+\boldsymbol{\alpha}_2+\boldsymbol{\alpha}_3+\boldsymbol{\alpha}_4+\boldsymbol{\alpha}_5)})} \times \\
		&\times \frac{1}{\Al(\ft^{(\bo_1,\boldsymbol{\alpha}_1+\boldsymbol{\alpha}_2+\boldsymbol{\alpha}_3+2\boldsymbol{\alpha}_4+\boldsymbol{\alpha}_5)})\Al(\ft^{(\bo_1,\boldsymbol{\alpha}_1+\boldsymbol{\alpha}_2+2\boldsymbol{\alpha}_3+2\boldsymbol{\alpha}_4+\boldsymbol{\alpha}_5)})\Al(\ft^{(\bo_1,\boldsymbol{\alpha}_1+2\boldsymbol{\alpha}_2+2\boldsymbol{\alpha}_3+2\boldsymbol{\alpha}_4+\boldsymbol{\alpha}_5)})\Al(\ft^{(\bo_1,2\boldsymbol{\alpha}_1+2\boldsymbol{\alpha}_2+2\boldsymbol{\alpha}_3+2\boldsymbol{\alpha}_4+\boldsymbol{\alpha}_5)})} = \\
		&= \frac{1}{\Al_{[1]}(\ft)^8 \Al_{[2]}(\ft)}\,.
	\end{aligned}
\end{equation}}

\noindent $\bullet$ For the quadratic representations $[r^2]$, the highest weight $\bl = \bo_2$, so that
{\scriptsize \begin{equation}
		\begin{aligned}
			&\KL(P_{\sp,[r^2]}(q,A=q^{11})) = \frac{1}{\Al(\ft^{(\bo_2,\boldsymbol{\alpha}_2)})\Al(\ft^{(\bo_2,\boldsymbol{\alpha}_1+\boldsymbol{\alpha}_2)})\Al(\ft^{(\bo_2,\boldsymbol{\alpha}_2+\boldsymbol{\alpha}_3)})\Al(\ft^{(\bo_2,\boldsymbol{\alpha}_1+\boldsymbol{\alpha}_2+\boldsymbol{\alpha}_3)})\Al(\ft^{(\bo_2,\boldsymbol{\alpha}_2+\boldsymbol{\alpha}_3+\boldsymbol{\alpha}_4)})\Al(\ft^{(\bo_2,\boldsymbol{\alpha}_1+\boldsymbol{\alpha}_2+\boldsymbol{\alpha}_3+\boldsymbol{\alpha}_4)})} \times \\
			&\times \frac{1}{\Al(\ft^{(\bo_2,\boldsymbol{\alpha}_2+\boldsymbol{\alpha}_3+\boldsymbol{\alpha}_4+\boldsymbol{\alpha}_5)})\Al(\ft^{(\bo_2,\boldsymbol{\alpha}_1+\boldsymbol{\alpha}_2+\boldsymbol{\alpha}_3+\boldsymbol{\alpha}_4+\boldsymbol{\alpha}_5)})\Al(\ft^{(\bo_2,\boldsymbol{\alpha}_1+\boldsymbol{\alpha}_2+\boldsymbol{\alpha}_3+2\boldsymbol{\alpha}_4+\boldsymbol{\alpha}_5)})\Al(\ft^{(\bo_2,\boldsymbol{\alpha}_1+\boldsymbol{\alpha}_2+2\boldsymbol{\alpha}_3+2\boldsymbol{\alpha}_4+\boldsymbol{\alpha}_5)})\Al(\ft^{(\bo_2,\boldsymbol{\alpha}_2+2\boldsymbol{\alpha}_3+2\boldsymbol{\alpha}_4+\boldsymbol{\alpha}_5)})} \times \\
			&\times \frac{1}{\Al(\ft^{(\bo_2,\boldsymbol{\alpha}_2+\boldsymbol{\alpha}_3+2\boldsymbol{\alpha}_4+\boldsymbol{\alpha}_5)})\Al(\ft^{(\bo_2,2\boldsymbol{\alpha}_2+2\boldsymbol{\alpha}_3+2\boldsymbol{\alpha}_4+\boldsymbol{\alpha}_5)})\Al(\ft^{(\bo_2,\boldsymbol{\alpha}_1+2\boldsymbol{\alpha}_2+2\boldsymbol{\alpha}_3+2\boldsymbol{\alpha}_4+\boldsymbol{\alpha}_5)})\Al(\ft^{(\boldsymbol{\lambda}_2,2\boldsymbol{\alpha}_1+2\boldsymbol{\alpha}_2+2\boldsymbol{\alpha}_3+2\boldsymbol{\alpha}_4+\boldsymbol{\alpha}_5)})} = \frac{1}{\Al_{[1]}(\ft)^{12} \Al_{[2]}(\ft)^3}\,.
		\end{aligned}
\end{equation}}

\noindent $\bullet$ For the quadratic representations $[r^3]$, the highest weight $\bl = \bo_3$, so that
{\scriptsize \begin{equation}
		\begin{aligned}
			&\KL(P_{\sp,[r^3]}(q,A=q^{11})) = \frac{1}{\Al(\ft^{(\bo_3,\boldsymbol{\alpha}_3)})\Al(\ft^{(\bo_3,\boldsymbol{\alpha}_2+\boldsymbol{\alpha}_3)})\Al(\ft^{(\bo_3,\boldsymbol{\alpha}_3+\boldsymbol{\alpha}_4)})\Al(\ft^{(\bo_3,\boldsymbol{\alpha}_1+\boldsymbol{\alpha}_2+\boldsymbol{\alpha}_3)})\Al(\ft^{(\bo_3,\boldsymbol{\alpha}_2+\boldsymbol{\alpha}_3+\boldsymbol{\alpha}_4)})\Al(\ft^{(\bo_3,\boldsymbol{\alpha}_3+\boldsymbol{\alpha}_4+\boldsymbol{\alpha}_5)})} \times \\
			&\times \frac{1}{\Al(\ft^{(\bo_3,\boldsymbol{\alpha}_3+2\boldsymbol{\alpha}_4+\boldsymbol{\alpha}_5)})\Al(\ft^{(\bo_3,\boldsymbol{\alpha}_1+\boldsymbol{\alpha}_2+\boldsymbol{\alpha}_3+\boldsymbol{\alpha}_4)})\Al(\ft^{(\bo_3,\boldsymbol{\alpha}_2+\boldsymbol{\alpha}_3+\boldsymbol{\alpha}_4+\boldsymbol{\alpha}_5)})\Al(\ft^{(\bo_3,\boldsymbol{\alpha}_1+\boldsymbol{\alpha}_2+\boldsymbol{\alpha}_3+\boldsymbol{\alpha}_4+\boldsymbol{\alpha}_5)})\Al(\ft^{(\bo_3,\boldsymbol{\alpha}_1+\boldsymbol{\alpha}_2+\boldsymbol{\alpha}_3+2\boldsymbol{\alpha}_4+\boldsymbol{\alpha}_5)})} \times \\
			&\times \frac{1}{\Al(\ft^{(\bo_3,\boldsymbol{\alpha}_1+\boldsymbol{\alpha}_2+2\boldsymbol{\alpha}_3+2\boldsymbol{\alpha}_4+\boldsymbol{\alpha}_5)})\Al(\ft^{(\bo_3,\boldsymbol{\alpha}_2+2\boldsymbol{\alpha}_3+2\boldsymbol{\alpha}_4+\boldsymbol{\alpha}_5)})\Al(\ft^{(\bo_3,2\boldsymbol{\alpha}_3+2\boldsymbol{\alpha}_4+\boldsymbol{\alpha}_5)})\Al(\ft^{(\bo_3,\boldsymbol{\alpha}_2+\boldsymbol{\alpha}_3+2\boldsymbol{\alpha}_4+\boldsymbol{\alpha}_5)})\Al(\ft^{(\bo_3,2\boldsymbol{\alpha}_2+2\boldsymbol{\alpha}_3+2\boldsymbol{\alpha}_4+\boldsymbol{\alpha}_5)})} \times \\
			&\times \frac{1}{\Al(\ft^{(\bo_3,\boldsymbol{\alpha}_1+2\boldsymbol{\alpha}_2+2\boldsymbol{\alpha}_3+2\boldsymbol{\alpha}_4+\boldsymbol{\alpha}_5)})\Al(\ft^{(\bo_3,2\boldsymbol{\alpha}_1+2\boldsymbol{\alpha}_2+2\boldsymbol{\alpha}_3+2\boldsymbol{\alpha}_4+\boldsymbol{\alpha}_5)})} = \frac{1}{\Al_{[1]}(\ft)^{12} \Al_{[2]}(\ft)^6}\,.
		\end{aligned}
\end{equation}}

\noindent $\bullet$ For the quadratic representations $[r^4]$, the highest weight $\bl = \bo_4$, so that
{\scriptsize \begin{equation}
		\begin{aligned}
			&\KL(P_{\sp,[r^4]}(q,A=q^{11})) = \frac{1}{\Al(\ft^{(\bo_4,\boldsymbol{\alpha}_4)})\Al(\ft^{(\bo_4,\boldsymbol{\alpha}_3+\boldsymbol{\alpha}_4)})\Al(\ft^{(\bo_4,\boldsymbol{\alpha}_2+\boldsymbol{\alpha}_3+\boldsymbol{\alpha}_4)})\Al(\ft^{(\bo_4,\boldsymbol{\alpha}_3+\boldsymbol{\alpha}_4+\boldsymbol{\alpha}_5)})\Al(\ft^{(\bo_4,2\boldsymbol{\alpha}_4+\boldsymbol{\alpha}_5)})} \times \\
			&\times \frac{1}{\Al(\ft^{(\bo_4,\boldsymbol{\alpha}_3+2\boldsymbol{\alpha}_4+\boldsymbol{\alpha}_5)})\Al(\ft^{(\bo_4,\boldsymbol{\alpha}_1+\boldsymbol{\alpha}_2+\boldsymbol{\alpha}_3+\boldsymbol{\alpha}_4)})\Al(\ft^{(\bo_4,\boldsymbol{\alpha}_2+\boldsymbol{\alpha}_3+\boldsymbol{\alpha}_4+\boldsymbol{\alpha}_5)})\Al(\ft^{(\bo_4,\boldsymbol{\alpha}_1+\boldsymbol{\alpha}_2+\boldsymbol{\alpha}_3+\boldsymbol{\alpha}_4+\boldsymbol{\alpha}_5)})\Al(\ft^{(\bo_4,\boldsymbol{\alpha}_1+\boldsymbol{\alpha}_2+\boldsymbol{\alpha}_3+2\boldsymbol{\alpha}_4+\boldsymbol{\alpha}_5)})} \times \\
			&\times \frac{1}{\Al(\ft^{(\bo_4,\boldsymbol{\alpha}_1+\boldsymbol{\alpha}_2+2\boldsymbol{\alpha}_3+2\boldsymbol{\alpha}_4+\boldsymbol{\alpha}_5)})\Al(\ft^{(\bo_4,\boldsymbol{\alpha}_2+2\boldsymbol{\alpha}_3+2\boldsymbol{\alpha}_4+\boldsymbol{\alpha}_5)})\Al(\ft^{(\bo_4,2\boldsymbol{\alpha}_3+2\boldsymbol{\alpha}_4+\boldsymbol{\alpha}_5)})\Al(\ft^{(\bo_4,\boldsymbol{\alpha}_2+\boldsymbol{\alpha}_3+2\boldsymbol{\alpha}_4+\boldsymbol{\alpha}_5)})\Al(\ft^{(\bo_4,2\boldsymbol{\alpha}_2+2\boldsymbol{\alpha}_3+2\boldsymbol{\alpha}_4+\boldsymbol{\alpha}_5)})} \times \\
			&\times \frac{1}{\Al(\ft^{(\bo_4,\boldsymbol{\alpha}_1+2\boldsymbol{\alpha}_2+2\boldsymbol{\alpha}_3+2\boldsymbol{\alpha}_4+\boldsymbol{\alpha}_5)})\Al(\ft^{(\bo_4,2\boldsymbol{\alpha}_1+2\boldsymbol{\alpha}_2+2\boldsymbol{\alpha}_3+2\boldsymbol{\alpha}_4+\boldsymbol{\alpha}_5)})} = \frac{1}{\Al_{[1]}(\ft)^{8} \Al_{[2]}(\ft)^{10}}\,.
		\end{aligned}
\end{equation}}

\noindent $\bullet$ For the representations $[2r,r]$, the highest weight $\bl = \bo_1+\bo_2$, so that
{\scriptsize \begin{equation}
		\begin{aligned}
			&\KL(P_{\sp,[2r,r]}(q,A=q^{11})) = \frac{1}{\Al(\ft^{(\bo_1+\bo_2,\boldsymbol{\alpha}_1)})\Al(\ft^{(\bo_1+\bo_2,\boldsymbol{\alpha}_2)})\Al(\ft^{(\bo_1+\bo_2,\boldsymbol{\alpha}_1+\boldsymbol{\alpha}_2)})\Al(\ft^{(\bo_1+\bo_2,\boldsymbol{\alpha}_2+\boldsymbol{\alpha}_3)})\Al(\ft^{(\bo_1+\bo_2,\boldsymbol{\alpha}_1+\boldsymbol{\alpha}_2+\boldsymbol{\alpha}_3)})\Al(\ft^{(\bo_1+\bo_2,\boldsymbol{\alpha}_2+\boldsymbol{\alpha}_3+\boldsymbol{\alpha}_4)})} \times \\
			&\times \frac{1}{\Al(\ft^{(\bo_1+\bo_2,\boldsymbol{\alpha}_1+\boldsymbol{\alpha}_2+\boldsymbol{\alpha}_3+\boldsymbol{\alpha}_4)})\Al(\ft^{(\bo_1+\bo_2,\boldsymbol{\alpha}_2+\boldsymbol{\alpha}_3+\boldsymbol{\alpha}_4+\boldsymbol{\alpha}_5)})\Al(\ft^{(\bo_1+\bo_2,\boldsymbol{\alpha}_1+\boldsymbol{\alpha}_2+\boldsymbol{\alpha}_3+\boldsymbol{\alpha}_4+\boldsymbol{\alpha}_5)})\Al(\ft^{(\bo_1+\bo_2,\boldsymbol{\alpha}_1+\boldsymbol{\alpha}_2+\boldsymbol{\alpha}_3+2\boldsymbol{\alpha}_4+\boldsymbol{\alpha}_5)})} \times \\
			&\times \frac{1}{\Al(\ft^{(\bo_1+\bo_2,\boldsymbol{\alpha}_1+\boldsymbol{\alpha}_2+2\boldsymbol{\alpha}_3+2\boldsymbol{\alpha}_4+\boldsymbol{\alpha}_5)})\Al(\ft^{(\bo_1+\bo_2,\boldsymbol{\alpha}_2+2\boldsymbol{\alpha}_3+2\boldsymbol{\alpha}_4+\boldsymbol{\alpha}_5)})\Al(\ft^{(\bo_1+\bo_2,\boldsymbol{\alpha}_2+\boldsymbol{\alpha}_3+2\boldsymbol{\alpha}_4+\boldsymbol{\alpha}_5)})\Al(\ft^{(\bo_1+\bo_2,2\boldsymbol{\alpha}_2+2\boldsymbol{\alpha}_3+2\boldsymbol{\alpha}_4+\boldsymbol{\alpha}_5)})} \times \\
			&\times \frac{1}{\Al(\ft^{(\bo_1+\bo_2,\boldsymbol{\alpha}_1+2\boldsymbol{\alpha}_2+2\boldsymbol{\alpha}_3+2\boldsymbol{\alpha}_4+\boldsymbol{\alpha}_5)})\Al(\ft^{(\bo_1+\bo_2,2\boldsymbol{\alpha}_1+2\boldsymbol{\alpha}_2+2\boldsymbol{\alpha}_3+2\boldsymbol{\alpha}_4+\boldsymbol{\alpha}_5)})} = \frac{1}{\Al_{[1]}(\ft)^7 \Al_{[2]}(\ft)^7 \Al_{[3]}(\ft) \Al_{[4]}(\ft)}\,.
		\end{aligned}
\end{equation}}

\noindent $\bullet$ For the representations $[3r,r]$, the highest weight $\bl = 2\bo_1+\bo_2$, so that
{\scriptsize \begin{equation}
		\begin{aligned}
			&\KL(P_{\sp,[3r,r]}(q,A=q^{11})) = \frac{1}{\Al(\ft^{(2\bo_1+\bo_2,\boldsymbol{\alpha}_1)})\Al(\ft^{(2\bo_1+\bo_2,\boldsymbol{\alpha}_2)})\Al(\ft^{(2\bo_1+\bo_2,\boldsymbol{\alpha}_1+\boldsymbol{\alpha}_2)})\Al(\ft^{(2\bo_1+\bo_2,\boldsymbol{\alpha}_2+\boldsymbol{\alpha}_3)})\Al(\ft^{(2\bo_1+\bo_2,\boldsymbol{\alpha}_1+\boldsymbol{\alpha}_2+\boldsymbol{\alpha}_3)})\Al(\ft^{(2\bo_1+\bo_2,\boldsymbol{\alpha}_2+\boldsymbol{\alpha}_3+\boldsymbol{\alpha}_4)})} \times \\
			&\times \frac{1}{\Al(\ft^{(2\bo_1+\bo_2,\boldsymbol{\alpha}_1+\boldsymbol{\alpha}_2+\boldsymbol{\alpha}_3+\boldsymbol{\alpha}_4)})\Al(\ft^{(2\bo_1+\bo_2,\boldsymbol{\alpha}_2+\boldsymbol{\alpha}_3+\boldsymbol{\alpha}_4+\boldsymbol{\alpha}_5)})\Al(\ft^{(2\bo_1+\bo_2,\boldsymbol{\alpha}_1+\boldsymbol{\alpha}_2+\boldsymbol{\alpha}_3+\boldsymbol{\alpha}_4+\boldsymbol{\alpha}_5)})\Al(\ft^{(2\bo_1+\bo_2,\boldsymbol{\alpha}_1+\boldsymbol{\alpha}_2+\boldsymbol{\alpha}_3+2\boldsymbol{\alpha}_4+\boldsymbol{\alpha}_5)})} \times \\
			&\times \frac{1}{\Al(\ft^{(2\bo_1+\bo_2,\boldsymbol{\alpha}_1+\boldsymbol{\alpha}_2+2\boldsymbol{\alpha}_3+2\boldsymbol{\alpha}_4+\boldsymbol{\alpha}_5)})\Al(\ft^{(2\bo_1+\bo_2,\boldsymbol{\alpha}_2+2\boldsymbol{\alpha}_3+2\boldsymbol{\alpha}_4+\boldsymbol{\alpha}_5)})\Al(\ft^{(2\bo_1+\bo_2,\boldsymbol{\alpha}_2+\boldsymbol{\alpha}_3+2\boldsymbol{\alpha}_4+\boldsymbol{\alpha}_5)})\Al(\ft^{(2\bo_1+\bo_2,2\boldsymbol{\alpha}_2+2\boldsymbol{\alpha}_3+2\boldsymbol{\alpha}_4+\boldsymbol{\alpha}_5)})} \times \\
			&\times \frac{1}{\Al(\ft^{(2\bo_1+\bo_2,\boldsymbol{\alpha}_1+2\boldsymbol{\alpha}_2+2\boldsymbol{\alpha}_3+2\boldsymbol{\alpha}_4+\boldsymbol{\alpha}_5)})\Al(\ft^{(2\bo_1+\bo_2,2\boldsymbol{\alpha}_1+2\boldsymbol{\alpha}_2+2\boldsymbol{\alpha}_3+2\boldsymbol{\alpha}_4+\boldsymbol{\alpha}_5)})} = \frac{1}{\Al_{[1]}(\ft)^6 \Al_{[2]}(\ft)^2 \Al_{[3]}(\ft)^6 \Al_{[4]}(\ft) \Al_{[6]}(\ft)}\,.
		\end{aligned}
\end{equation}}

\noindent $\bullet$ For the representations $[3r,2r]$, the highest weight $\bl = \bo_1+2\bo_2$, so that
{\scriptsize \begin{equation}
		\begin{aligned}
			&\KL(P_{\sp,[3r,2r]}(q,A=q^{11})) = \frac{1}{\Al(\ft^{(\bo_1+2\bo_2,\bo_1)})\Al(\ft^{(\bo_1+2\bo_2,\boldsymbol{\alpha}_2)})\Al(\ft^{(\bo_1+2\bo_2,\boldsymbol{\alpha}_1+\boldsymbol{\alpha}_2)})\Al(\ft^{(\bo_1+2\bo_2,\boldsymbol{\alpha}_2+\boldsymbol{\alpha}_3)})\Al(\ft^{(\bo_1+2\bo_2,\boldsymbol{\alpha}_1+\boldsymbol{\alpha}_2+\boldsymbol{\alpha}_3)})} \times \\
			&\times \frac{1}{\Al(\ft^{(\bo_1+2\bo_2,\boldsymbol{\alpha}_2+\boldsymbol{\alpha}_3+\boldsymbol{\alpha}_4)})\Al(\ft^{(\bo_1+2\bo_2,\boldsymbol{\alpha}_1+\boldsymbol{\alpha}_2+\boldsymbol{\alpha}_3+\boldsymbol{\alpha}_4)})\Al(\ft^{(\bo_1+2\bo_2,\boldsymbol{\alpha}_2+\boldsymbol{\alpha}_3+\boldsymbol{\alpha}_4+\boldsymbol{\alpha}_5)})\Al(\ft^{(\bo_1+2\bo_2,\boldsymbol{\alpha}_1+\boldsymbol{\alpha}_2+\boldsymbol{\alpha}_3+\boldsymbol{\alpha}_4+\boldsymbol{\alpha}_5)})} \times \\
			&\times \frac{1}{\Al(\ft^{(\bo_1+2\bo_2,\boldsymbol{\alpha}_1+\boldsymbol{\alpha}_2+\boldsymbol{\alpha}_3+2\boldsymbol{\alpha}_4+\boldsymbol{\alpha}_5)})\Al(\ft^{(\bo_1+2\bo_2,\boldsymbol{\alpha}_1+\boldsymbol{\alpha}_2+2\boldsymbol{\alpha}_3+2\boldsymbol{\alpha}_4+\boldsymbol{\alpha}_5)})\Al(\ft^{(\bo_1+2\bo_2,\boldsymbol{\alpha}_2+2\boldsymbol{\alpha}_3+2\boldsymbol{\alpha}_4+\boldsymbol{\alpha}_5)})\Al(\ft^{(\bo_1+2\bo_2,\boldsymbol{\alpha}_2+\boldsymbol{\alpha}_3+2\boldsymbol{\alpha}_4+\boldsymbol{\alpha}_5)})} \times \\
			&\times \frac{1}{\Al(\ft^{(\bo_1+2\bo_2,2\boldsymbol{\alpha}_2+2\boldsymbol{\alpha}_3+2\boldsymbol{\alpha}_4+\boldsymbol{\alpha}_5)})\Al(\ft^{(\bo_1+2\bo_2,\boldsymbol{\alpha}_1+2\boldsymbol{\alpha}_2+2\boldsymbol{\alpha}_3+2\boldsymbol{\alpha}_4+\boldsymbol{\alpha}_5)})\Al(\ft^{(\bo_1+2\bo_2,2\boldsymbol{\alpha}_1+2\boldsymbol{\alpha}_2+2\boldsymbol{\alpha}_3+2\boldsymbol{\alpha}_4+\boldsymbol{\alpha}_5)})} = \\
			&= \frac{1}{\Al_{[1]}(\ft) \Al_{[2]}(\ft)^6 \Al_{[3]}(\ft)^6 \Al_{[4]}(\ft) \Al_{[5]}(\ft) \Al_{[6]}(\ft)}\,.
		\end{aligned}
\end{equation}}

\noindent $\bullet$ For the representations $[2r,r,r]$, the highest weight $\bl = \bo_1+\bo_3$, so that
{\scriptsize \begin{equation}\label{sp-last}
		\begin{aligned}
			&\KL(P_{\sp,[2r,r,r]}(q,A=q^{11})) = \frac{1}{\Al(\ft^{(\bo_1+\bo_3,\boldsymbol{\alpha}_3)})\Al(\ft^{(\bo_1+\bo_3,\boldsymbol{\alpha}_3)})\Al(\ft^{(\bo_1+\bo_3,\boldsymbol{\alpha}_1+\boldsymbol{\alpha}_2)})\Al(\ft^{(\bo_1+\bo_3,\boldsymbol{\alpha}_2+\boldsymbol{\alpha}_3)})\Al(\ft^{(\bo_1+\bo_3,\boldsymbol{\alpha}_3+\boldsymbol{\alpha}_4)})\Al(\ft^{(\bo_1+\bo_3,\boldsymbol{\alpha}_1+\boldsymbol{\alpha}_2+\boldsymbol{\alpha}_3)})} \times \\
			&\times \frac{1}{\Al(\ft^{(\bo_1+\bo_3,\boldsymbol{\alpha}_2+\boldsymbol{\alpha}_3+\boldsymbol{\alpha}_4)})\Al(\ft^{(\bo_1+\bo_3,\boldsymbol{\alpha}_3+\boldsymbol{\alpha}_4+\boldsymbol{\alpha}_5)})\Al(\ft^{(\bo_1+\bo_3,\boldsymbol{\alpha}_3+2\boldsymbol{\alpha}_4+\boldsymbol{\alpha}_5)})\Al(\ft^{(\bo_1+\bo_3,\boldsymbol{\alpha}_1+\boldsymbol{\alpha}_2+\boldsymbol{\alpha}_3+\boldsymbol{\alpha}_4)})\Al(\ft^{(\bo_1+\bo_3,\boldsymbol{\alpha}_2+\boldsymbol{\alpha}_3+\boldsymbol{\alpha}_4+\boldsymbol{\alpha}_5)})} \times \\
			&\times \frac{1}{\Al(\ft^{(\bo_1+\bo_3,\boldsymbol{\alpha}_1+\boldsymbol{\alpha}_2+\boldsymbol{\alpha}_3+\boldsymbol{\alpha}_4+\boldsymbol{\alpha}_5)})\Al(\ft^{(\bo_1+\bo_3,\boldsymbol{\alpha}_1+\boldsymbol{\alpha}_2+\boldsymbol{\alpha}_3+2\boldsymbol{\alpha}_4+\boldsymbol{\alpha}_5)})\Al(\ft^{(\bo_1+\bo_3,\boldsymbol{\alpha}_1+\boldsymbol{\alpha}_2+2\boldsymbol{\alpha}_3+2\boldsymbol{\alpha}_4+\boldsymbol{\alpha}_5)})\Al(\ft^{(\bo_1+\bo_3,\boldsymbol{\alpha}_2+2\boldsymbol{\alpha}_3+2\boldsymbol{\alpha}_4+\boldsymbol{\alpha}_5)})} \times \\
			&\times \frac{1}{\Al(\ft^{(\bo_1+\bo_3,2\boldsymbol{\alpha}_3+2\boldsymbol{\alpha}_4+\boldsymbol{\alpha}_5)})\Al(\ft^{(\bo_1+\bo_3,\boldsymbol{\alpha}_2+\boldsymbol{\alpha}_3+2\boldsymbol{\alpha}_4+\boldsymbol{\alpha}_5)})\Al(\ft^{(\bo_1+\bo_3,2\boldsymbol{\alpha}_2+2\boldsymbol{\alpha}_3+2\boldsymbol{\alpha}_4+\boldsymbol{\alpha}_5)})\Al(\ft^{(\bo_1+\bo_3,\boldsymbol{\alpha}_1+2\boldsymbol{\alpha}_2+2\boldsymbol{\alpha}_3+2\boldsymbol{\alpha}_4+\boldsymbol{\alpha}_5)})} \times \\
			&\times \frac{1}{\Al(\ft^{(\bo_1+\bo_3,2\boldsymbol{\alpha}_1+2\boldsymbol{\alpha}_2+2\boldsymbol{\alpha}_3+2\boldsymbol{\alpha}_4+\boldsymbol{\alpha}_5)})} = \frac{1}{\Al_{[1]}(\ft)^{10} \Al_{[2]}(\ft)^7 \Al_{[3]}(\ft)^2 \Al_{[4]}(\ft)}\,.
		\end{aligned}
\end{equation}}

\paragraph{Algebras $\mathfrak{sp}_{2n}$.} In general, we guess:
\begin{equation}
	\KL(P_{\sp,[r]}(q,A=q^{2n+1})) = \frac{1}{\Al_{[1]}(\ft)^{2(n-1)}\Al_{[2]}(\ft)}\,,
\end{equation}
\begin{equation}
	\KL(P_{\sp,[r^2]}(q,A=q^{2n+1})) = \frac{1}{\Al_{[1]}(\ft)^{4(n-2)}\Al_{[2]}(\ft)^3}\,,
\end{equation}
\begin{equation}
	\KL(P_{\sp,[r^3]}(q,A=q^{2n+1})) = \frac{1}{\Al_{[1]}(\ft)^{6(n-3)}\Al_{[2]}(\ft)^6}\,,
\end{equation}
\begin{equation}
	\KL(P_{\sp,[r^4]}(q,A=q^{2n+1})) = \frac{1}{\Al_{[1]}(\ft)^{8(n-4)}\Al_{[2]}(\ft)^{10}}\,,
\end{equation}
\begin{equation}
	\KL(P_{\sp,[r^s]}(q,A=q^{2n+1})) = \frac{1}{\Al_{[1]}(\ft)^{2s(n-s)}\Al_{[2]}(\ft)^{s(s+1)/2}}\,,
\end{equation}
\begin{equation}
	\KL(P_{\sp,[2r,r]}(q,A=q^{2n+1})) = \frac{1}{\Al_{[1]}(\ft)^{2n-3}\Al_{[2]}(\ft)^{2n-3}\Al_{[3]}(\ft)\Al_{[4]}(\ft)}\,,
\end{equation}
\begin{equation}
	\KL(P_{\sp,[3r,r]}(q,A=q^{2n+1})) = \frac{1}{\Al_{[1]}(\ft)^{2(n-2)}\Al_{[2]}(\ft)^{2}\Al_{[3]}(\ft)^{2(n-2)}\Al_{[4]}(\ft)\Al_{[6]}(\ft)}\,,
\end{equation}
\begin{equation}
	\KL(P_{\sp,[3r,2r]}(q,A=q^{2n+1})) = \frac{1}{\Al_{[1]}(\ft)\Al_{[2]}(\ft)^{2(n-2)}\Al_{[3]}(\ft)^{2(n-2)}\Al_{[4]}(\ft)\Al_{[5]}(\ft)\Al_{[6]}(\ft)}\,,
\end{equation}
\begin{equation}
	\KL(P_{\sp,[2r,r,r]}(q,A=q^{2n+1})) = \frac{1}{\Al_{[1]}(\ft)^{2(2n-5)}\Al_{[2]}(\ft)^{2n-3}\Al_{[3]}(\ft)^2\Al_{[4]}(\ft)}\,.
\end{equation}

\subsection{Exceptional algebras}

It is hard to calculate quantum knot invariants for exceptional algebras even for 2-strand torus knots as there is no Schur polynomials in this case, and thus, one cannot calculate signs of $\CR$-matrices eigenvalues and quantum dimensions in a simple way. 

For the exceptional group $G_2$, there are the following scalar products: $(\ba_1,\ba_1)=2$, $(\ba_2,\ba_2)=6$, thus, $(\bo_i,\ba_1)=\delta_{i1}$, $(\bo_i,\ba_2)=3\delta_{i2}$. In the case of the exceptional group $F_4$, we normalize: $(\ba_1,\ba_1)= (\ba_2,\ba_2) = 2$, $(\ba_3,\ba_3) = (\ba_4,\ba_4) = 1$, so that $(\bo_1,\ba_1)=(\bo_2,\ba_2)=1$, and $(\bo_3,\ba_3)=(\bo_4,\ba_4)=\frac{1}{2}$. For the exceptional groups $E_n$, all $(\ba_j,\ba_j)=2$, and $(\bo_i,\ba_j)=\delta_{ij}$. 

\medskip

\noindent $\bullet$ For the Lie algebra $\mathfrak{e}_6$, there are 6 positive simple roots and 36 positive roots. There are the following 16 positive roots including the $\boldsymbol{\alpha}_1$ root: $\boldsymbol{\alpha}_1$, $\boldsymbol{\alpha}_1 + \boldsymbol{\alpha}_2$, $\boldsymbol{\alpha}_1 + \boldsymbol{\alpha}_2 + \boldsymbol{\alpha}_6$, $\boldsymbol{\alpha}_1 + \boldsymbol{\alpha}_2 + \boldsymbol{\alpha}_3$, $\boldsymbol{\alpha}_1 + \boldsymbol{\alpha}_2 + \boldsymbol{\alpha}_3 + \boldsymbol{\alpha}_6$, $\boldsymbol{\alpha}_1 + \boldsymbol{\alpha}_2 + \boldsymbol{\alpha}_3 + \boldsymbol{\alpha}_4$, $\boldsymbol{\alpha}_1 + \boldsymbol{\alpha}_2 + \boldsymbol{\alpha}_3 + \boldsymbol{\alpha}_4 + \boldsymbol{\alpha}_6$, $\boldsymbol{\alpha}_1 + \boldsymbol{\alpha}_2 + \boldsymbol{\alpha}_3 + \boldsymbol{\alpha}_4 + \boldsymbol{\alpha}_5$, $\boldsymbol{\alpha}_1 + \boldsymbol{\alpha}_2 + \boldsymbol{\alpha}_3 + \boldsymbol{\alpha}_4 + \boldsymbol{\alpha}_5 + \boldsymbol{\alpha}_6$, $\boldsymbol{\alpha}_1 + \boldsymbol{\alpha}_2 + 2\boldsymbol{\alpha}_3 + \boldsymbol{\alpha}_4 + \boldsymbol{\alpha}_6$, $\boldsymbol{\alpha}_1 + \boldsymbol{\alpha}_2 + 2\boldsymbol{\alpha}_3 + \boldsymbol{\alpha}_4 + \boldsymbol{\alpha}_5 + \boldsymbol{\alpha}_6$, $\boldsymbol{\alpha}_1 + 2\boldsymbol{\alpha}_2 + 2\boldsymbol{\alpha}_3 + \boldsymbol{\alpha}_4 + \boldsymbol{\alpha}_6$, $\boldsymbol{\alpha}_1 + 2\boldsymbol{\alpha}_2 + 2\boldsymbol{\alpha}_3 + \boldsymbol{\alpha}_4 + \boldsymbol{\alpha}_5 + \boldsymbol{\alpha}_6$, $\boldsymbol{\alpha}_1 + 2\boldsymbol{\alpha}_2 + 2\boldsymbol{\alpha}_3 + 2\boldsymbol{\alpha}_4 + \boldsymbol{\alpha}_5 + \boldsymbol{\alpha}_6$, $\boldsymbol{\alpha}_1 + 2\boldsymbol{\alpha}_2 + 3\boldsymbol{\alpha}_3 + 2\boldsymbol{\alpha}_4 + \boldsymbol{\alpha}_5 + \boldsymbol{\alpha}_6$, $\boldsymbol{\alpha}_1 + 2\boldsymbol{\alpha}_2 + 3\boldsymbol{\alpha}_3 + 2\boldsymbol{\alpha}_4 + \boldsymbol{\alpha}_5 + 2\boldsymbol{\alpha}_6$. Thus,
\begin{equation}\label{exc-first}
	\KL(P_{\mathfrak{e}_6,r\bo_1}(q)) = \frac{1}{\Al_{[1]}(\ft)^{16}}\,.
\end{equation}
We also check that
\begin{equation}
	\KL(P_{\mathfrak{e}_6,r\bo_2}(q)) = \frac{1}{\Al_{[1]}(\ft)^{20}\Al_{[2]}(\ft)^{5}}\,,
\end{equation}
\begin{equation}
	\KL(P_{\mathfrak{e}_6,r\bo_3}(q)) = \frac{1}{\Al_{[1]}(\ft)^{18}\Al_{[2]}(\ft)^{9}\Al_{[2]}(\ft)^{2}}\,,
\end{equation}
\begin{equation}
	\KL(P_{\mathfrak{e}_6,r\bo_4}(q)) = \frac{1}{\Al_{[1]}(\ft)^{20}\Al_{[2]}(\ft)^{5}}\,,
\end{equation}
\begin{equation}
	\KL(P_{\mathfrak{e}_6,r\bo_5}(q)) = \frac{1}{\Al_{[1]}(\ft)^{16}}\,,
\end{equation}
\begin{equation}
	\KL(P_{\mathfrak{e}_6,r\bo_6}(q)) = \frac{1}{\Al_{[1]}(\ft)^{20}\Al_{[2]}(\ft)}\,.
\end{equation}

\medskip

\noindent $\bullet$ For the Lie algebra $\mathfrak{e}_7$, there are 7 positive simple roots and 63 positive roots. They include 33 roots having $\boldsymbol{\alpha}_1$ as a summand: 32 of them come with the unit coefficient and one comes with the coefficient 2. Thus,
\begin{equation}
	\KL(P_{\mathfrak{e}_7,r\bo_1}(q)) = \frac{1}{\Al_{[1]}(\ft)^{32}\Al_{[2]}(\ft)}\,.
\end{equation}
We also verify that
\begin{equation}
	\KL(P_{\mathfrak{e}_7,r\bo_2}(q)) = \frac{1}{\Al_{[1]}(\ft)^{30}\Al_{[2]}(\ft)^{15}\Al_{[3]}(\ft)^{2}}\,,
\end{equation}
\begin{equation}
	\KL(P_{\mathfrak{e}_7,r\bo_3}(q)) = \frac{1}{\Al_{[1]}(\ft)^{24}\Al_{[2]}(\ft)^{18}\Al_{[3]}(\ft)^{8}\Al_{[4]}(\ft)^{3}}\,.
\end{equation}

\medskip

\noindent $\bullet$ For the Lie algebra $\mathfrak{e}_8$, we have:
\begin{equation}
	\KL(P_{\mathfrak{e}_8,r\bo_1}(q)) = \frac{1}{\Al_{[1]}(\ft)^{64}\Al_{[2]}(\ft)^{14}}\,.
\end{equation}

\medskip

\noindent $\bullet$ For the Lie algebra $\mathfrak{g}_2$, positive roots are $\boldsymbol{\alpha}_1$, $\boldsymbol{\alpha}_2$, $\boldsymbol{\alpha}_1+\boldsymbol{\alpha}_2$, $2\boldsymbol{\alpha}_1+\boldsymbol{\alpha}_2$, $3\boldsymbol{\alpha}_1+\boldsymbol{\alpha}_2$, $3\boldsymbol{\alpha}_1+2\boldsymbol{\alpha}_2$. Thus,
\begin{equation}
	\KL(P_{\mathfrak{g}_2,r\bo_1}(q)) = \frac{1}{\Al_{[1]}(\ft)^2 \Al_{[2]}(\ft) \Al_{[3]}(\ft)^2}\,,
\end{equation}
\begin{equation}
	\KL(P_{\mathfrak{g}_2,r\bo_2}(q)) = \frac{1}{\Al_{[3]}(\ft)^4 \Al_{[6]}(\ft)}\,,
\end{equation}
\begin{equation}
	\KL(P_{\mathfrak{g}_2,r(\bo_1+\bo_2)}) = \frac{1}{\Al_{[1]}(\ft)\Al_{[3]}(\ft)\Al_{[4]}(\ft)\Al_{[5]}(\ft)\Al_{[6]}(\ft)\Al_{[9]}(\ft)}\,.
\end{equation}

\medskip

\noindent $\bullet$ For the Lie algebra $\mathfrak{f}_4$, there are 4 positive simple roots and 15 positive roots including the root $\boldsymbol{\alpha}_1$: one comes with the coefficient 2 and other ones come with the unit coefficient. Thus,
\begin{equation}
	\KL(P_{\,\mathfrak{f}_4,r\bo_1}(q)) = \frac{1}{\Al_{[1]}(\ft)^{14}\Al_{[2]}(\ft)}\,.
\end{equation}
We also find:
\begin{equation}
	\KL(P_{\,\mathfrak{f}_4,r\bo_2}(q)) = \frac{1}{\Al_{[1]}(\ft)^{12}\Al_{[2]}(\ft)^6\Al_{[3]}(\ft)^2}\,,
\end{equation}
\begin{equation}
	\KL(P_{\,\mathfrak{f}_4,r\bo_3}(q)) = \frac{1}{\Al_{[1]}(\ft^{1/2})^{6}\Al_{[2]}(\ft^{1/2})^9\Al_{[3]}(\ft^{1/2})^2\Al_{[4]}(\ft^{1/2})^3}\,,
\end{equation}
\begin{equation}
	\KL(P_{\,\mathfrak{f}_4,r\bo_4}(q)) = \frac{1}{\Al_{[1]}(\ft^{1/2})^{8}\Al_{[2]}(\ft^{1/2})^7}\,,
\end{equation}
\begin{equation}\label{exc-last}
	\KL(P_{\,\mathfrak{f}_4,r(\bo_1+\bo_2)}(q)) = \frac{1}{\Al_{[1]}(\ft)^{7}\Al_{[2]}(\ft)^6\Al_{[3]}(\ft)^6\Al_{[4]}(\ft)\Al_{[5]}(\ft)}\,.
\end{equation}

\printbibliography

\end{document}